\documentclass[10pt,journal,compsoc]{IEEEtran}

\usepackage{amsmath,amsfonts}
\usepackage{algorithmic}
\usepackage{algorithm}
\usepackage{array}
\usepackage{textcomp}
\usepackage{stfloats}
\usepackage{url}
\usepackage{verbatim}
\usepackage{graphicx}
\usepackage{cite}
\usepackage{booktabs}
\usepackage{subfigure}
\usepackage{siunitx}
\usepackage{multirow}
\usepackage{hyperref}

\begin{document}
\definecolor{jw}{rgb}{.3,.9,.3}
\definecolor{ysrev}{rgb}{0.,0,0.0}   %
\definecolor{ysrev2}{rgb}{0,0,.0}   %

\title{Neural Motion Path: A Path-based Authoring System for Pre-rendered Character Animation}

\author{Jiwon Yi and Yoonsang Lee\textsuperscript{*} 
\thanks{Jiwon Yi and Yoonsang Lee are with the Department of Computer Science, Hanyang University, Seoul, South Korea (e-mail: babap8514@gmail.com; yoonsanglee@hanyang.ac.kr).}
\thanks{\textsuperscript{*}The corresponding author}
\thanks{© 2026 IEEE.  Personal use of this material is permitted.  Permission from IEEE must be obtained for all other uses, in any current or future media, including reprinting/republishing this material for advertising or promotional purposes, creating new collective works, for resale or redistribution to servers or lists, or reuse of any copyrighted component of this work in other works.}
\thanks{This is the author’s accepted manuscript. The final version was published in IEEE Transactions on Visualization and Computer Graphics, vol. 32, no. 7, pp. 7017–7030, July 2026. DOI: \href{https://doi.org/10.1109/TVCG.2026.3693253}{10.1109/TVCG.2026.3693253}.}}

\markboth{}%
{Anonymous: Neural Motion Path: A Path-based Authoring System for Pre-rendered Character Animation}

\maketitle

\begin{abstract}
Authoring high-quality character animation is essential in multimedia production, especially for pre-rendered formats such as films and TV series. These workflows are often iterative, requiring frequent adjustments and immediate visual feedback, and typically involve editing existing motion, such as mocap data. We present Neural Motion Path (NMP), a deep learning-based system designed to support this authoring process by enabling full-body motion editing through joint-level motion path manipulation.
While joint rotations are essential for expressive human motion, explicitly specifying them imposes a significant burden on users; NMP addresses this challenge by enabling intuitive position-only motion path editing while implicitly inferring plausible rotation trajectories.
\textcolor{ysrev2}{To address the inherent tension between motion plausibility and precise constraint satisfaction, NMP explicitly decouples motion synthesis from constraint enforcement within an autoregressive framework.}
NMP generates realistic, context-aware motion without fine-tuning every path detail, making it accessible to novices while supporting the demands of detailed animation authoring. It combines a motion generator with a novel RotationNet for inferring joint rotation, and a constraint imposer that enforces end-effector constraints via an Explicit-Weight Sparse Expert Model (EW-SEM). The system supports terrain adaptation and authoring operations like Concatenate, Insert, and Mix.
Implemented as a Blender add-on, NMP supports real-time playback and interactive workflows. A user study with novice users shows that NMP improves satisfaction, efficiency, and perceived motion quality compared to the conventional layered keyframing approach, highlighting its potential as an accessible and effective authoring tool.
\end{abstract}


\begin{figure*}[!t]
\centering
\includegraphics[trim=100 140 80 110, clip, width=1.\textwidth]{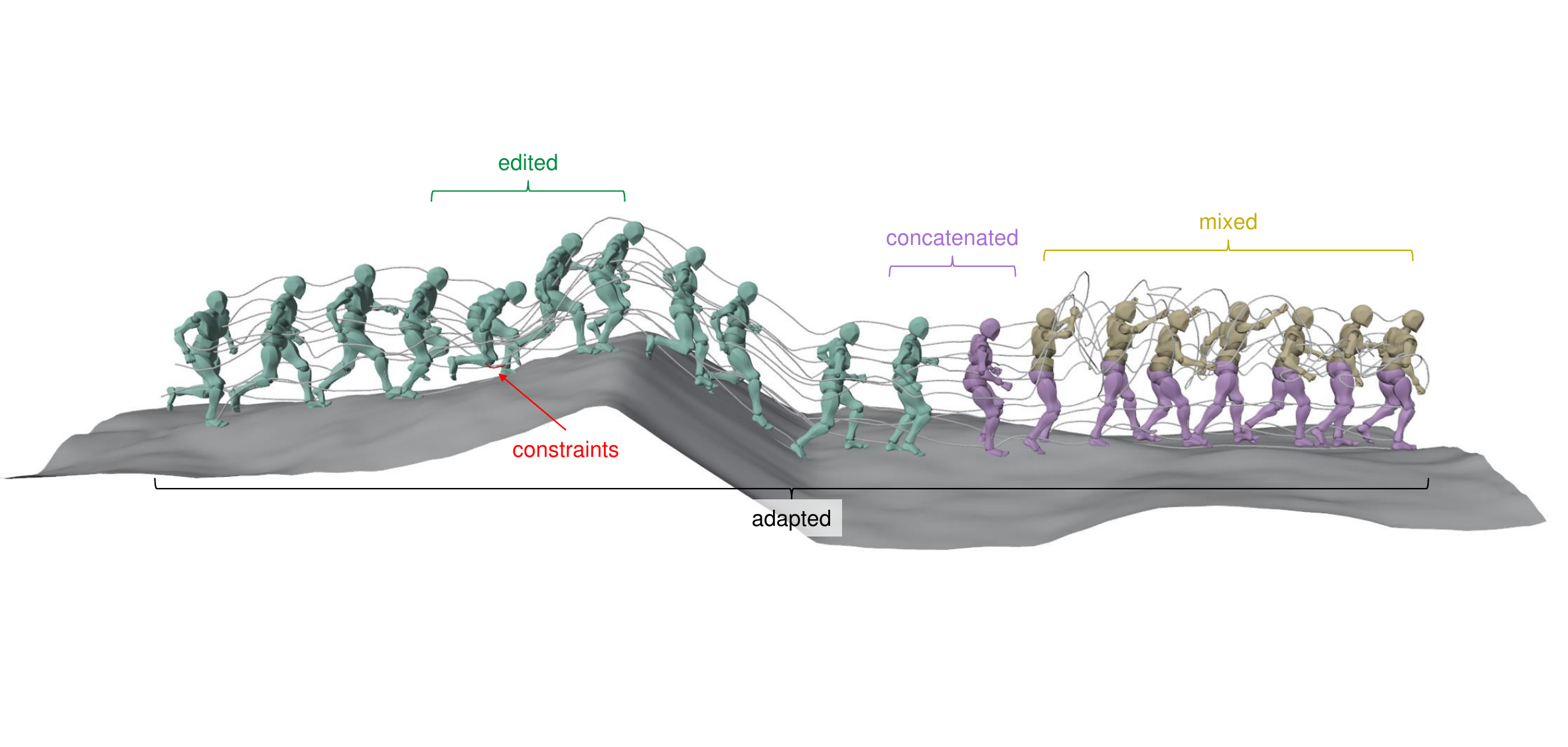}
\caption{Example of NMP’s capabilities. The interface enables full-body motion editing through interactive operations such as Edit, Concatenate, Mix, Constrain, and Adapt. These operations manipulate motion paths and apply end-effector constraints to achieve precise control. The figure shows representative results for each operation, with distinct colors indicating full bodies or selected parts from different source motions.}
\label{fig:teaser}
\end{figure*}

\section{Introduction}
\IEEEPARstart{C}{reating} high-quality character animation remains a central task in multimedia content production, particularly for pre-rendered formats such as films, TV series, and digital advertisements. 
\textcolor{ysrev2}{Despite significant progress in both real-time and offline animation, pre-rendered authoring presents distinct challenges: iterative editing with immediate visual feedback, long-form motion continuity, and precise control over poses and timing, often requiring time-consuming keyframing.
In practice, workflows often revolve around editing existing motion data, such as motion capture or animation libraries, rather than creating animation from scratch.}
These demands are technically intensive, posing a steep learning curve for novices.
Tools that simplify animation authoring without compromising quality can help lower the barrier to entry while still addressing production-level demands.

In this paper, we introduce Neural Motion Path (NMP), a deep learning-based authoring system tailored to pre-rendered character animation.
\textcolor{ysrev}{NMP is designed
as a user-oriented motion editing framework to enable intuitive,
iterative path-based edits and immediate visual feedback.
While joint rotations are essential for 
\textcolor{ysrev2}{expressive motion,}
explicitly specifying or editing them imposes a significant burden on users, motivating the need for a position-only
interface that preserves expressiveness.}
NMP enables users to edit full-body motion by manipulating motion paths—trajectories defined by joint positions. Our method generates realistic, context-aware motion without requiring users to fine-tune every path detail, making it especially accessible to novices. 
Designed for interactive use, NMP supports \textcolor{ysrev2}{fast per-frame generation for iterative workflows over long sequences.}

\textcolor{ysrev2}{A central challenge in such motion editing systems is the need
to simultaneously achieve two competing objectives: generating
globally plausible motion that conforms to the learned motion
distribution, and strictly satisfying user-specified spatial
constraints.
Existing approaches typically address these objectives either jointly modeling motion plausibility and user control within a single model~\cite{ling_character_2020,tevet2023human}, often prioritizing plausibility over explicit constraint enforcement, or via decoupled constraint enforcement modules~\cite{oreshkin_protores_2021,agrawal_pose-and-skeleton_2023}, 
and struggle to robustly support both under interactive and imperfect
user edits.
This issue is especially pronounced in
practical workflows, where user edits are often coarse or imprecise.}

\textcolor{ysrev2}{To address this challenge, we formulate motion
editing as a structural decomposition between motion synthesis
and constraint enforcement.
NMP balances two goals:}
\textcolor{ysrev2}{(i) generating motion aligned with the input path without fine-tuning, and}
(ii) allowing users to precisely adjust motion via simple path edits.
These objectives are inherently in tension, as strictly enforcing precise edits can easily compromise motion plausibility under coarse or imperfect user input.
This tension makes it difficult for a single model to support both novice-friendly authoring and precise, intent-driven control, motivating a design that explicitly separates motion synthesis from constraint enforcement.
\textcolor{ysrev2}{Accordingly, we separate these roles into two complementary components.}
The motion generator addresses (i) by synthesizing plausible, context-aware motion using a novel RotationNet module that infers rotation trajectories from positional context.
The constraint imposer supports (ii) by enforcing end-effector constraints through an Explicit-Weight Sparse Expert Model (EW-SEM), enabling precise and expressive control. 
This design allows users to preserve realism and avoid artifacts like foot sliding while maintaining ease of use.

\textcolor{ysrev2}{NMP} also supports terrain-adaptive motion and a suite of authoring operations—including Split, Concatenate, Insert, Mix, Clone, and Constrain—making it compatible with existing pipelines.
\textcolor{ysrev2}{Implemented as a Blender add-on, it enables real-time playback and review at interactive frame rates (approximately 58 fps; see Section~\ref{sec:runtime-perf}), supporting efficient, iterative workflows that make high-quality animation authoring more accessible to novices while remaining applicable in professional pipelines.}

\textcolor{ysrev2}{We evaluate NMP through a user study with novice users, comparing it to conventional layered keyframing.}
\textcolor{ysrev2}{The results show}
improved user satisfaction, task efficiency, and perceived motion quality,
demonstrating its potential as a practical and accessible animation authoring tool.

\section{Related Work}

\subsection{Learning-based Motion Generation}

Recent advances in learning-based motion generation have produced diverse models for high-quality motion from minimal input. Discriminative regression models have played a central role since the early adoption of deep learning in this domain.
\textcolor{ysrev2}{In particular, autoregressive architectures generate motion frame-by-frame based on prior outputs and local context,
}showing strong performance in interactive and control-focused settings. 
Notable examples include phase-functioned networks \cite{holden_phase-functioned_2017} and mixture-of-experts (MoE) architectures \cite{zhang_mode-adaptive_2018,starke_local_2020,starke_neural_2021}, which effectively address common issues such as motion blurring.
This issue arises when the conditioning is underspecified, causing deterministic regression to collapse toward averaged solutions with reduced expressiveness, and is typically mitigated by augmenting additional structural state information.

In parallel, generative models have emerged as a compelling alternative \textcolor{ysrev2}{for capturing the diversity and expressiveness of human motion.
They learn distributions over plausible motions under underspecified conditioning.}
VAE-based approaches \cite{ling_character_2020,he_nemf_2022, tang_rsmt_2023} have been applied to tasks such as in-betweening, path following, and motion transitions.  
Recently, diffusion models have become the dominant framework for offline motion synthesis, enabling high-quality motion generation under \textcolor{ysrev2}{conditioning inputs such as} text, keyframes, and joint trajectories \cite{tevet2023human,shafir2024human,xie2024omnicontrol,cohan_flexible_2024}.

\textcolor{ysrev2}{While these approaches produce high-quality and diverse motion, they typically focus on modeling motion plausibility rather than explicitly enforcing precise user-specified constraints at exact spatial and temporal locations. 
Generative approaches, in particular, can make reproducibility and fine-grained control less direct due to their stochastic nature—especially in pre-rendered workflows, where users often edit short segments and require consistent results.
Diffusion-based approaches entail higher computational costs and are generally optimized for full-sequence generation, posing  challenges for interactive workflows that demand immediate feedback.}

\textcolor{ysrev2}{For this reason, we adopt a discriminative, autoregressive approach that supports iterative, frame-level control while maintaining temporal consistency during interactive editing.}
Rather than advocating one modeling strategy over another, our focus is on making a pragmatic choice grounded in the specific demands of precise, frame-by-frame animation control.

\subsection{Motion Generation and Editing from Paths}

The \textcolor{ysrev2}{use of} spatial trajectories to guide motion synthesis has been explored in a range of studies. Following Holden et al.~\cite{holden_deep_2016}'s convolutional autoencoder-based method for path-based motion generation, many learning-based approaches have demonstrated the synthesis of motions that follow specific movement paths \cite{ling_character_2020,he_nemf_2022,henter_moglow_2020,li_ganimator_2022,tao_neural_2023,xie2024omnicontrol,shafir2024human,studer_factorized_2024}.
Traditional methods have addressed motion editing through trajectory deformation and optimization techniques applied to spatial paths, including the root path \cite{kim_synchronized_2009,lockwood_biomechanically-inspired_2011}
\textcolor{ysrev2}{and body-part trajectories such as end-effectors}\cite{ciccone_authoring_2017,ciccone_tangent-space_2019,choi_sketchimo_2016}.

\textcolor{ysrev2}{Neural} IK approaches have been introduced to address limitations of classical analytic and optimization-based IK \textcolor{ysrev2}{under} sparse, full-body human motion constraints.
ProtoRes~\cite{oreshkin_protores_2021} predicts realistic poses from sparse positional and rotational constraints, while SKEL-IK~\cite{agrawal_pose-and-skeleton_2023} extends this with a skeletal graph structure to allow flexible constraint satisfaction while preserving base pose structure. Although effective for individual poses, these methods operate frame-by-frame and do not leverage full motion context.
\textcolor{ysrev2}{In contrast, our method extends constraint-based pose correction to full-body motion editing within an autoregressive generation framework,}
supporting arbitrary end-effectors and temporally localized constraints in a consistent editing workflow.

\textcolor{ysrev2}{In a related line of work,}
motion-prior-based optimization
frameworks such as HuMoR~\cite{rempe2021humor} and PhaseMP~\cite{shi2023phasemp}
\textcolor{ysrev2}{reconstruct}
temporally consistent human motion from partial
or noisy observations via sequence-level test-time optimization.
While
these methods explicitly model contact and physical plausibility,
\textcolor{ysrev2}{they are designed for }
motion estimation rather than interactive, trajectory-
driven motion editing.
Related approaches
also exploit contextual information or hybrid formulations to
improve joint rotation estimation from visual inputs
\cite{zhou_monocular_2021,li_hybrik_2021}, \textcolor{ysrev2}{but} likewise focus on
pose estimation rather than \textcolor{ysrev2}{interactive motion editing.}

\subsection{Interactive Animation Authoring}

Several recent systems have explored interactive interfaces for authoring or editing character animation. Zhou et al.~\cite{zhou_timetunnel_2024} proposed TimeTunnel, a \textcolor{ysrev2}{VR} interface that integrates spatial trajectories and keyframe timelines for immersive motion editing. \
\textcolor{ysrev2}{Ye et al.~\cite{ye_aranimator_2020} introduced ARAnimator, enabling in-situ animation in mobile and AR settings through gesture-based input and live previews.
Chen et al.~\cite{chen_double_2023} presented Double Doodles, a VR-based system that combines global path sketching with localized gesture input for expressive motion control.}

SKEL-Betweener~\cite{agrawal_skel-betweener_2024} targets desktop-based authoring with a conventional editing metaphor similar to ours,
\textcolor{ysrev2}{and also supports trajectory-based motion editing.}
The key difference from our work is in interactivity and scalability. 
SKEL-Betweener deforms neural motion curves using sparse constraints between a start and end frame over fixed segments ($\sim$1s), requiring repeated inbetweening for longer motions. In contrast, ours enable direct editing of 3D joint paths, allowing intuitive, mesh-like control over arbitrarily long sequences. \textcolor{ysrev2}{While} both systems aim for real-time interaction, they differ in update mechanisms. SKEL-Betweener regenerates motion per segment after each constraint edit, while ours generates frames on the fly during playback, \textcolor{ysrev2}{enabling continuous, frame-level feedback.}

\section{System Overview}

Figure~\ref{fig:teaser} illustrates the main capabilities of NMP. Our system provides NMP operations, such as Edit, Concatenate, Mix, Constrain, and Adapt, that allow users to refine full-body motion with high precision. By combining these operations, users can modify, merge, and adapt motion sequences in real time, enabling seamless integration of diverse motion sources while maintaining end-effector accuracy.

\begin{figure}[!t]
\centering
\includegraphics[trim=300 0 300 0, clip, width=.8\columnwidth]{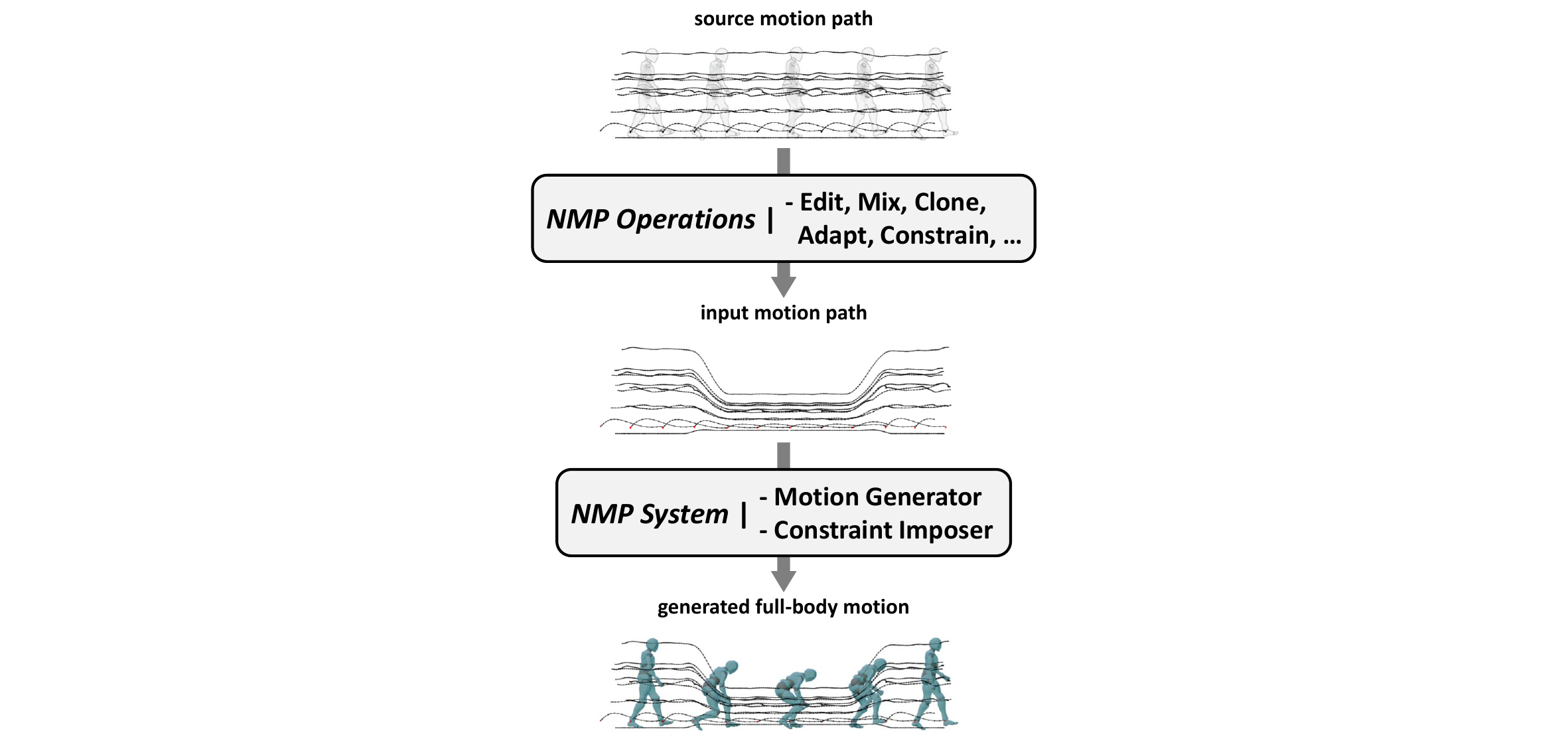}
\caption{Overview of NMP workflow.}
\label{fig:workflow}
\end{figure}

Figure~\ref{fig:workflow} illustrates a workflow overview of our system.
When a user loads motion clips, the system extracts and displays full-body source motion paths.
The user can then use NMP operations to edit and combine these paths, constructing an full-body input motion path. 
Additionally, specific parts of the end effector paths can be set as constraints for precise tracking.
Then, NMP system generates the motion represented by the input motion path.

The motion generator and constraint imposer operate on a per-frame basis (Figure~\ref{fig:architecture}).
The motion generator
receives the current pose and the \textit{context motion path}, spanning one second before and after the current frame, and outputs the next-frame pose.
This pose, together with user-specified constraints, is passed to the constraint imposer, which computes an adjustment to precisely align constrained end effectors with their target positions.
The final pose is obtained by applying this adjustment to the motion generator's output.
\textcolor{ysrev2}{The constraint-adjusted pose is then used as the current pose for the next frame, allowing the effect of constraint-based editing to propagate through the autoregressive generation process.}

\subsection{Full-Body Motion Path}

\begin{figure}[!t]
  \centering
  \includegraphics[trim=10 30 20 10, clip, width=1.\columnwidth]{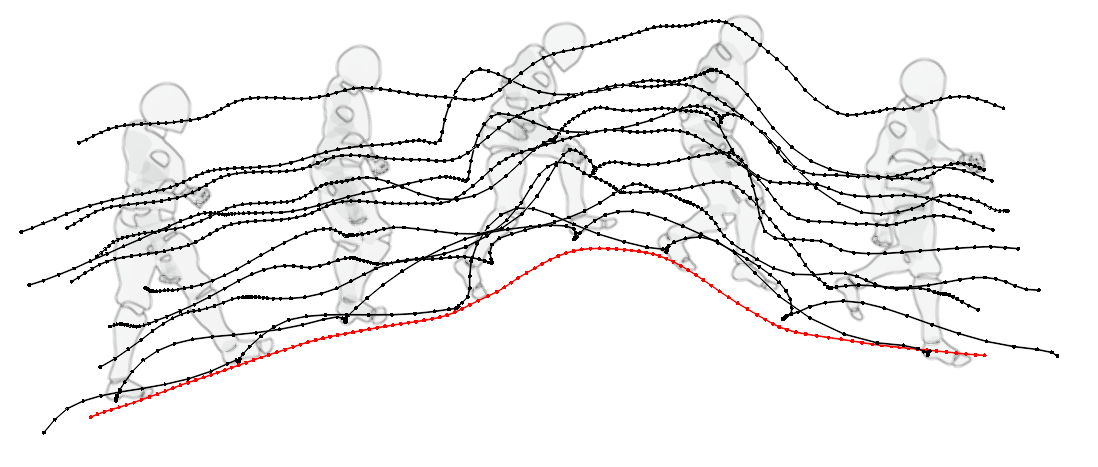}
  \caption{
  Example of a full-body motion path.
  The black dots and red dots correspond to the joint path $\mathbf J_{j}^\mathrm{full}$ and the movement path $\mathbf O^\mathrm{full}$,  respectively.
    }
   \label{fig:fullbody-motion-path}
\end{figure}

The full-body motion path $\mathbf M^\mathrm{full}$ for a motion sequence is defined as follows (Figure~\ref{fig:fullbody-motion-path}):
\begin{equation}
    \mathbf M^\mathrm{full} = \{ \mathbf O^\mathrm{full}, \mathbf J_{1}^\mathrm{full}, ..., \mathbf J_{N}^\mathrm{full} \},
\end{equation}
where the movement path $\mathbf O^\mathrm{full}$ represents the global position path of the character coordinate's origin.
Here, the character coordinate is a coordinate system where the origin of the character's root (pelvis) coordinate is projected onto the ground, with its forward axis as the forward direction of the root coordinate projected onto the ground and its vertical axis aligned to the global vertical axis.
The joint path $\mathbf J_{j}^\mathrm{full}$ represents the global position path of the $j$-th joint,
where $N$ is the number of joints included in the full-body motion path.
Following \cite{starke_neural_2021}, we selected joints
($N=11$) that effectively capture full-body movement -- root, knees, ankles, elbows, hands, spine, and head.
These paths consist of 3D points sampled per frame, capturing the character’s overall trajectory and joint-level motion.
Consequently, $\mathbf O^\mathrm{full}, \mathbf J_{j}^\mathrm{full} \in \mathbb R^{3F}$, where $F$ is the total number of frames in the full motion sequence.

The joint path $\mathbf J_{j}^\mathrm{full}$can be directly constructed from the loaded motion capture data, whereas the movement path $\mathbf O^\mathrm{full}$ cannot.
This is because, for motion data captured in environments that are not flat ground,
determining the height of the character coordinate's origin requires knowledge of the ground height beneath the character's root. However, terrain height information is not included in the motion capture data.
Therefore, we estimate the `piece-wise planar' style terrain from foot contact points to determine the height of the origin at each frame.
We describe the detailed methodology for terrain estimation in the Section~I of the supplementary document.

The visualized $\mathbf O^\mathrm{full}$ can provide users with implicit information about the terrain underlying the full-body motion path.
Based on this, users can anticipate how the full-body motion path would change when it is transferred onto a different terrain,
through the Adapt operation.

\section{Motion Generator}

\begin{figure*}[!t]
\centering
\includegraphics[trim=0 20 0 0, clip, width=.9\textwidth]{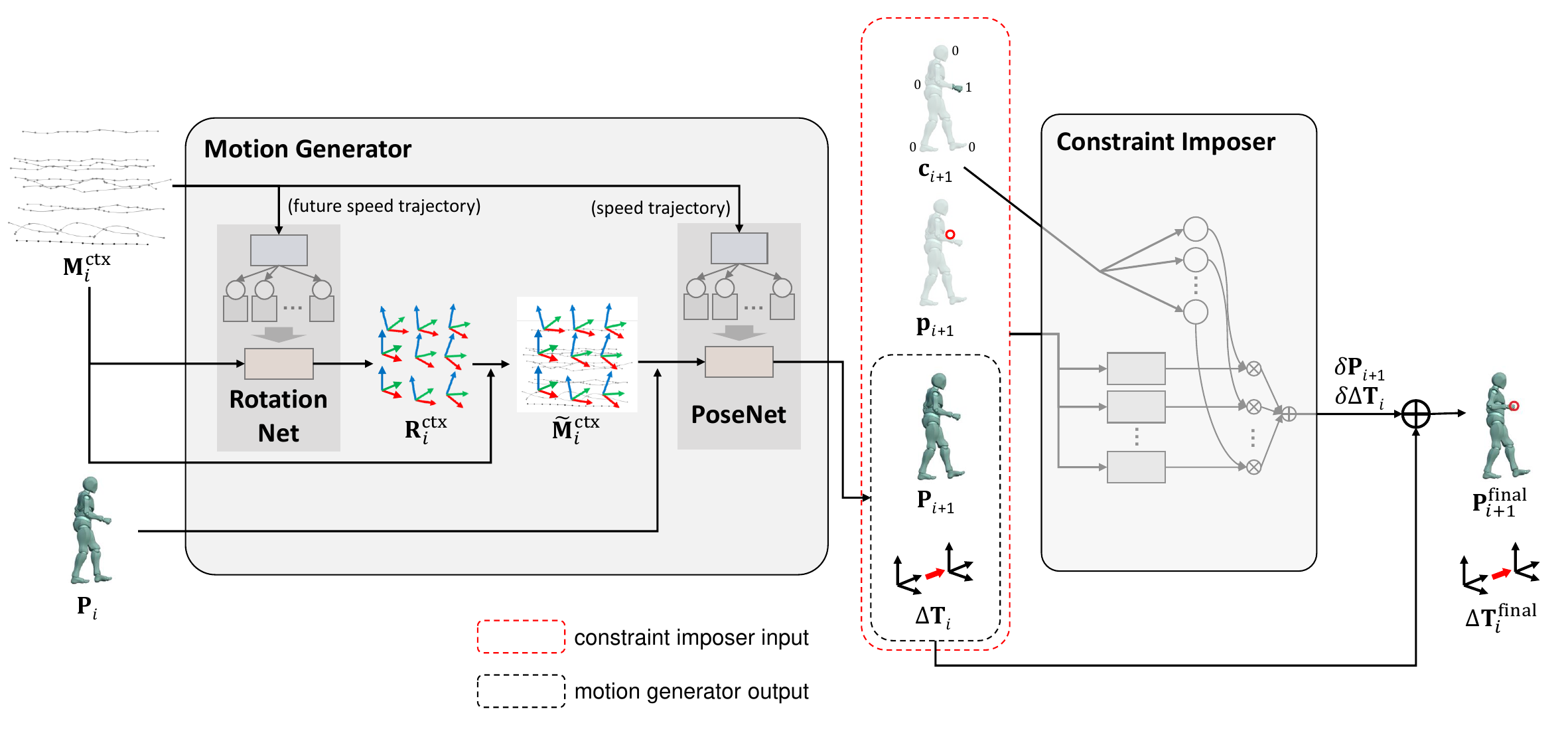}
\caption{Overview of NMP system architecture. The motion generator processes the context motion path $\mathbf M_i^\mathrm{ctx}$ and current pose $\mathbf P_i$ to output the next-frame pose $\mathbf P_{i+1}$ and character coordinate update $\Delta \mathbf T_i$. The constraint imposer computes the adjustment $\delta \mathbf P_{i+1}$ and $\delta \Delta \mathbf T_i$ based on user-defined constraints $\mathbf c_{i+1}$ and $\mathbf p_{i+1}$, which is then added to $\mathbf P_{i+1}$ and $\Delta \mathbf T_i$ to generate the final pose $\mathbf P_{i+1}^\textrm{final}$ and update $\Delta \mathbf T_i^\textrm{final}$.
\textcolor{ysrev2}{The constraint-adjusted pose is fed back as the current pose for the next autoregressive step, allowing its effect to propagate to subsequent frames.}
}
\label{fig:architecture}
\end{figure*}

The motion generator is designed to synthesize plausible motion that is consistent with the context implied by the user-specified path. To this end, it uses the path as a contextual cue rather than an exact trajectory to be strictly followed,
favoring realistic motion patterns learned from data over strict path adherence, even when the edited paths are coarse or partially unrealistic.
Our motion generator, inspired by Starke et al.~\cite{starke_neural_2021}, takes as input the context motion path $\mathbf M_i^\mathrm{ctx}$ along with the current pose $\mathbf{P}_i$, and outputs the next pose $\mathbf{P}_{i+1}$ and character coordinate update $\Delta \mathbf{T}_i$ (Figure~\ref{fig:architecture}).

A core component of our motion generator is RotationNet.
Motion generation from position-only paths is inherently underspecified under deterministic regression, causing direct mapping to collapse toward averaged, over-smoothed poses.
RotationNet resolves this ambiguity by inferring plausible rotation trajectories from positional context without requiring orientation input, thereby enabling intuitive and expressive position-only editing.
Unlike prior work, our context motion path $\mathbf M_i^\mathrm{ctx}$ contains only position data. RotationNet predicts rotation features $\mathbf R_i^\mathrm{ctx}$ from these positions, and PoseNet uses $\mathbf M_i^\mathrm{ctx}$, $\mathbf R_i^\mathrm{ctx}$, and $\mathbf{P}_i$ to generate the next-frame pose.
In addition, $\mathbf O_i^\mathrm{ctx}$ is defined in full 3D space, allowing the model to handle uneven terrain. By estimating terrain height from mocap data, we incorporate elevation changes into training, enabling the generator to adapt motions to new surfaces.

\subsection{Input and Output}
The input $\mathbf X_i^\mathrm m$ is defined as follows:
\begin{equation}
    \mathbf X_i^\mathrm m = \{ \mathbf M_i^\mathrm{ctx}, \mathbf P_i \}, \quad \mathbf M_i^\mathrm{ctx} = \{ \mathbf O_i^\mathrm{ctx}, \mathbf J_{i,1}^\mathrm{ctx}, ..., \mathbf J_{i,N}^\mathrm{ctx} \}.
\end{equation}
Here, $\mathbf O_i^\mathrm{ctx}$ and $\mathbf J_{i,j}^\mathrm{ctx}$ represent the context movement path and context joint paths, respectively, sampled over one second before and after frame $i$ from $\mathbf O^\mathrm{full}$ and $\mathbf J_{j}^\mathrm{full}$, while $\mathbf P_i$ denotes the current pose. 
All components are expressed in the character coordinate system $\{i\}$ at frame $i$, which is defined as the character's root coordinate system projected onto the ground.
Following prior work \cite{zhang_mode-adaptive_2018,starke_local_2020,starke_neural_2021}, we use a ±1s context window for $\mathbf M_i^\mathrm{ctx}$, which provides sufficient local motion context while maintaining low-latency per-frame inference.
Details on the input $\mathbf X_i^\mathrm m$ are provided in the Section~II of the supplementary document.

The output $\mathbf Y_i^\mathrm m$ is defined as follows:
\begin{equation}
    \mathbf Y_i^\mathrm m = \{ \mathbf R_i^\mathrm{ctx}, \mathbf P_{i+1}, \Delta \mathbf T_i \},
\end{equation}
where $\mathbf R_i^\mathrm{ctx}$ represents the rotations of the character coordinate and joints along $\mathbf M_i^\mathrm{ctx}$, expressed in $\{i\}$. It is predicted by RotationNet and used as an intermediate result.
The output pose $\mathbf P_{i+1}$, expressed in $\{i+1\}$, and the character coordinate update $\Delta \mathbf T_i$ are produced by PoseNet.
$\Delta \mathbf T_i$ captures the change in horizontal position and yaw rotation between frames, excluding height, which is determined directly from the terrain during runtime.

\subsection{Network Architecture}

While rotations are essential for fully representing human poses, including them in editable motion paths complicates the process. Deformations such as bending or scaling make it difficult to determine how rotations should adapt, and manually specifying them burdens the user.

To address this,
RotationNet predicts rotation trajectories $\mathbf R_i^\mathrm{ctx}$ from the context motion path $\mathbf M_i^\mathrm{ctx}$, which includes positions and velocities derived from them. These are combined into an extended motion path $\tilde{\mathbf M}_i^\mathrm{ctx}$ used by PoseNet. This preserves an intuitive position-only editing interface while enriching expressiveness.

RotationNet uses a parameter-blended mixture of experts.
The gating network takes joint speed trajectories from $\mathbf M_i^\mathrm{ctx}$ and outputs blending weights.
PoseNet takes $\tilde{\mathbf M}_i^\mathrm{ctx}$ and $\mathbf P_i$ as input, and outputs $\mathbf P_{i+1}$ and $\Delta \mathbf T_i$.  
It shares the same MoE structure as RotationNet, but its gating network uses only the joint speed trajectories for the future one second. 

\subsection{Training}

To construct the training data, input $\mathbf X_i^\mathrm m$ and output $\mathbf Y_i^\mathrm m$ are generated for every frame in the motion dataset.  
$\mathbf M_i^\mathrm{ctx}$ is calculated from a two-second interval centered at frame $i$ in the motion clip.  
Most elements in $\mathbf X_i^\mathrm m$ and $\mathbf Y_i^\mathrm m$ can be directly derived from the motion clip, but the height of $\mathbf O_i^\mathrm{ctx}$ (the root trajectory projected onto the terrain) requires estimation due to the lack of terrain height information in the motion capture data.  
We apply the same terrain estimation method as used when loading the full-body motion path to compute its height.

RotationNet and PoseNet are trained end-to-end simultaneously, utilizing the mean square error between the predicted output and ground truth output as the loss function.

\subsection{Runtime Processing}
At each frame during runtime, $\mathbf M_i^\mathrm{ctx}$ is constructed by merging the future portion from the input motion path with the history-based past portion from the character's previously generated motion.
This allows $\mathbf M_i^\mathrm{ctx}$ to guide the character back towards the input motion path when it deviates, resulting in a smooth motion that closely follows the input path.
If $\mathbf M_i^\mathrm{ctx}$ is only from the input motion path, the generated motion may tolerate some deviation up to a certain point, then abruptly align with the input path.
This often leads to increased jitter and abnormal postures.

\section{Constraint Imposer}

As a consequence of prioritizing globally plausible, context-aware motion under coarse or imperfect user edits,
the motion generator does not strictly enforce precise spatial constraints. As a result, while the generated motion remains realistic, individual joints may deviate from user-specified paths when strict adherence would compromise motion plausibility.
In contrast, practical animation authoring often requires precise, intent-driven control over specific joints—for example, ensuring that a hand reaches a target object or a foot steps on a designated location at a specific time. These requirements are typically sparse, local in time, and not well represented in the motion data distribution. To resolve this structural conflict between global motion realism and precise constraint satisfaction, we introduce the Constraint Imposer as a corrective layer over the generator’s output motion.

At its core lies our proposed Explicit-Weight Sparse Expert Model (EW-SEM) structure, which uses explicit weights instead of learned gating to ensure 
deterministic and constraint-specific pose adjustments aligned with user-specified end-effectors—an important property for predictable, frame-by-frame editing.
At each frame, the constraint imposer takes the motion generator's output pose, the constraint strength for each end effector, and the target constrained positions as inputs, and outputs an adjusted pose (Figure~\ref{fig:architecture}).

\subsection{Input and Output}
The input to the constraint imposer at frame $i$, denoted as $\mathbf X_i^\mathrm c$, is as follows:
\begin{equation}
    \mathbf X_i^\mathrm c = \{ \mathbf c_{i+1}, \mathbf p_{i+1}, \mathbf P_{i+1}, \Delta \mathbf T_i\},
\end{equation}
where $\mathbf c_{i+1} \in [0,1]^E$ and $\mathbf p_{i+1} \in \mathbb{R}^{3E}$ represent the constraint strength and target positions of each end effector at frame $i+1$, expressed in $\{i+1\}$. We use $E = 5$ end effectors: both hands, both feet, and the head.
Constraint strength, defined as a continuous value between 0 and 1 rather than a binary flag, allows the influence of constraints to gradually fade in nearby unconstrained frames, enabling smooth transitions between constrained and unconstrained intervals.
Both $\mathbf P_{i+1}$ and $\Delta \mathbf T_i$ are outputs from the motion generator.
Specifically, $\mathbf P_{i+1}$ serves as the base pose at frame $i+1$ from which constraints are applied,
while $\Delta \mathbf T_i$ represents the base character coordinate update during the transition from frame $i$ to $i+1$. 
Providing the base pose as input makes the resulting poses more deterministic and predictable \cite{agrawal_pose-and-skeleton_2023}.

The output $\mathbf Y_i^\mathrm c$ is defined as follows:
\begin{equation}
    \mathbf Y_i^\mathrm c = \{ \delta \mathbf P_{i+1}, \delta \Delta \mathbf T_i\},
\end{equation}
where $\delta \mathbf P_{i+1}$ and $\delta \Delta \mathbf T_i$ are the differences to be added to the base pose and the base character coordinate update, respectively.
The final pose $\mathbf{P}_{i+1}^\textrm{final}$ and the final character coordinate update $\Delta \mathbf{T}_i^\textrm{final}$ generated by the NMP system are computed as follows:
\begin{equation}
    \mathbf P_{i+1}^\textrm{final} = \mathbf P_{i+1} + \delta \mathbf P_{i+1}, 
    \quad
    \Delta \mathbf T_i^\textrm{final} = \Delta \mathbf T_i\ + \delta \Delta \mathbf T_i.
\end{equation}

\subsection{Network Model}

\begin{figure}[t]
  \centering
  \subfigure[Explicit-Weight Sparse Expert Model (EW-SEM)]{
    \includegraphics[trim=230 60 215 60, clip, width=.45\columnwidth]{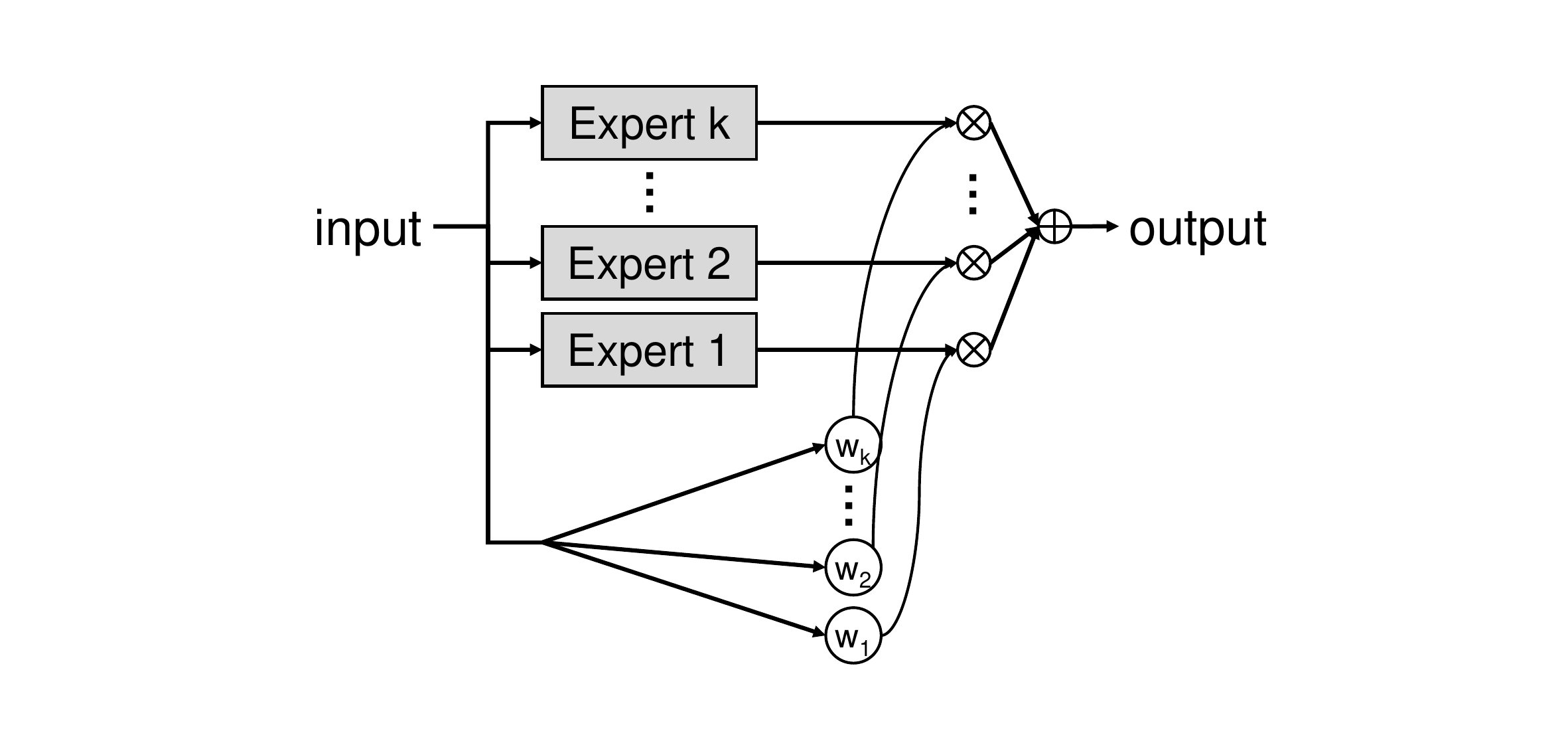}%
    \label{fig:ew-sem}
    }
  \subfigure[Ouput-Blended MoE (OB-MoE)]{
    \includegraphics[trim=230 60 215 60, clip, width=.45\columnwidth]{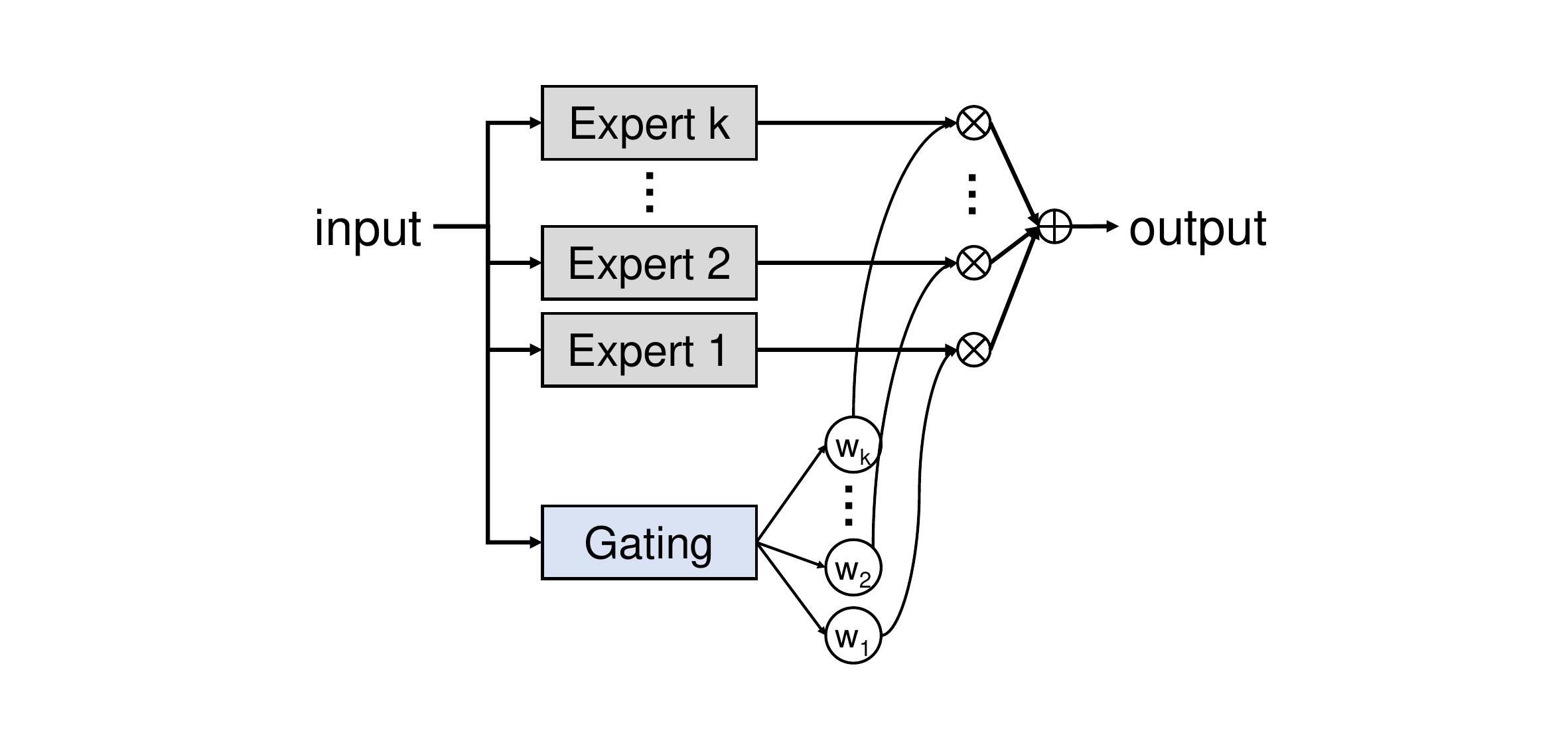}%
    \label{fig:ob-moe}
    }
  \caption{
    Comparison of the proposed (a)  Explicit-Weight Sparse Expert
Model and the conventional (b) Output-Blended MoE structures.
	}
    \label{fig:moe}
\end{figure}

We propose an Explicit-Weight Sparse Expert Model (EW-SEM) that uses the same number of expert networks as the end effectors.
Each expert is paired with a corresponding end effector, and the pose adjustment is calculated as a weighted sum of the expert outputs, with each output scaled by its respective constraint strength $\mathbf c_{i+1}$.
It can be considered a variant of the output-blended MoE (Figure~\ref{fig:moe}).
During training, EW-SEM leverages explicitly assigned blending weights to clarify the role of each expert.
For instance, in the case of our constraint imposer, the blending weights for each expert output is assigned based on the corresponding constraint strength.
This ensures that each expert learns to output pose adjustments that satisfy the constraint position of its respective end effector.

In our constraint imposer, each expert receives the same input,
which includes all the information required by all experts and the
full set of blending weights. While the explicitly assigned blending
weights specify the role of each expert, this setup ensures that each
expert is also aware of the outputs of other experts.

\subsection{Preparation of Training Data}

The constraint imposer constructs its training data differently from the motion generator and is trained independently.
To construct $\mathbf X_i^\mathrm c$, $\mathbf P_{i+1}$ and $\Delta \mathbf T_i$ are extracted from a random frame of the motion dataset.
Constraint position $\mathbf p_{i+1}$ is taken from another random frame.
Since this position comes from actual motion data, it can be considered within the general range of motion.
The constraint strength $\mathbf c_{i+1}$ is randomly set such that each dimension corresponding to each end effector has a 35\% probability of being 1, and a 65\% probability of being 0. Training with random intermediate strengths (0–1) failed to sufficiently satisfy the constraints, likely because all five experts often had nonzero values, limiting learning to five-constraint cases and making expert roles unclear. In contrast, training with only 0 or 1 produced stable results even for intermediate strengths.

\subsection{Losses}

We adopt an approach similar to 
\cite{agrawal_pose-and-skeleton_2023} that preserve the base pose.  
Since the base pose is sourced from the dataset, 
generating poses close to it can ensure a certain level of naturalness. 
Furthermore, preserving base pose can help mitigate the artifacts that the occur when the output poses between adjacent frames may not be smoothly connected due to per-frame motion generation.
With this approach, we train the constraint imposer using the following loss function:
\begin{equation}
    \mathcal L = \lambda_{\text{con}} \mathcal L_{con} + \lambda_{\text{pp}}\mathcal L_{pp} + \lambda_{\text{cup}}\mathcal L_{cup}
\end{equation} 
\begin{equation}
    \begin{aligned}
        \mathcal L_{con} &= \mathbf M_{c} \otimes MSE(\mathbf{p}_{i+1}^\textrm{final}, \mathbf{p}_{i+1}) \\ 
        \mathcal L_{pp} &= \overline {\mathbf M_{c}} \otimes MSE(\mathbf{R}_{i+1}^\textrm{base}, \mathbf{R}_{i+1}) \\ 
        \mathcal L_{cup} &= MSE(\Delta \mathbf T_i^\textrm{final}, \Delta \mathbf T_i),
    \end{aligned}
\end{equation}
where $\mathbf{p}_{i+1}^\textrm{final}$ and $\mathbf{R}_{i+1}^\textrm{final}$ are derived from the final pose $\mathbf{P}_{i+1}^\textrm{final}$ while $\mathbf{R}_{i+1}$ is joint rotations from the base pose. 
$\mathcal L_{con}$ is computed for the constrained joints, and $\mathcal L_{pp}$ is computed for all the other joints, using a mask value $\mathbf M_{C}$, which is 1 when $\mathbf{c}_{i+1}^{j}$ is not zero, and 0 otherwise. 
Those are inspired by \cite{agrawal_pose-and-skeleton_2023}, but we compute $\mathcal L_{con}$ using only position (as constraints are position-based), and $\mathcal L_{pp}$ using only orientation to allow more flexibility in the generated pose.
$\mathcal L_{cup}$ is incorporated to preserve the character coordinate update as well.

\subsection{Runtime Processing}

During runtime, the constraint imposer takes the constraint strength which is specified by users and the constraint target position derived from the position of the point on input motion path as inputs. 
The constraint strength can be specified through the constraint operation described in the next section.

\subsection{Automatic Contact Preservation}
\label{sec:acp}

We propose an automatic contact preservation (ACP) mechanism using the constraint imposer, based on its ability to enforce the position of specific end effectors at specific times. This mechanism ensures that end effectors in contact with the ground in the source motion path remain at their contact positions after editing.

\begin{figure}[t]
    \centering
    \subfigure[Source motion path]{
        \includegraphics[trim=160 50 160 50, clip, width=.48\columnwidth]{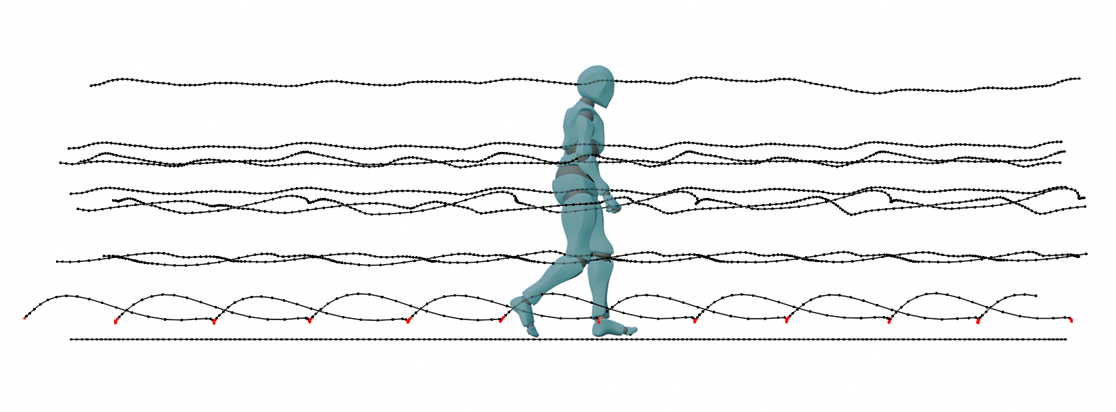}
        }
    \subfigure[Edited (scaled) motion path]{
        \includegraphics[trim=250 50 250 50, clip, width=.8\columnwidth]{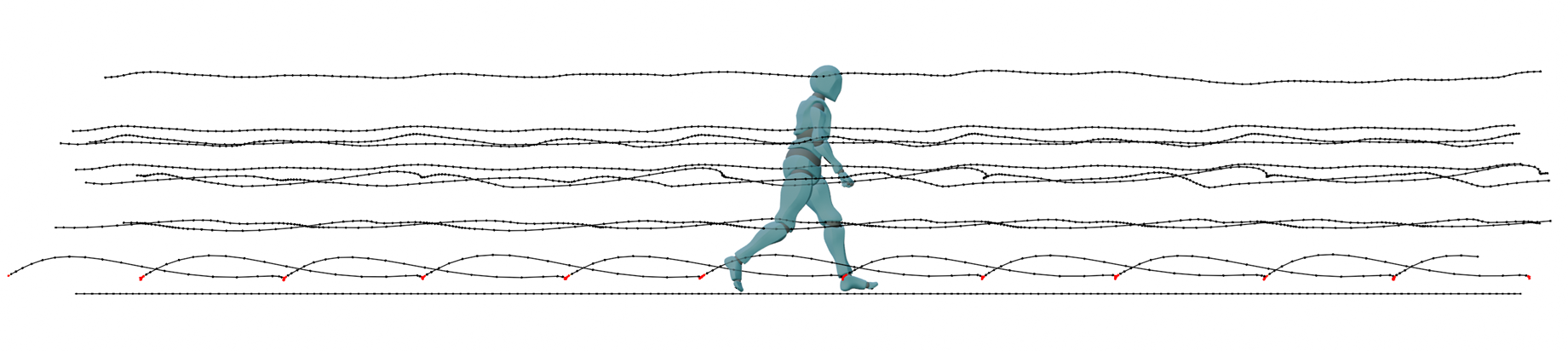}
        }
    \caption{
        Example of automatic contact preservation.
        Foot contact points in the source motion path are retained after editing.
        Red markers indicate contact constraints.
    }
    \label{fig:contact-preservation}
\end{figure}

When the source motion path is loaded, constraint strengths of 1 are automatically assigned to contact frames for each end effector, with constraint positions set to the corresponding points on their joint paths. Contact frames are identified as frames where the end effector's velocity remains below a threshold (0.4 m/s in our experiments).
During editing, the same contact frames are preserved, and only the constraint positions are updated to match the new joint path. These are passed to the constraint imposer, preventing foot sliding artifacts in the generated motion (Figure~\ref{fig:contact-preservation}).

This works because our path editing is designed to preserve the original motion's characteristics, such as contact timing, rather than create entirely new actions. If the user wants to significantly alter the motion, they can disable the automatically assigned constraints.

\section{NMP Operations}

Our NMP operations allow users to edit and compose full-body motion paths while preserving structure and timing. 
Their core operations are summarized below, with details provided in Section~III of the supplementary document.

\begin{figure*}
    \centering
    \subfigure[Edit (bend)]{
       \includegraphics[trim=0 100 0 90, clip, width=.60\columnwidth]{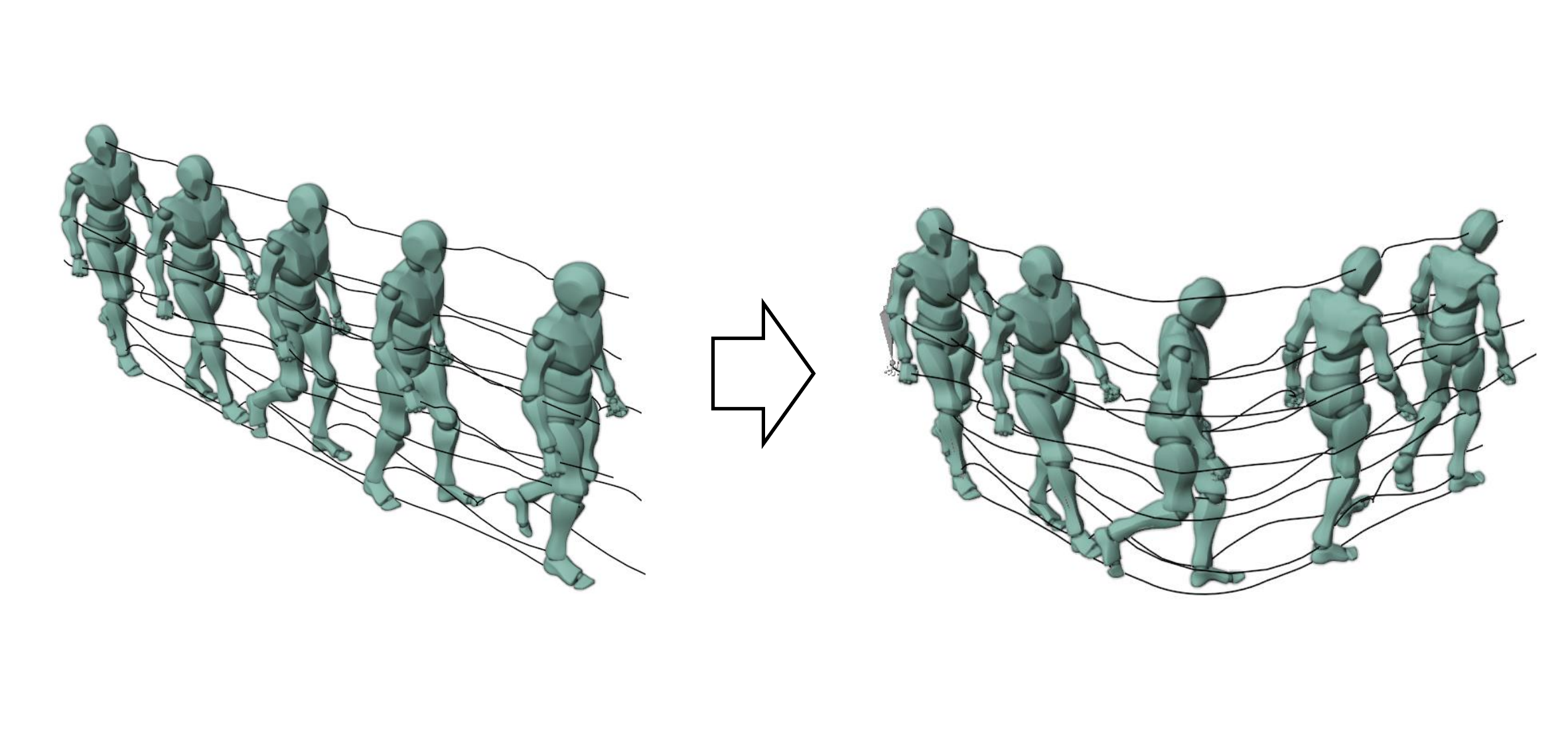}
        \label{fig:manip-edit}
    }
    \subfigure[Split/Concatenate]{
      \includegraphics[trim=0 55 0 50, clip, width=.60\columnwidth]{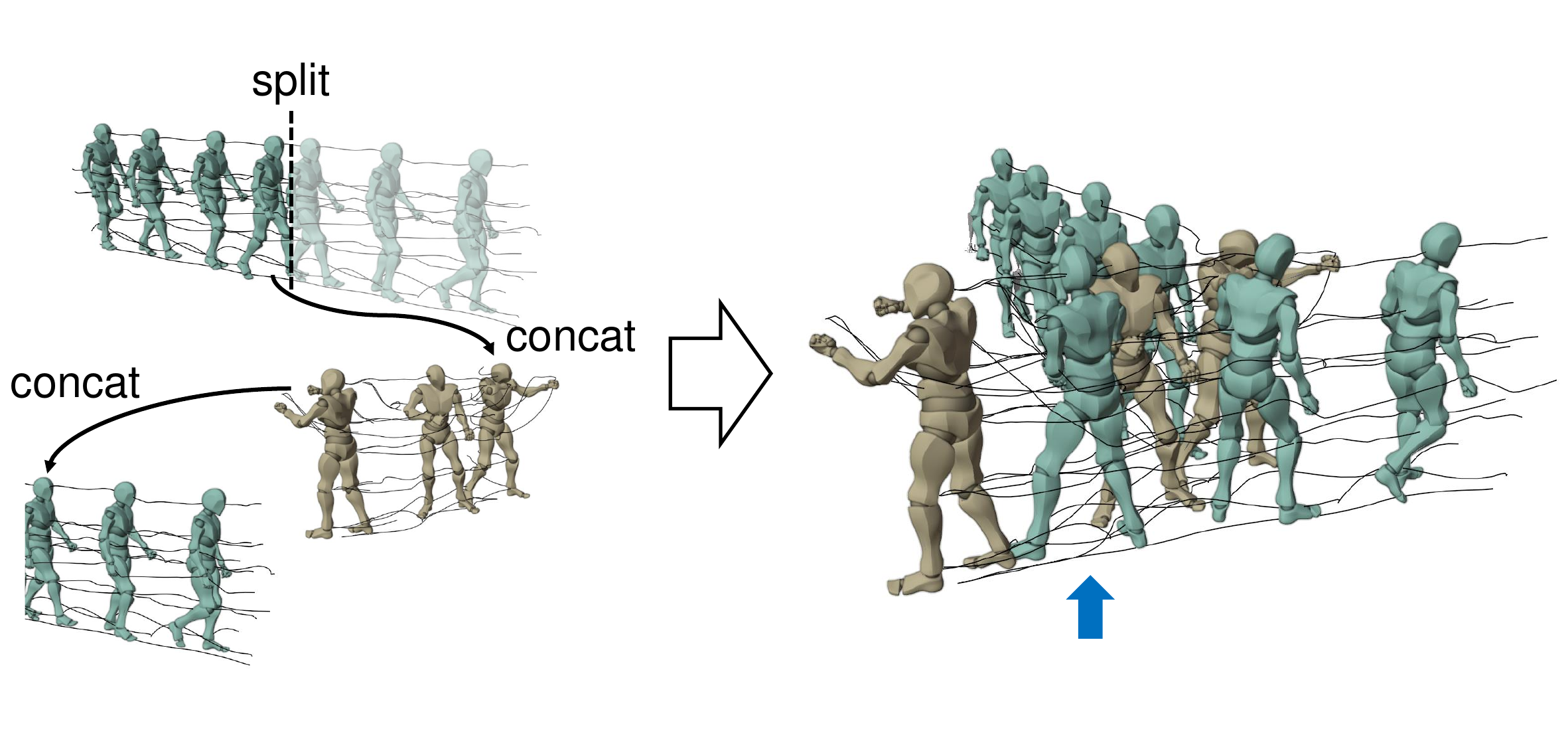}
        \label{fig:manip-split}
    }
    \subfigure[Mix]{
       \includegraphics[trim=0 60 0 55, clip, width=.60\columnwidth]{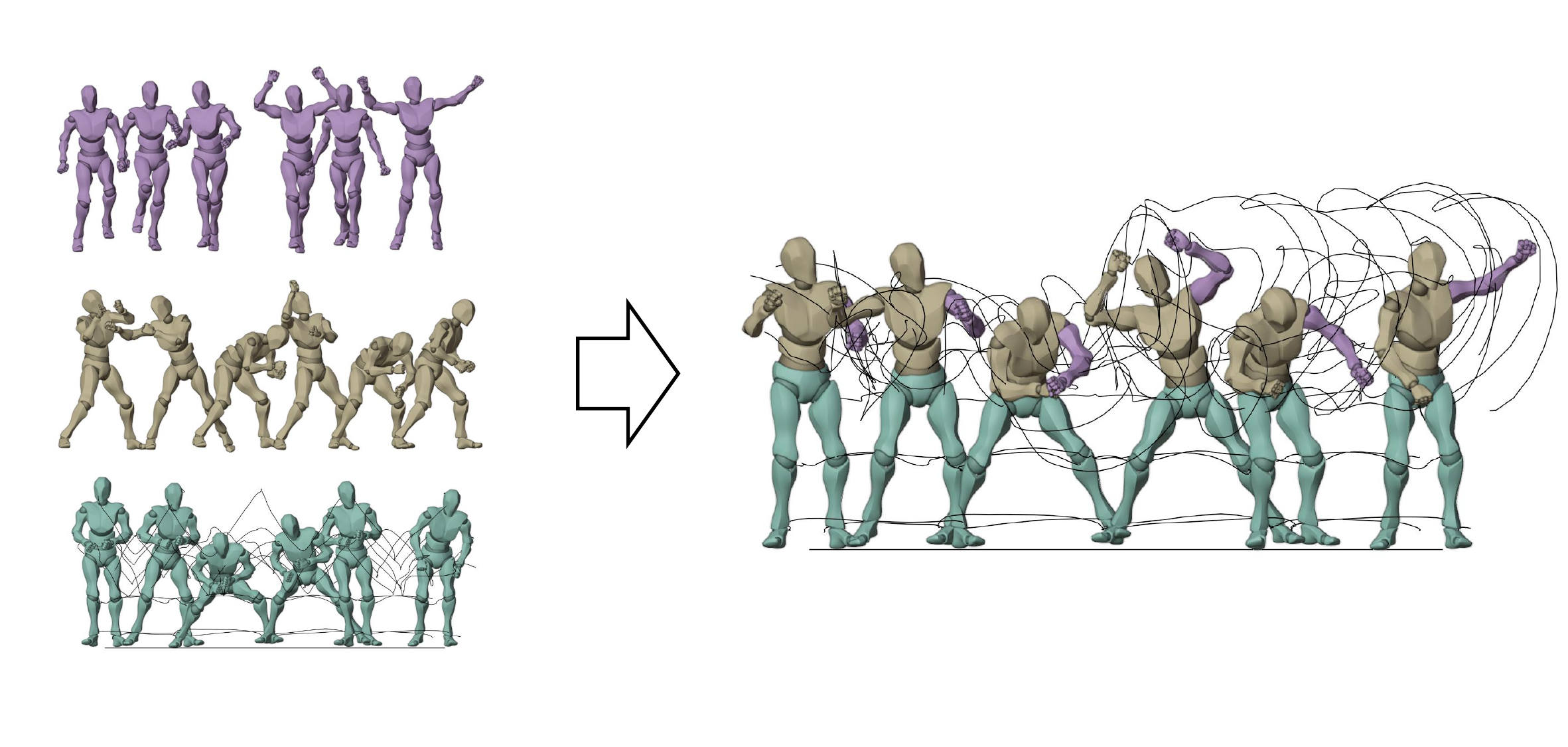}
        \label{fig:manip-mix}
    }
    \\
    \subfigure[Clone]{
       \includegraphics[trim=0 55 0 10, clip, width=.60\columnwidth]{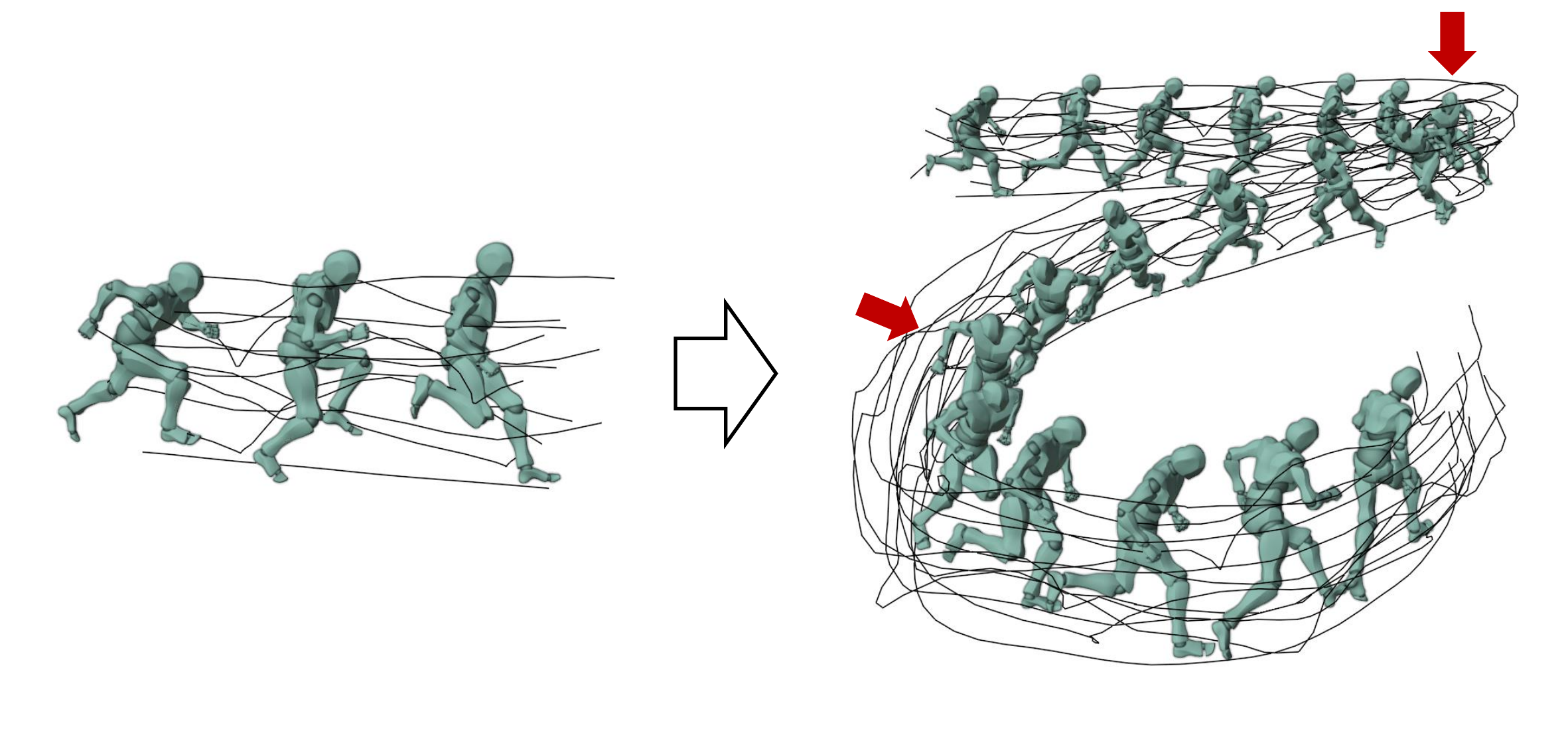}
        \label{fig:manip-clone}
    }
    \subfigure[Adapt]{
       \includegraphics[trim=0 100 0 130, clip, width=.60\columnwidth]{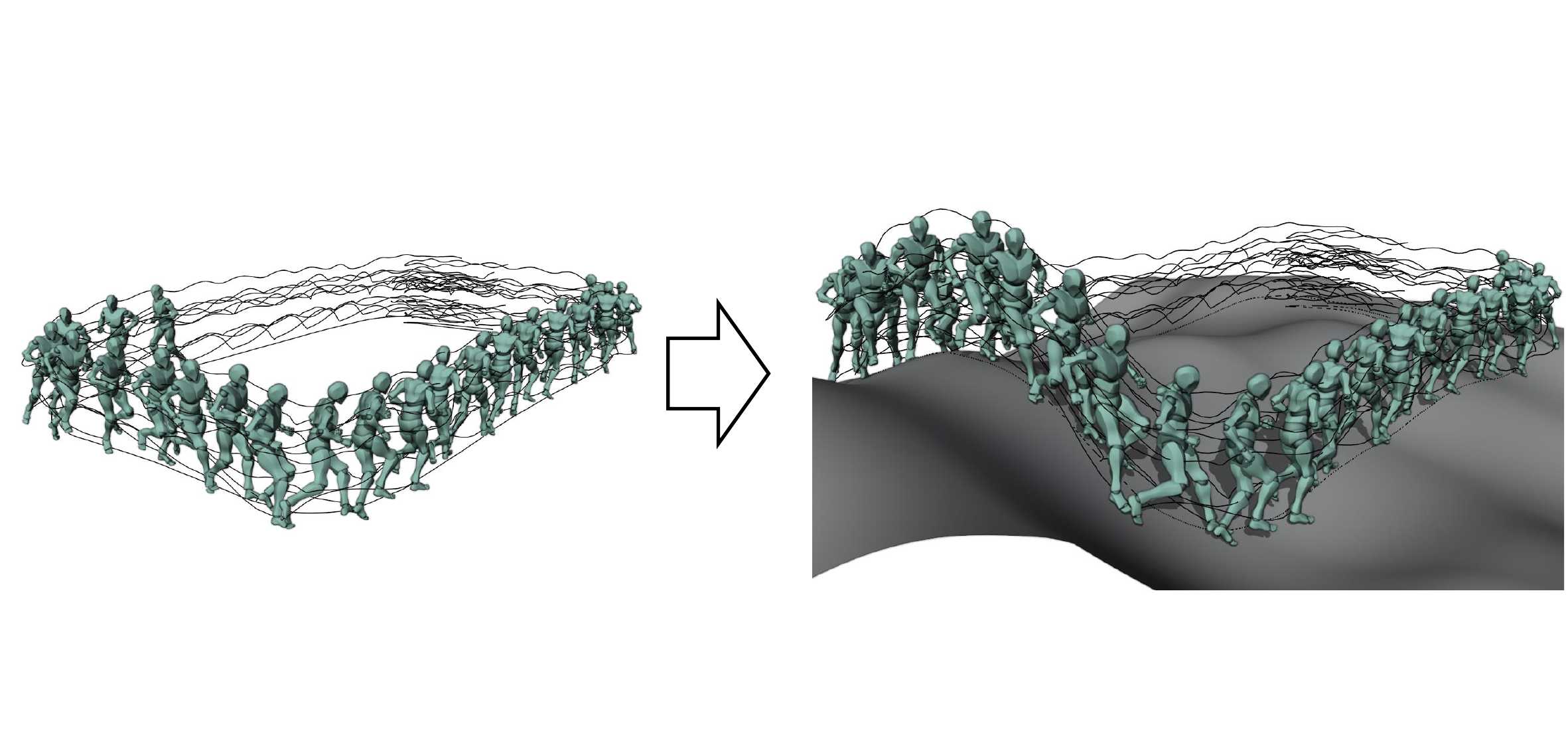}
        \label{fig:manip-adapt}
    }
    \subfigure[Constrain]{
       \includegraphics[trim=0 170 0 170, clip, width=.60\columnwidth]{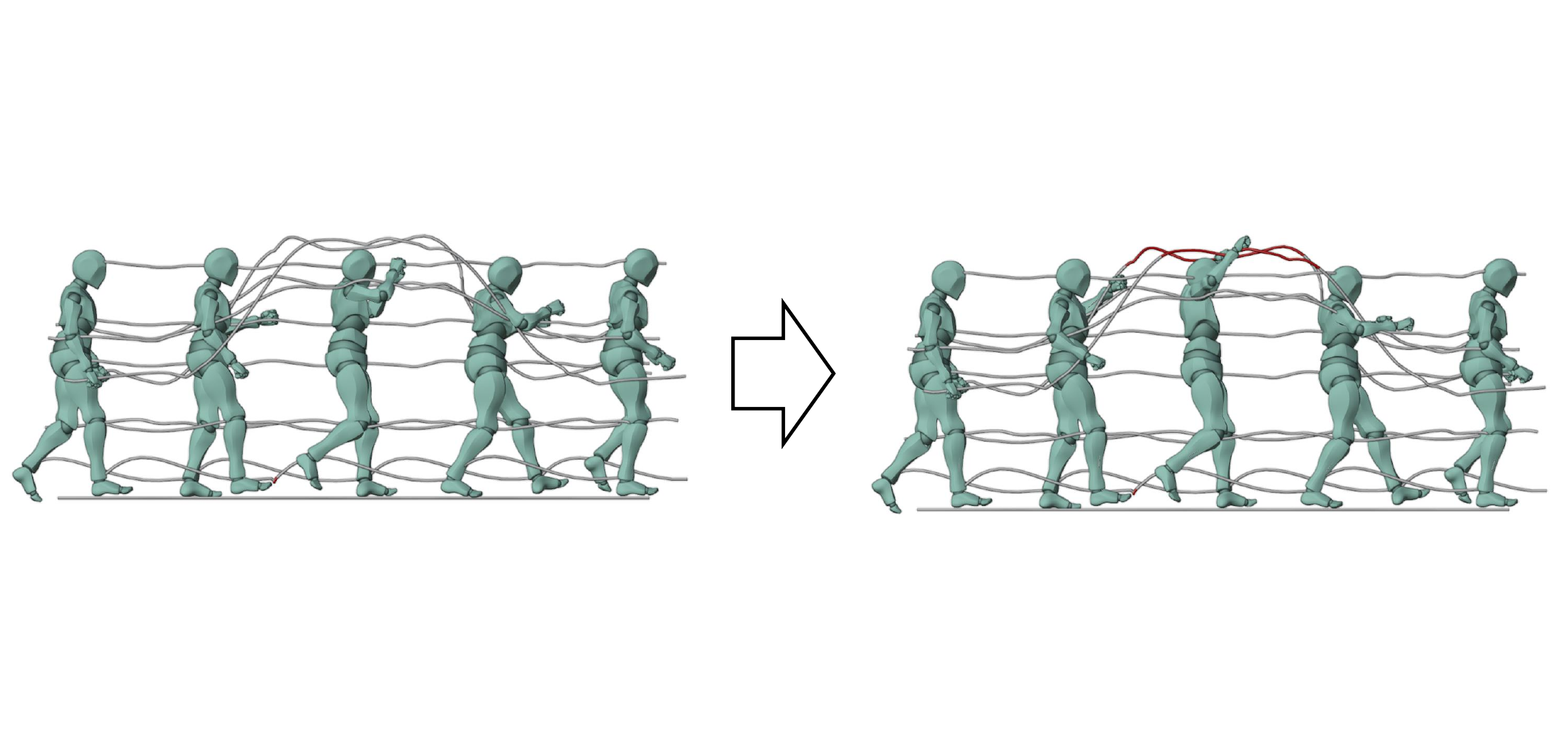}
        \label{fig:manip-constraint}
    }
    \\
    \subfigure[Insert]{
       \includegraphics[trim=0 170 0 170, clip, width=1.60\columnwidth]{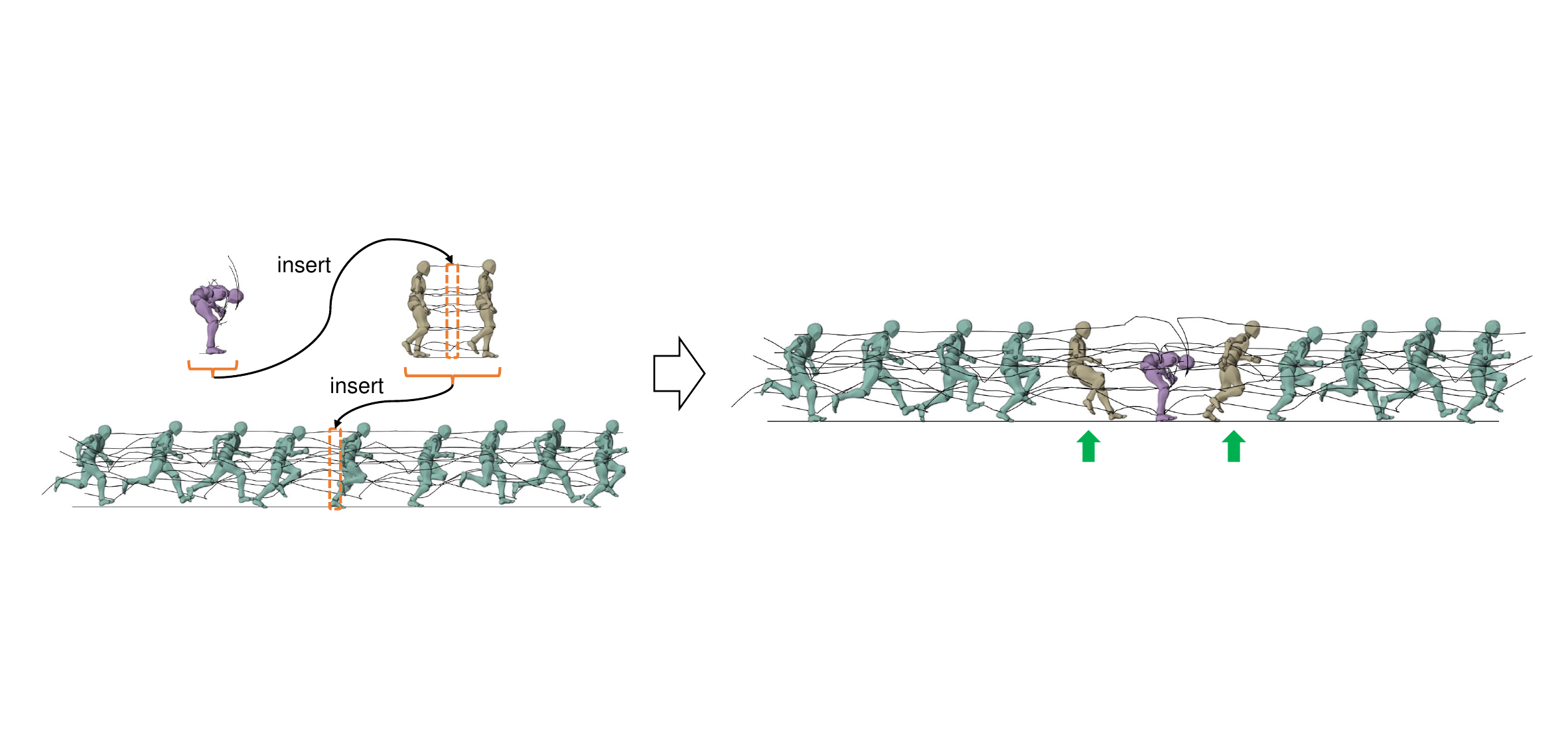}
        \label{fig:manip-insert}
    }
    \caption{
    NMP operations and their results.
    In the results (to the right of the outlined black arrows), 
    various context-appropriate movements emerge, such as turning backward (blue arrow), leaning into curves (red arrows), and tilting for deceleration or acceleration (green arrows), which are absent in the source motions.
    The entire body or individual parts of a character from different source motion paths are displayed in different colors.}
    \label{fig:nmp-operations2}
\end{figure*}

\textbf{Edit:} Users can select which path to edit and over which time interval, using the same method as selecting vertices in modeling tools, where commands such as move, rotate, bend, and others can be applied (Figure~\ref{fig:manip-edit}).

\textbf{Split, Concatenate, Insert:} Users can split and concatenate full-body motion paths to create new motion sequences (Figure~\ref{fig:manip-split}). Additionally, by using the Insert, one full-body motion path can be inserted into another (Figure~\ref{fig:manip-insert}).

\textbf{Mix:} Users can mix two full-body motion paths by interactively overlaying selected segments from the source motion path onto the corresponding joints in the target motion path (Figure~\ref{fig:manip-mix}).

\textbf{Adapt to Terrain:} Users can easily adapt a source motion path to various terrains by relocating it onto mesh surfaces (Figure~\ref{fig:manip-adapt}).

\textbf{Clone along a Path:} Users can synthesize a motion along a target movement path by cloning the user-selected cycle of a source motion path on the target path (Figure~\ref{fig:manip-clone}). Target paths are typically drawn on the mesh surface using tools in authoring software, such as the `Grease Pencil' in Blender.

\textbf{Constrain:} 
Users simply specify the points on the motion path to be constrained via intuitive actions (e.g., selection, brushing), and the system assigns a default constraint strength of 1 .
To ensure smooth transitions, the strengths are interpolated over time. This design supports stable, intuitive editing without the risk of poor manual input.

\section{Experiments}

\subsection{Implementation and Training Details}
\label{sec:details}

The motion generator and constraint imposer were both trained on a retargeted version of the LaFAN1 dataset \cite{harvey_robust_2020}, tailored to our character.
This dataset comprises 77 sequences and 496,672 frames at \SI{30}{fps} (approximately 4.6 hours), with around 23\% of the motions involving uneven terrains or obstacles, making it well-suited for training our motion generator for both flat-surface and terrain-adaptive motions.

Our RotationNet and PoseNet are implemented as three-layer fully connected networks (two hidden layers). Both use ELU activations, with 512 units in each hidden layer. Their gating networks have a hidden size of 128 units and use the same number of layers and the same activation as the main networks.
Each expert of the constraint imposer is a three-layer fully connected networks with ReLU activations; each hidden layer has 256 units.
We used eight experts in both model, a choice that \cite{zhang_mode-adaptive_2018} showed generally performs well for character motion modeling.

The motion generator's training process, spanning 300 epochs, took about 7.8 hours using a single Nvidia Titan RTX GPUs, with the AdamW optimizer configured with an initial learning rate of $1.0 \times 10^{-4}$, a weight decay rate of $2.5 \times 10^{-3}$, and a batch size of 256 with random batch sampling.
Similarly, while the constraint imposer was trained independently of the motion generator, it utilized the same dataset and training configuration, including optimizer type, learning rate, weight decay rate, and batch size.
Its training process, also running for 300 epochs, required approximately 11 hours on a single Nvidia Titan RTX GPU.

All qualitative results, demonstration videos, and runtime evaluations
were generated in Blender using the trained model on a desktop equipped
with an Intel i5-13600KF CPU and an NVIDIA GeForce RTX 3070 GPU.

\begin{figure}
\centering
\includegraphics[trim=10 210 0 210, clip, width=1.\columnwidth]{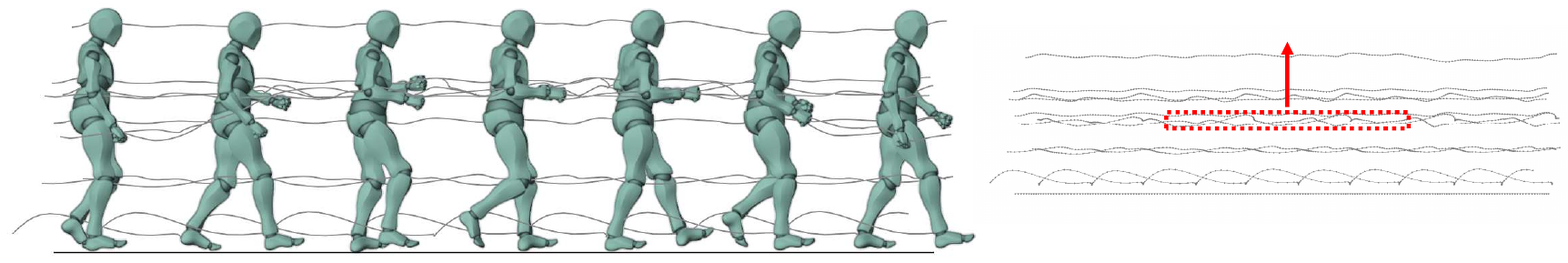}
\\
\includegraphics[trim=10 210 0 210, clip, width=1.\columnwidth]{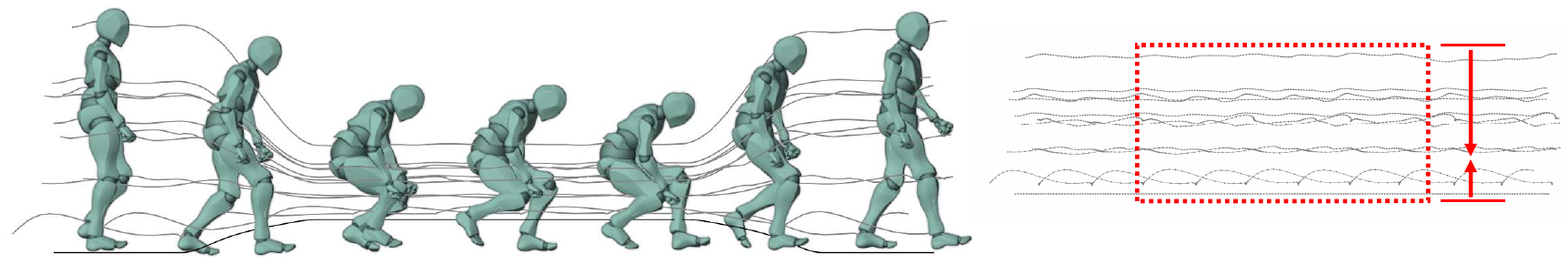}
\\
\includegraphics[trim=10 210 0 210, clip, width=1.\columnwidth]{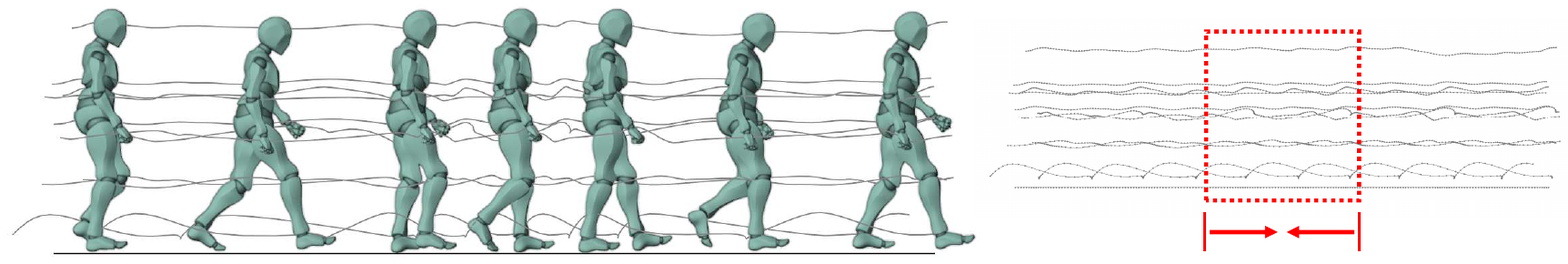}
\\
\includegraphics[trim=10 210 0 210, clip, width=1.\columnwidth]{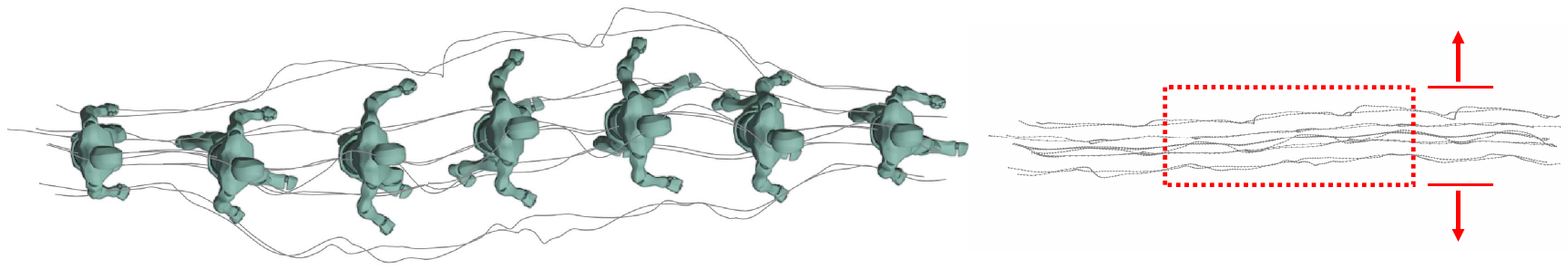}
\caption{Results from various edits of the same walking motion path. The shapes on the right illustrate the selected areas on the path and the corresponding edits.}
\label{fig:result-edit}
\end{figure}

\begin{figure}
    \centering
    \subfigure[Original path]{
        \includegraphics[height=0.21\columnwidth,clip]{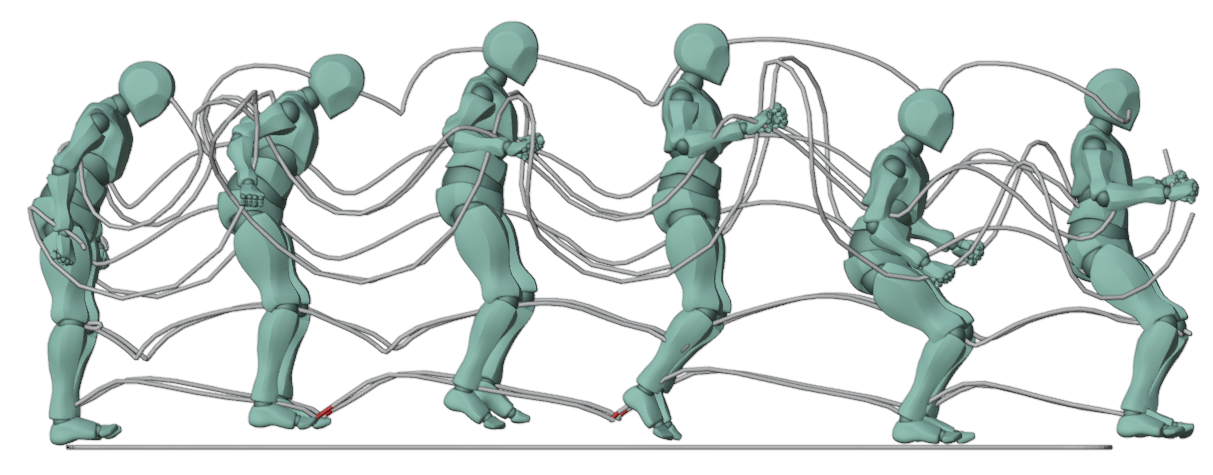}
        \label{fig:hopping-original}
    }
    \subfigure[Edited - compressed path]{
        \includegraphics[height=0.23\columnwidth,clip]{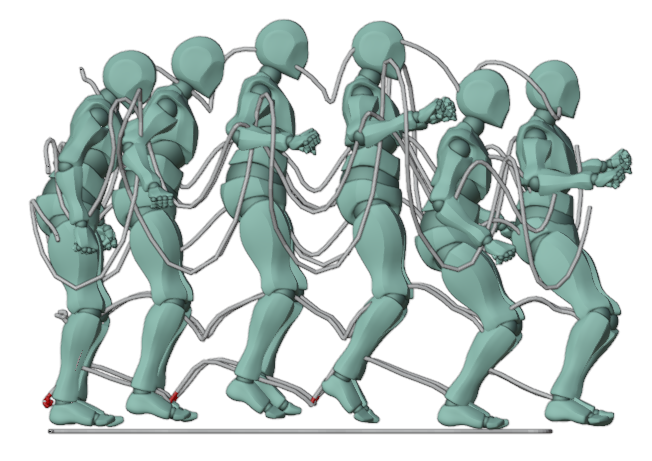}
        \label{fig:hopping-compressed}
    }
    \subfigure[Edited - stretched path]{
        \includegraphics[height=0.21\columnwidth,clip]{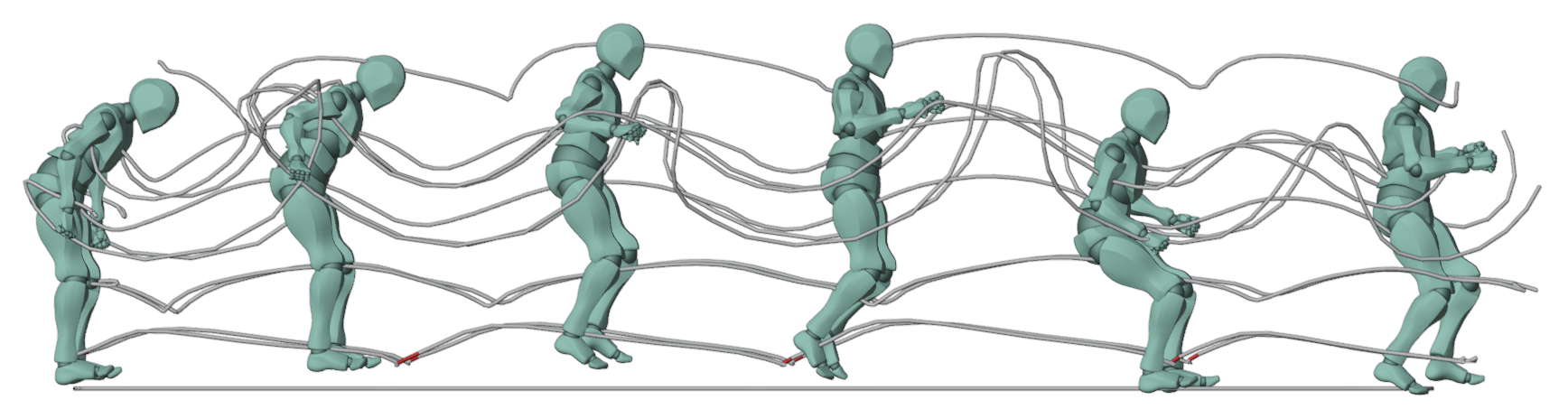}
        \label{fig:hopping-stretched}
    }
    \subfigure[Edited - raised path]{
        \includegraphics[height=0.21\columnwidth,clip]{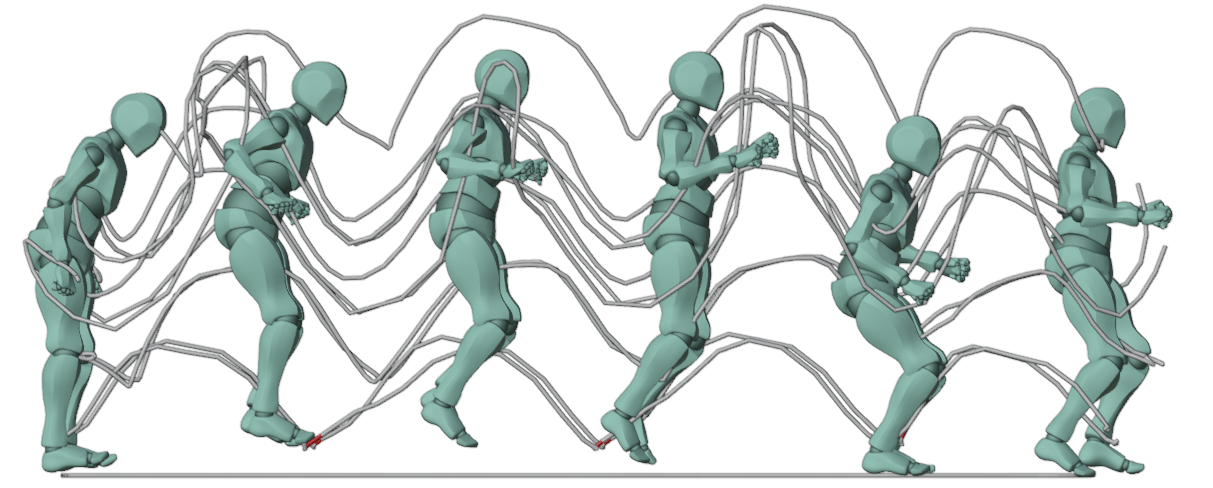}
        \label{fig:hopping-raised}
    }    
    \subfigure[Edited - curved path]{
        \includegraphics[height=0.21\columnwidth,clip]{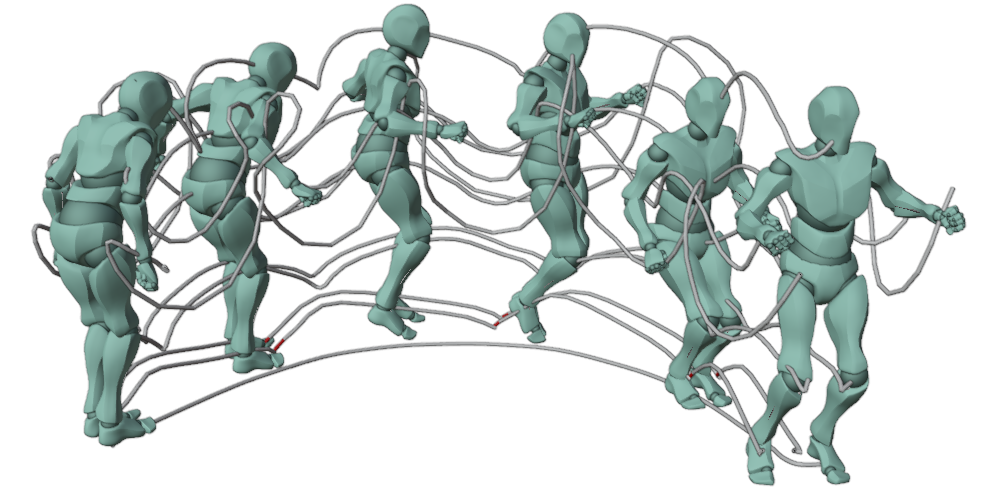}
        \label{fig:hopping-curved}
    }        
    \caption{
    Results from various edits applied to a hopping motion path, illustrating
the system’s behavior on motions with airborne phases.
    }
    \label{fig:result-jump-edit}
\end{figure}

\subsection{Animated Results}

Users can generate varied motions by editing a source motion path.
For instance, by editing different parts of the same walking motion path, users can create walking motions in various styles, such as with raised arms, crouching, adjusted stride length, or with arms and legs spread wide (Figure~\ref{fig:result-edit}).

The same editing paradigm generalizes beyond locomotion to motions with airborne phases, such as hopping, where path edits result in coherent variations in vertical motion while preserving plausible timing and contact behavior (Figure~\ref{fig:result-jump-edit}).

Users can also create motion various ways by utilizing NMP operations, and they can combine multiple NMP operations as well (Figure~\ref{fig:teaser}).
User's manipulation processes and the corresponding animation results are best viewed in the accompanying video.

\section{User Study}

We conducted a user study with novice users to validate the effectiveness of our NMP method compared to conventional keyframe-based motion editing.
We selected Layered Keyframing (LK) as it is a widely used technique in real-world motion editing workflows, supports interactive editing comparable to our setting, and aligns with our focus on evaluating novice-friendly tools.

\subsection{Setup (Summary)}

We recruited 12 novice participants from the campus community to compare NMP with layered keyframing in Blender.
Participants completed two motion-editing tasks: (i) pose-level editing by aligning the right hand with a target region, and (ii) global path and pose editing involving obstacle avoidance and terrain changes (Figure 10).
After a brief tutorial and practice session for both methods, participants performed both tasks with NMP and LK in counterbalanced order, followed by a post-task questionnaire and semi-structured interview.
Full study materials and procedural details are provided in Section~IV of the supplementary document.

\begin{figure}
  \centering
  \subfigure[Task 1]{
      \includegraphics[trim=50 0 50 0, clip, width=.49\linewidth]{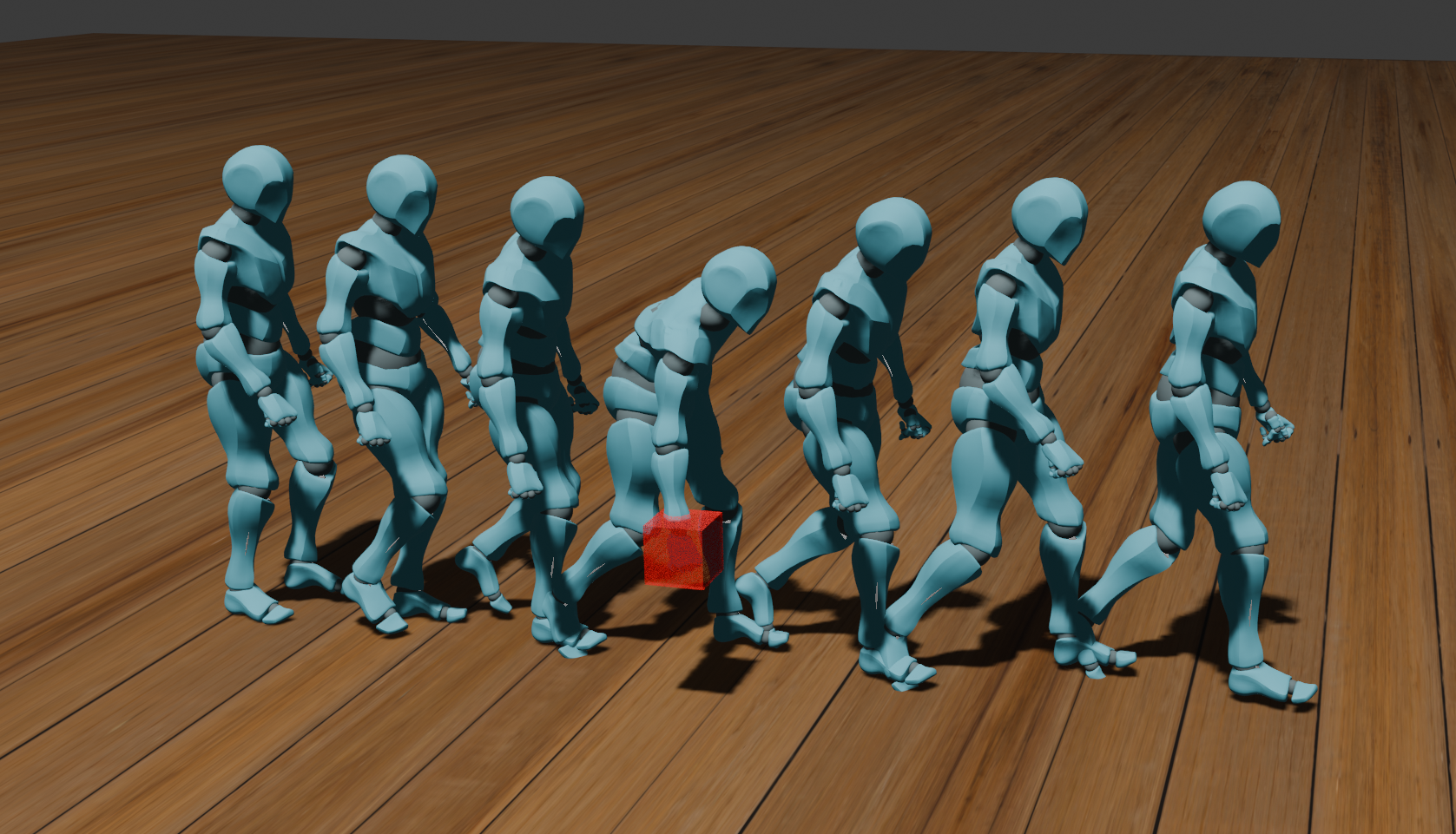}
      \label{fig:user-study-scene-1}
      }%
  \subfigure[Task 2]{
      \includegraphics[trim=0 0 0 0, clip, width=.49\linewidth]{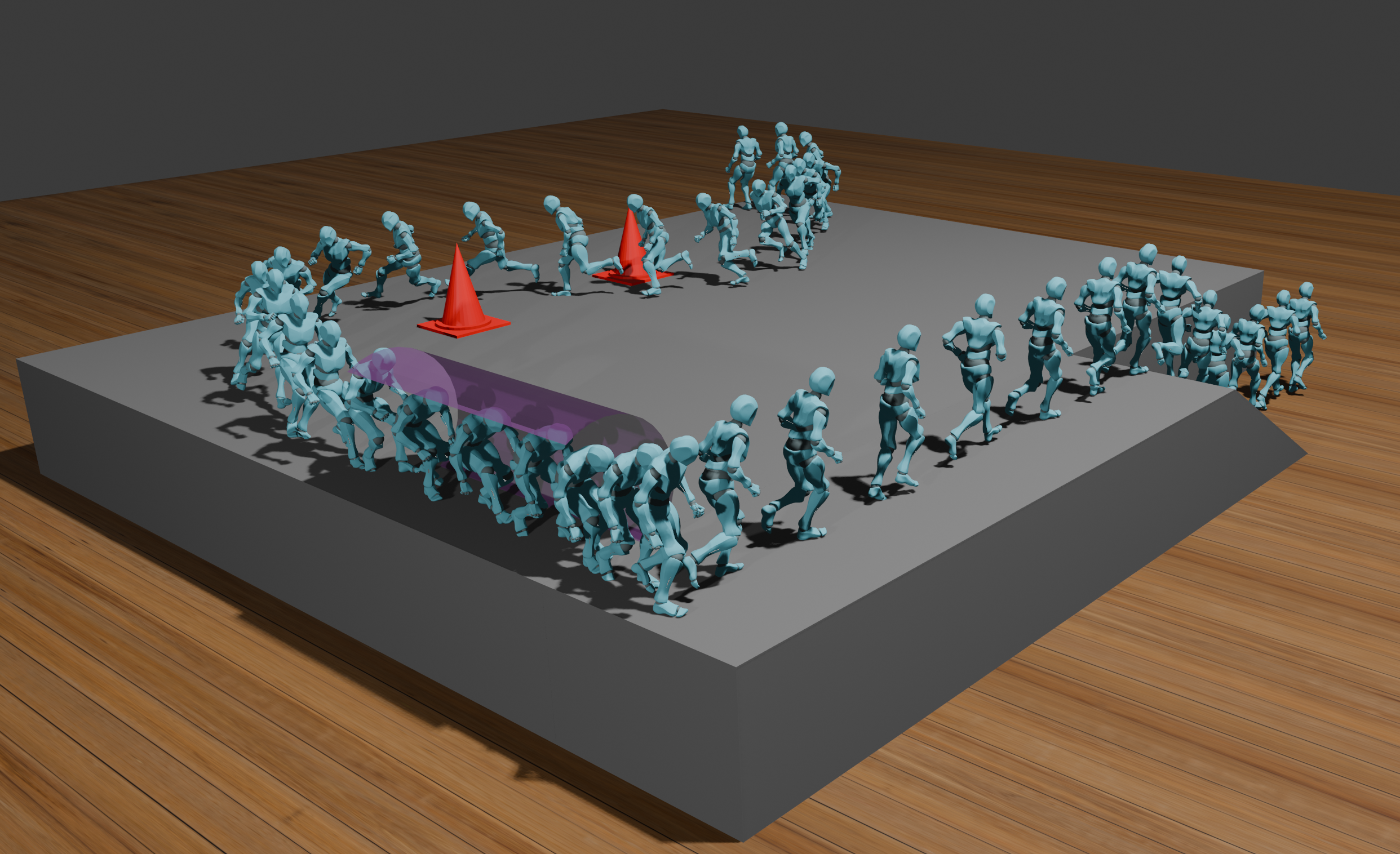}
      \label{fig:user-study-scene-2}
      }
  \caption{
  User study tasks. (a) Task 1: Pose-level editing, aligning the right hand with a translucent box. (b) Task 2: Global path and pose editing, navigating obstacles and terrain.
  }
\label{fig:user-study-scene}
\end{figure}

\begin{figure*}[!t]
\centering
\includegraphics[trim=115 0 115 0, clip, width=.8\linewidth]{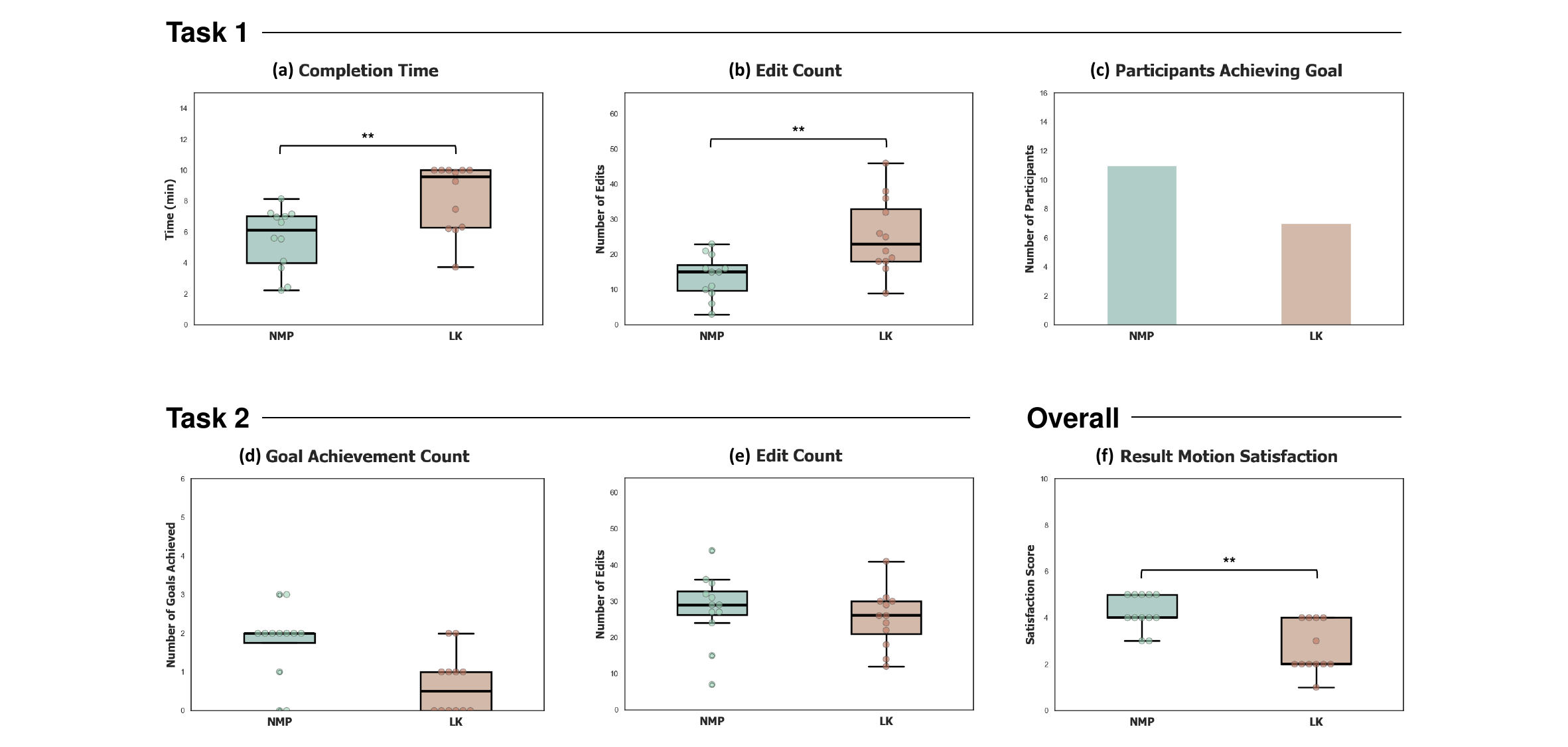}
\caption{User study results (** $p<.01$).}
\label{fig:user-study-results}
\end{figure*}

\subsection{Statistical Results (Summary)}

We summarize key statistical outcomes comparing NMP and LK (Figure~\ref{fig:user-study-results}).
Full results are provided in Section~IV of the supplementary document.

For Task 1 (Figure~\ref{fig:user-study-results}(a), \ref{fig:user-study-results}(b), \ref{fig:user-study-results}(c)),
participants completed the task statistically significantly faster with NMP than with LK and required significantly fewer edits. Additionally, more participants achieved the goal with NMP than with LK, showing a positive trend, although the difference did not reach statistically significance ($p = 0.125$).

For Task 2 (Figure~\ref{fig:user-study-results}(d), \ref{fig:user-study-results}(e)),
users achieved more objectives with NMP than with LK, but the difference did not reach statistical significance ($p = 0.066$).
Edit counts were slightly higher with NMP than with LK, though this difference was not statistically significant ($p = 0.459$). This may reflect a tendency for participants to explore more edits with NMP in an effort to achieve additional objectives.

Satisfaction with the resulting motion (Figure~\ref{fig:user-study-results}(f)) was statistically significantly higher for NMP compared to LK.

\subsection{Subjective Feedback (Summary)}

We summarize key user feedback comparing NMP and LK. Full details are provided in Section~IV of the supplementary document.

Participants generally found NMP more effective than LK for creating natural motion, noting that it automatically produced realistic results with less effort, whereas LK required fine-grained control and often led to unnatural motion. Several participants reported that NMP was easier and less burdensome, particularly in comparison to the manual keyframing required in LK.
Regarding suitability for beginners, more participants viewed NMP as beginner-friendly due to its simplicity, while some felt that LK's checkpoint-based approach offered more predictability for novices.
Opinions on intuitiveness were mixed. Some appreciated NMP’s path-based visualization, which made motion flow easier to understand, while others preferred the direct control over poses in LK.
One participant suggested combining the two methods—using NMP to establish overall motion and LK for fine-tuning—highlighting the complementary strengths of both systems.

\subsection{Discussion}

Overall, NMP demonstrated superior performance in terms of work efficiency compared to LK, showing shorter task completion times, similar or fewer edit counts, and better goal achievement metrics. Additionally, participants reported higher satisfaction with the quality of the final motion when using NMP. This aligns with interview feedback suggesting that NMP makes it easier to produce natural motion results.

However, interviews revealed diverse opinions on which method, NMP or LK, is more suitable for beginners or more intuitive. Nonetheless, it is noteworthy that two out of the three participants who mentioned LK as being more intuitive also evaluated NMP as making it easier to create natural motion compared to LK (P2, P11).

These results suggest that the strengths and limitations of NMP and LK may vary depending on the user’s level of experience and task requirements. As noted by P8, a combined or complementary approach utilizing both methods could be an effective strategy.

\section{Evaluation}

We evaluate NMP from multiple complementary perspectives,
including runtime performance,
robustness under out-of-distribution path edits, component-level analyses
of the motion generator and constraint imposer, and comparisons with motion-prior–based methods.
All evaluations were conducted on the same hardware
described in Section~\ref{sec:details}

\subsection{Runtime Performance}
\label{sec:runtime-perf}

We report the runtime performance of NMP under different execution contexts. When deployed
as a real-time Blender add-on, our system achieves approximately 58 fps on an RTX 3070
desktop with an Intel i5-13600KF CPU, enabling responsive frame-by-frame editing with
interactive viewport updates.
Note that Blender’s playback speed is capped by the scene render frame rate,
which by default matches the frame rate of the imported BVH data (typically 30 fps).
For performance evaluation, we increased the scene frame rate limit beyond this default
to remove the playback cap and measure the actual runtime throughput of the system.

In addition, we evaluate the raw computational throughput of the motion generation
component in an offline batched setting within the Blender add-on environment, without
per-frame interaction or real-time visualization. Under this offline evaluation, the motion
generation component achieves an effective throughput of approximately 148 fps on the same
hardware.

Table~\ref{tbl:runtime} summarizes the runtime performance of NMP across these settings.

\begin{table}[H]
\center
\caption{Runtime performance of NMP under different execution settings (values marked with $\sim$ indicates approximate average performance).}
\scalebox{1.0}{
\begin{tabular}{ l l c }
\hline
Execution Setting & Performance \\
\hline
Offline batched (no per-frame UI) & $\sim$148 fps \\
\hline
Real-time authoring (Blender add-on) & $\sim$58 fps \\
\hline
\end{tabular}
}
\label{tbl:runtime}
\end{table}

\subsection{Out-of-Distribution Path Edits}

\begin{figure}
    \centering
    \subfigure[
    Vertical compression of a path portion
    ]{
        \includegraphics[trim=0 0 50 50, clip, width=.45\columnwidth]{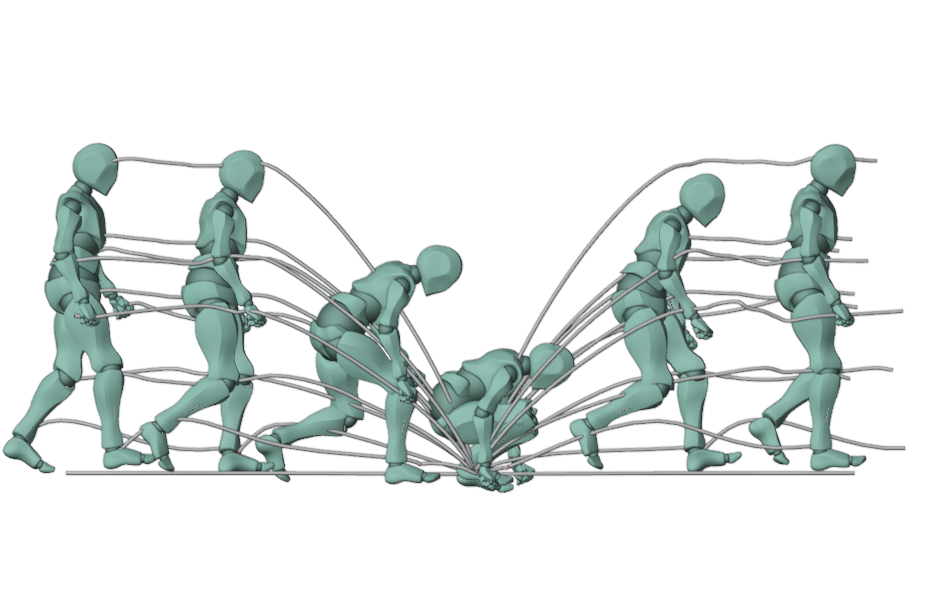}
        \label{fig:result-ood-vert}
    }
    \subfigure[
    Head path lowering toward the floor
    ]{
        \includegraphics[trim=0 0 50 50, clip, width=.45\columnwidth]{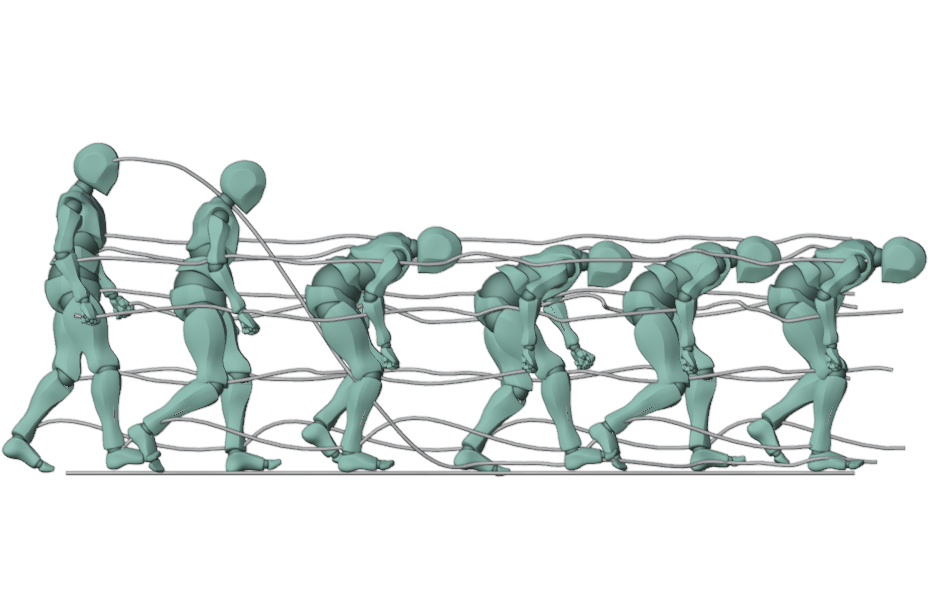}
        \label{fig:result-ood-lower}
    }    
    \subfigure[
    Partial segment-to-point path compression
    ]{
        \includegraphics[trim=50 50 50 50, clip, width=.45\columnwidth]{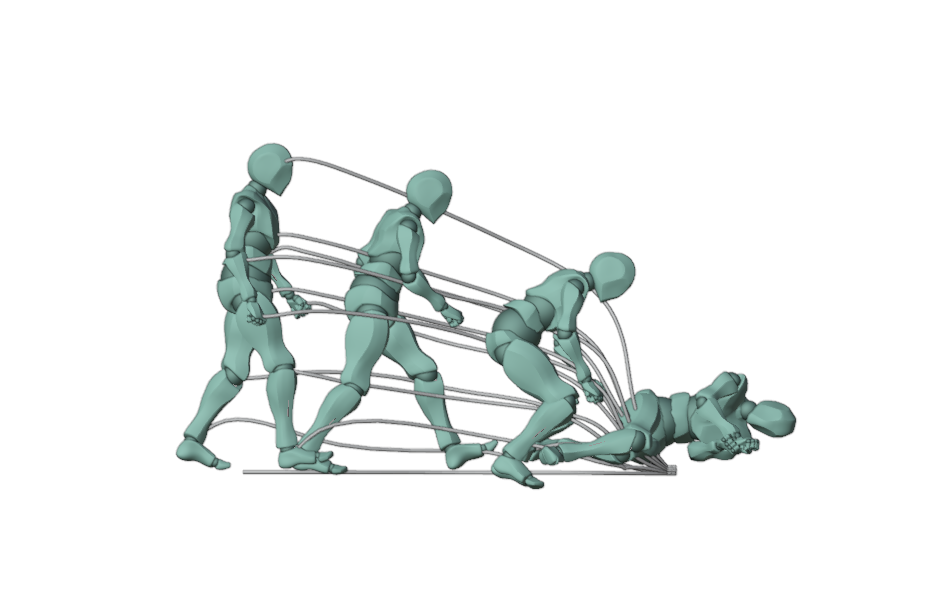}
        \label{fig:result-ood-comp}
    }    
    \subfigure[
    Upward rotation of the path
    ]{
        \includegraphics[trim=0 0 0 0, clip, width=.45\columnwidth]{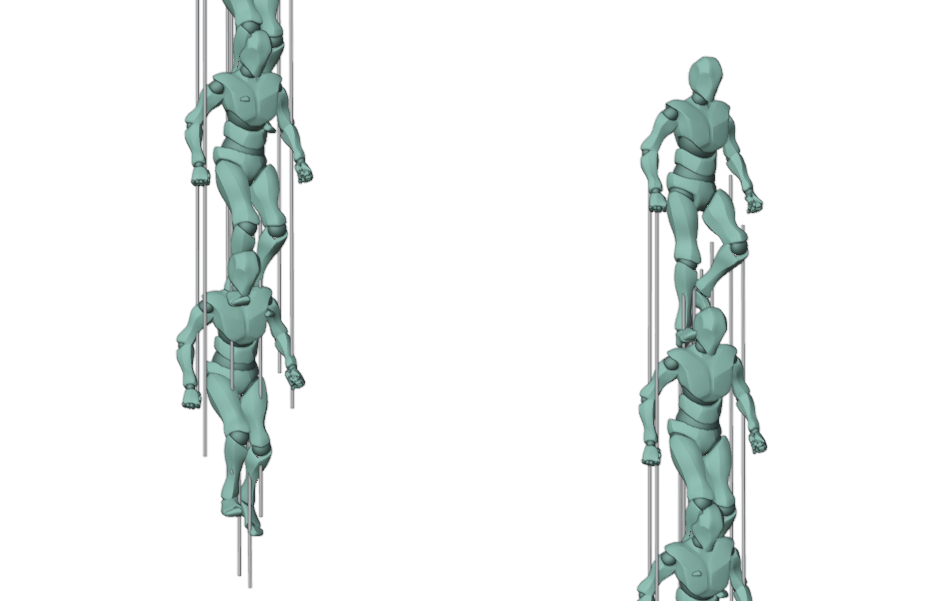}
        \label{fig:result-ood-upward}
    }    
    \caption{
    Examples of out-of-distribution path edits applied to the same walking motion path.
    }
    \label{fig:result-ood}
\end{figure}

Direct manipulation of joint-level motion paths can easily produce edits
that deviate from the training distribution, particularly in Cartesian
space. To examine robustness under such out-of-distribution (OOD) path
edits, we present several qualitative examples in Figure~\ref{fig:result-ood}.
The results are best viewed in the accompanying video.

We first consider local OOD edits that introduce spatial configurations
not observed during training. Vertically compressing a portion of a
walking motion path yields an extreme vertical configuration, under which
the system produces a stable transition into a deeply crouched posture
rather than collapsing. In contrast, partially collapsing a path
segment toward a single point induces a gradual body reorientation,
resulting in a smooth transition into a side-lying motion. As shown in
Figure~\ref{fig:result-ood}(a,c), the system does not strictly track the edited
paths but instead adapts the motion in a stable and coherent manner.

We also demonstrate additional OOD edits that affect either individual
joint paths or the global motion structure. For example, gradually
lowering the head path after motion onset introduces an unusual
single-part path edit. In a separate example, we independently reorient
individual joint paths around their respective trajectory centers.
Despite these atypical edits, the system generates stable motions with coherent contact behavior, as shown in
Figure~\ref{fig:result-ood}(b,d).

Overall, these examples demonstrate that our system remains stable
under a wide range of OOD path edits that significantly alter spatial
relationships between joints, without producing implausible or
uncontrolled motion.

\subsection{Motion Generator}
\label{sec:eval-mg}

To validate the effectiveness of RotationNet in the motion generator,
we evaluate ablated variants of the motion generator without applying
the constraint imposer.
For this evaluation, our model was trained on subjects 1–4 from the LaFAN1
dataset and evaluated on subject 5.

We compared the following models:

\textbf{MG-w/o RotNet:} The motion generator trained without RotationNet.
This model receives the same input path format as MG-Ours.
This means, the PoseNet of this model, unlike that of MG-Ours, receives a context motion path composed only of positions and velocities, without rotation information.
This model can be regarded as the \cite{starke_neural_2021} model that receives trajectories without rotation information.

\textbf{MG-w/o RotNet-PM:} The parameter-matched version of motion generator trained without RotationNet.
This model is MG-w/o Rotnet, with its number of parameters adjusted to match MG-ours.

\textbf{MG-w/ GTRot:} This motion generator model is also trained without RotationNet, but unlike MG-w/o RotNet, its PoseNet receives an extended context motion path that includes ground truth rotation information.
This model can be regarded as the \cite{starke_neural_2021} model that receives trajectories including rotation information.

\textbf{MG-Ours:} The motion generator model proposed in this paper.

In our evaluation, GT refers to the ground truth motion data in the test set.

We measured performance using the following metrics:

\textbf{MPJPE:} Mean per joint position error. For this measure, we compared the global joint positions, rather than their relative positions in the character coordinate.

\textbf{MPJPE-p:} MPJPE along path. It compares the global joint positions in the generated motion to the corresponding positions in the input motion paths.

\textbf{FS:} Foot sliding, measured by averaging horizontal foot movements during timeframes marked as contact in the source motion, as indicated by foot speed below a set threshold.

\textbf{BM:} Body movement, defined as the sum of all joints' absolute angle changes per frame \cite{starke_local_2020}.  
This metric indicates how agile and distinct the motion is.
However, excessively
high BM values often reflect unnecessary or unstable joint
movements; therefore, BM is interpreted relative to the
ground truth rather than as a monotonic quality metric, with deviations from the ground truth indicating excessive or insufficient
joint motion.

\textbf{Jitter:} Mean \textit{jerk} (time derivative of acceleration) of all joints, indicating the extent of motion jitter or excessive abrupt movements~\cite{yi_transpose_2021}.

\subsubsection{Reconstruction}
\label{sec:mg-recons}

We measured how faithfully the motion generator reconstructs the source motion from the unedited source motion path.
The experiments were conducted on all the motion clips in the test set.

\begin{table}[H]
\center
    \caption{Comparison of the motion generator performance for the reconstruction of unedited test motion paths.
}
 \scalebox{0.9}{
 \begin{tabular}{ l|c c c c }\hline
 
                   & MPJPE $\downarrow$      &  FS $\downarrow$         & BM         & Jitter $\downarrow$  \\
                   & (cm/frame)  &  (cm/frame) & (deg/frame) & ($\mathrm{m/s^3}$)  \\   
\hline

GT                 & 0  & 0.18 & 66.48 & 155.73  \\
\hline
\hline
MG-w/o RotNet     & 27.15 & 0.64 & 39.81 & 193.35 \\
\hline
MG-w/o RotNet-PM     & 22.54 & 0.55 & 40.67 & 177.33 \\
\hline
MG-w/ GTRot     & \textbf{10.29} & \textbf{0.45} & \textbf{41.37} & \textbf{167.24} \\
\hline
MG-Ours               & 11.03  & 0.46  & 40.76  & 168.15  \\
\hline

\end{tabular}
}
\label{tbl:recons-mg} 
\end{table}

\begin{figure}
    \centering
    \subfigure[GT]{
        \includegraphics[trim=50 50 50 50, clip, width=.8\columnwidth]{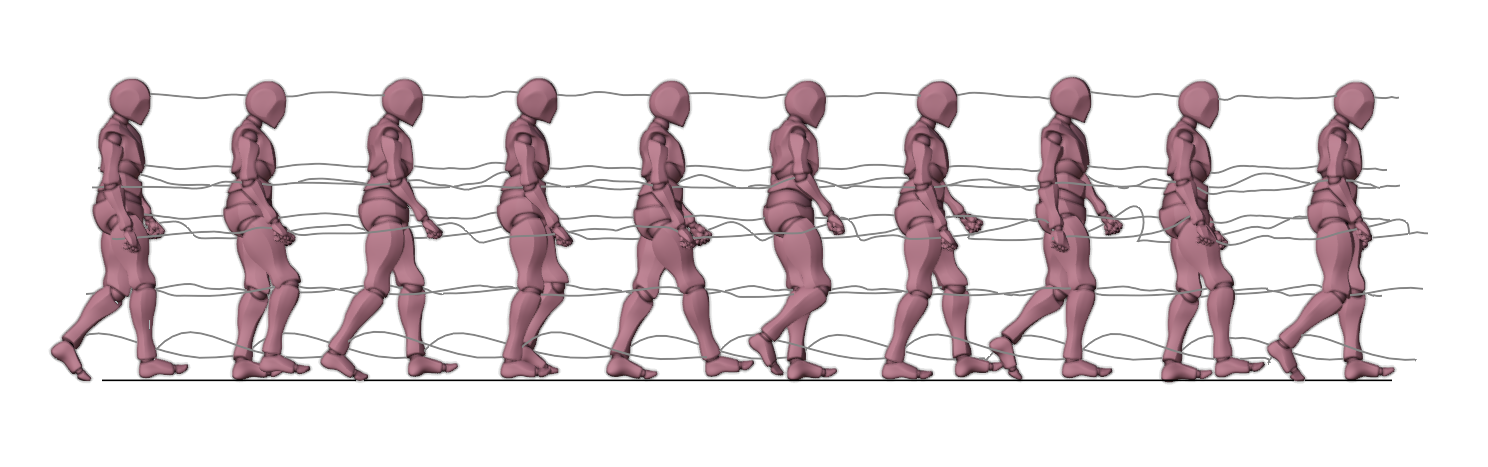}
        \label{fig:recons-gt}
    }
    \subfigure[MG-w/o RotNet]{
        \includegraphics[trim=50 50 50 50, clip, width=.8\columnwidth]{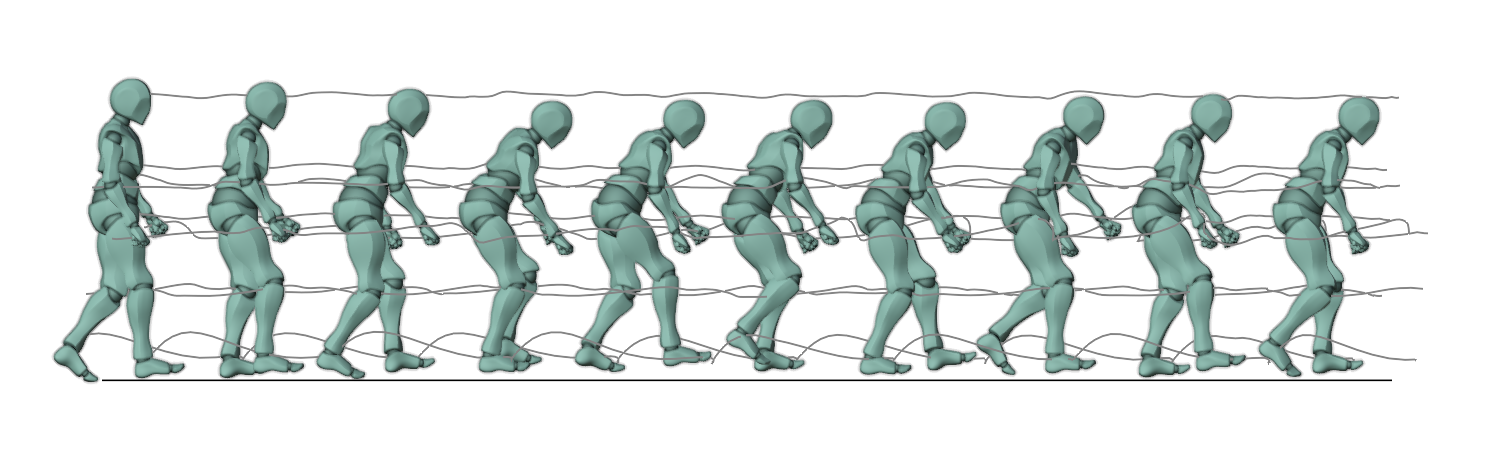}
        \label{fig:recons-without-rotnet}
    }
    \subfigure[MG-w/ GTRot]{
        \includegraphics[trim=90 50 90 50, clip, width=.8\columnwidth]{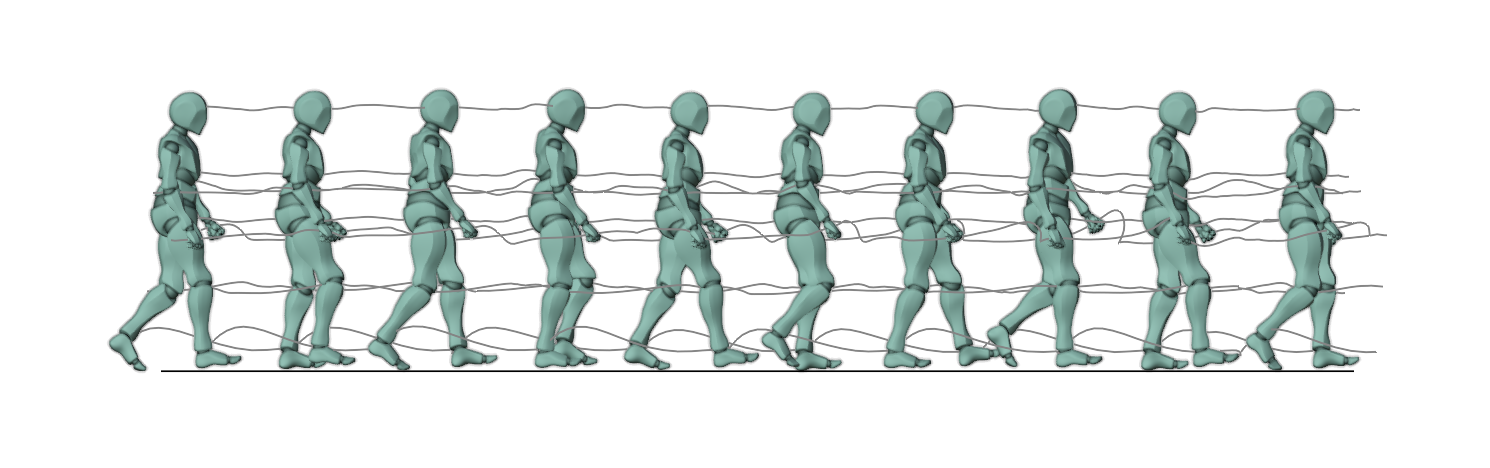}
        \label{fig:recons-with-gtrot}
    }    
    \subfigure[MG-Ours]{
        \includegraphics[trim=50 50 50 50, clip, width=.8\columnwidth]{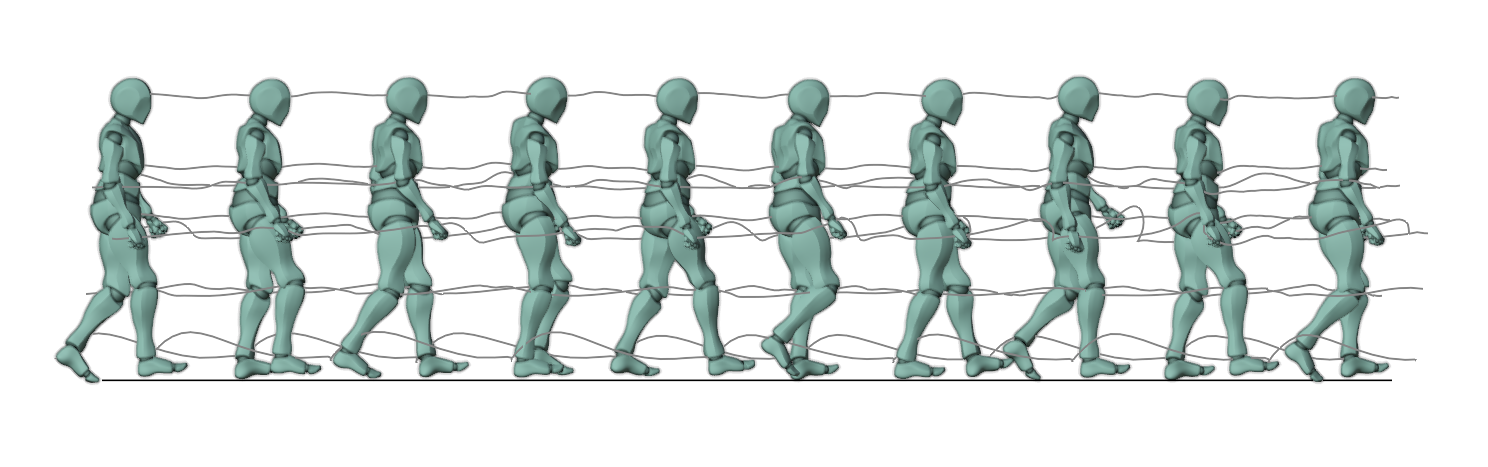}
        \label{fig:recons-ours}
    }
    \caption{
    Visualization of motion generator's reconstruction results for the full-body motion path of a standard walking motion.
    }
    \label{fig:result-recons}
\end{figure}

Table~\ref{tbl:recons-mg} presents the quantitative comparison results,
while Figure \ref{fig:result-recons} provides their visualization.
In all metrics, the MG-w/ GTRot model numerically outperforms all models.
However, this is expected since the model receives the accurate ground truth rotation data as input.
Notably, while MG-Ours shows slightly lower numbers, the difference is minimal.
This highlights that our RotationNet generates rotations that contribute to creating poses almost as accurately as those derived directly from the ground truth rotations (Figure~\ref{fig:recons-with-gtrot}, \ref{fig:recons-ours}).
The superior reconstruction performance of MG-w/ GTRot for the unedited source motion path becomes irrelevant in practical scenarios where the path is manipulated to create animations.

MG-w/o RotNet frequently generated inaccurate poses (high MPJPE) such as excessively bending the upper body due to the lack of rotation information (Figure~\ref{fig:recons-without-rotnet}).
Attempting to follow the input motion path from these inaccurate poses often resulted in increased foot sliding (high FS) and excessive abrupt movements (high Jitter). 
In the case of MG-w/o RotNet-PM, there was a slight improvement in performance, but it still showed a significant gap compared to other models with RotationNet.
This degradation is not due to limited training data or model capacity, but rather stems from the underspecified nature of position-only conditioning under deterministic regression:
when only positional trajectories are provided, the model must implicitly infer joint orientations, causing the regression to collapse toward averaged poses with reduced motion expressiveness.

\subsubsection{Path Edits}
\label{sec:path-edits}

\begin{table*}[t]
\center
    \caption{Comparison of the motion generation performance for edited test motion paths.
    All units of measurement are the same as in Tables~\ref{tbl:recons-mg}.
}
 \scalebox{.9}{
 \begin{tabular}{ c|c c c c|c c c c|c c c c }\hline
 
                                    & \multicolumn{4}{c|}{Bend}
                                    & \multicolumn{4}{c|}{U-turn}
                                    & \multicolumn{4}{c}{Hands-up}    \\

                                    & MPJPE-p $\downarrow$      &  FS $\downarrow$         & BM         & Jitter $\downarrow$
                                    & MPJPE-p $\downarrow$      &  FS $\downarrow$         & BM         & Jitter $\downarrow$
                                    & MPJPE-p $\downarrow$      &  FS $\downarrow$         & BM         & Jitter $\downarrow$ \\

\hline

MG-w/o RotNet                      & 6.30 & 1.69 & 35.14 & 197.00
                                    & 4.74 & 1.62 & 39.29 & 402.40
                                    & 7.56 & 1.56 & 34.02 & 156.54 \\
\hline

MG-w/o RotNet-PM                      & 6.70 & 1.33 & 31.69 & 173.63
                                    & 4.97 & 1.39 & 36.96 & 332.15
                                    & 7.41 & 1.28 & 30.32 & 158.87 \\
\hline

MG-w/ GTRot                      & 2.58 & 0.89 & 36.40 & \textbf{117.61}
                                    & 4.66 & 1.35 & 35.04 & \textbf{225.60}
                                    & 2.03 & \textbf{0.66} & 36.63 & \textbf{125.02} \\
\hline

MG-Ours                                & \textbf{0.99} & \textbf{0.78} & 38.40 & 128.53
                                    & \textbf{1.00} & \textbf{1.11} & 39.62 & 248.01
                                    & \textbf{1.82} & 0.69 & 37.62 & 127.65 \\
\hline

\end{tabular}
}
\label{tbl:edited-paths} 
\end{table*}

\begin{figure}
    \centering
    \subfigure[MG-w/o RotNet]{
        \includegraphics[trim=5 20 15 20, clip, width=0.5\columnwidth]{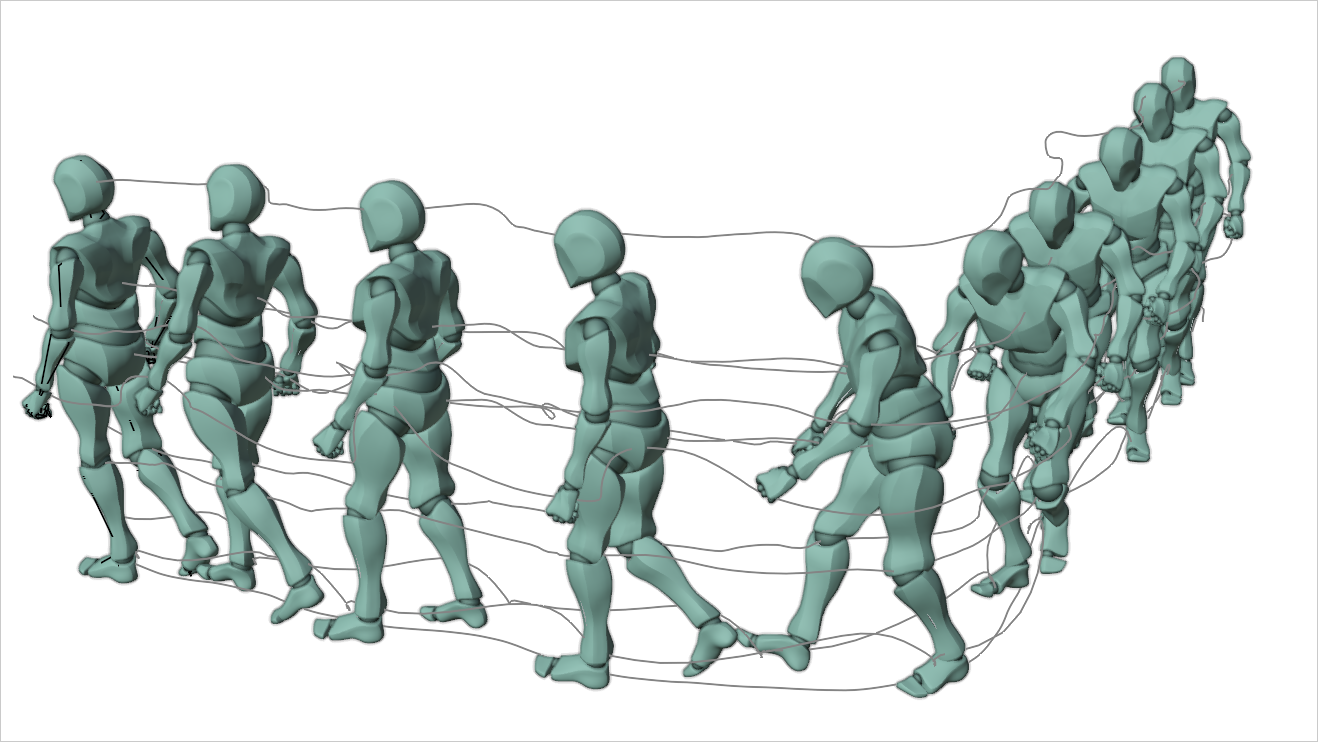}
        \label{fig:pathedits-no-rotnet}
    }
    \subfigure[MG-w/ GTRot]{
        \includegraphics[trim=5 20 15 20, clip, width=0.5\columnwidth]{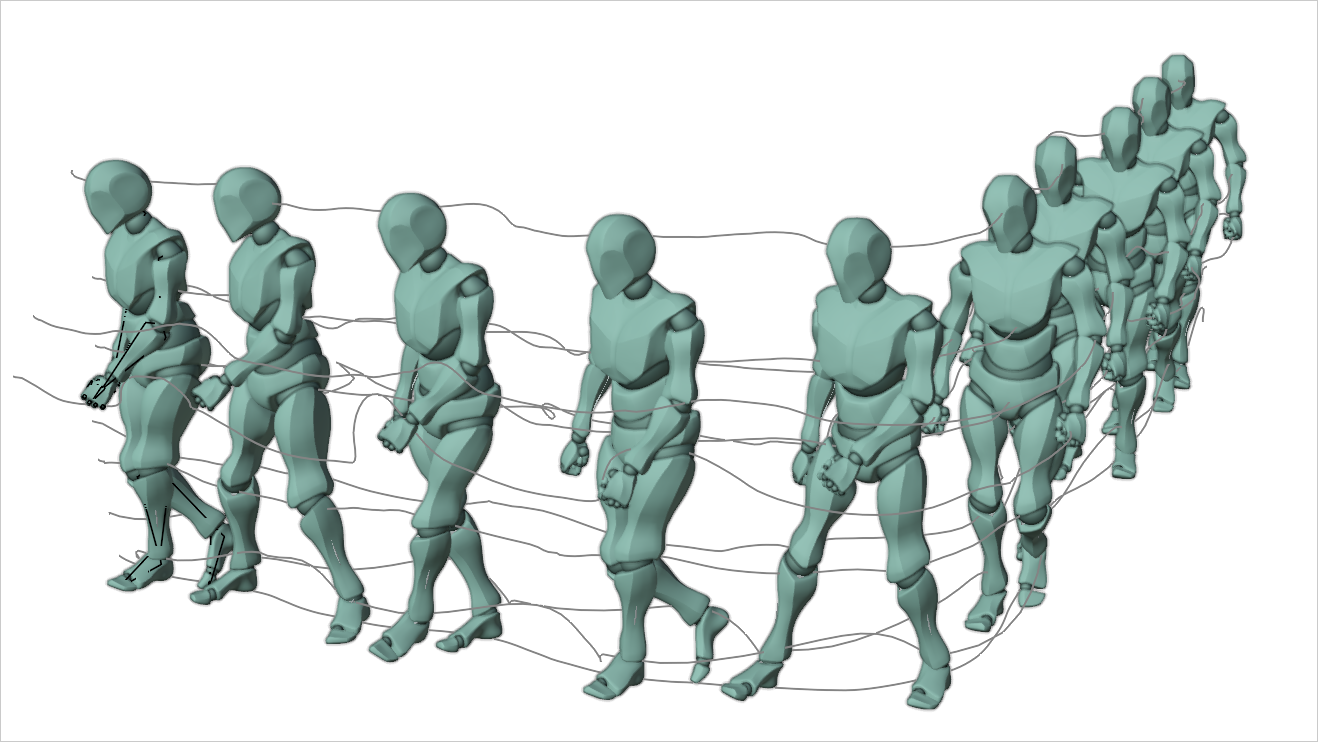}
        \label{fig:pathedits-gt-rot}
    }
    \subfigure[MG-Ours]{
        \includegraphics[trim=5 20 15 20, clip, width=0.5\columnwidth]{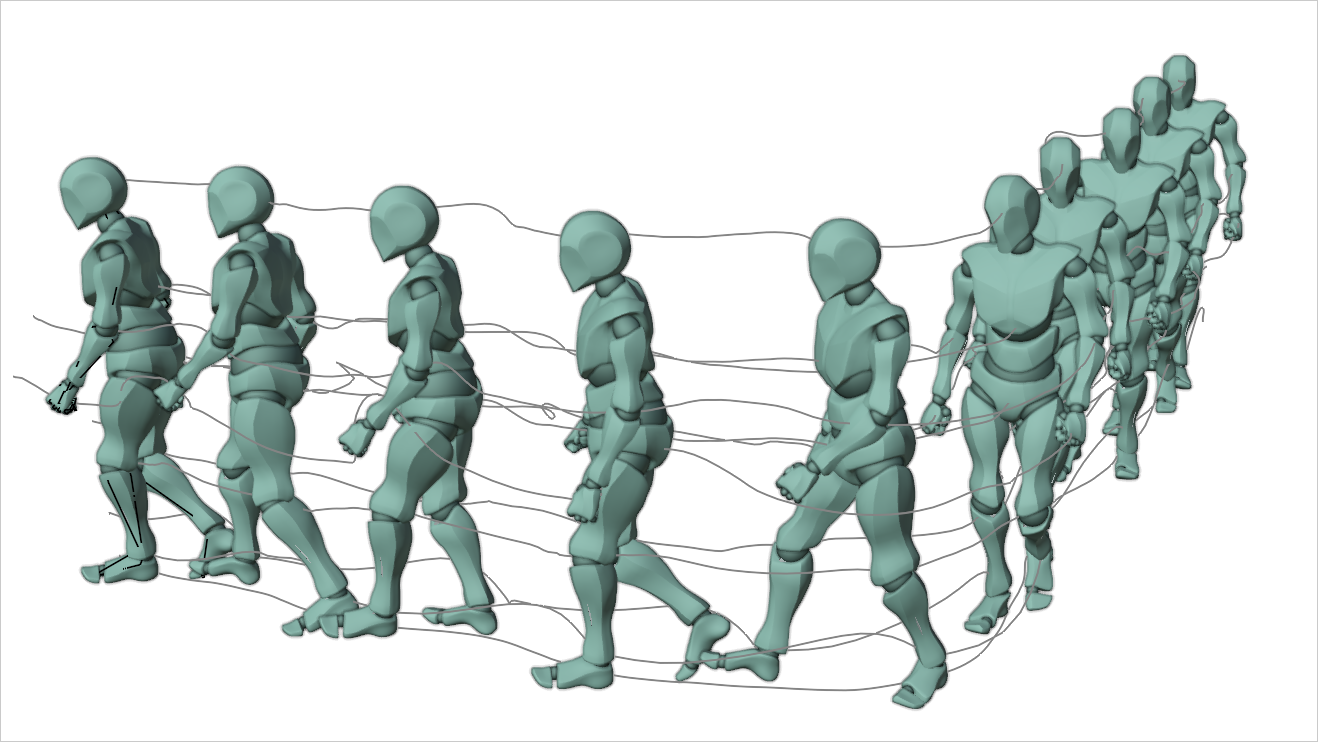}
        \label{fig:pathedits-ours}
    }
    \caption{\label{fig:result-pathedits}
    Visualization of Path Edits results for `Bend' test path.
    }
\end{figure}

To assess performance in scenarios involving path manipulation, we conducted experiments using three edited test motion paths created from a standard walking motion as inputs.
In this evaluation, instead of measuring the MPJPE, which quantifies the difference from the original motion, we used MPJPE-p to measure the deviation from the input motion path.

The three test motions are as follows: `Bend,' edited to shift the walking direction to the left midway; `U-turn,' edited to reverse the walking direction midway; and `Hands-up,' edited to raise both hands by about \SI{30}{cm}.

As shown in Table~\ref{tbl:edited-paths}, our model demonstrated overall superior performance or comparable to the best in closely following the edited test paths while minimizing foot sliding (Figure~\ref{fig:pathedits-ours}).
MG-w/o RotNet continuously generated postures deviating from the input path (high MPJPE-p), such as excessive upper body bending (Figure~\ref{fig:pathedits-no-rotnet}), and MG-w/o Rotnet-PM also performed similarly poorly.
Notably, MG-w/ GTRot, which showed good results in reconstruction, failed to properly adapt to user-edited paths (Figure~\ref{fig:pathedits-gt-rot}).
Relying on the source motion's rotation information, which remains unaltered by path edits, 
it failed to generate poses with accurate rotations,
particularly when the motion path direction changed significantly, such as Bend and U-turn that require major rotation adjustments in all joints.
Nevertheless, it exhibited smoother motion changes, resulting in lower Jitter values.

\subsection{Constraint Imposer}

We quantitatively evaluated the effectiveness of the proposed constraint imposer by comparing it with alternative MoE-based designs under both pose-level constraints and full motion reconstruction settings.
The results show that the proposed EW-SEM achieves significantly lower constraint error while better preserving the base pose and reducing foot sliding.
Full quantitative results and visual comparisons are provided in Section~V of the supplementary document.

\subsection{Comparison with Motion-Prior-Based Methods}

We evaluate NMP against representative motion-prior–based methods that support multi-joint trajectory conditioning. We focus on trajectory-conditioned motion generation under matched conditioning signals and evaluate performance using the same metrics as in the previous section. We compare the following models:

\textbf{OmniControl}\cite{xie2024omnicontrol}: This is a diffusion-based motion generator  conditioned on text and spatio-temporal joint trajectories.

\textbf{TLControl}\cite{wan2024tlcontrol}: This model generates motion in a VQ-VAE latent space conditioned on text and joint trajectories, with lightweight test-time optimization to improve trajectory adherence.

To isolate trajectory-conditioned controllability,
we evaluate both baselines under trajectory-only conditioning,
disabling text inputs that are not available in our method.

To ensure comparable inputs and training conditions, we train a comparison variant of NMP using the same trajectory specification and training data. Specifically, we match the input to the same six joint trajectories—root, head, both hands, and both feet—and retrain the model on the AMASS dataset used by the baselines:

\textbf{NMP-ACP-only}: Enforces constraints only on contact timing using automatic contact preservation describe in Section~\ref{sec:acp}.

\textbf{NMP-Strict}: Applies strong constraints to all six joint trajectories, enabling comparison under strict trajectory enforcement comparable to TLControl.

\subsubsection{Reconstruction}

Following the motion reconstruction setting in Section~\ref{sec:mg-recons}, we evaluate how
accurately different methods reconstruct full-body motion from input joint
trajectories on the AMASS dataset.

\begin{table}[H]
\center
    \caption{Quantitative comparison of motion reconstruction with motion-prior–based baselines.}
 \scalebox{1.0}{
 \begin{tabular}{ l|c c c c }\hline
 
                   & MPJPE $\downarrow$      &  FS $\downarrow$         & BM         & Jitter $\downarrow$  \\  
\hline

GT                 & 0.00  & 0.05 & 32.17 & 36.30  \\
\hline
\hline

OmniControl                 & 26.05  & 1.85 & 71.73 & 71.77  \\
\hline

TLControl     & 4.04 & 0.25 & 49.00 & 55.97 \\
\hline
NMP-ACP-only     & 5.23 & 0.08 & 21.90 & \textbf{38.72} \\
\hline
NMP-Strict     & \textbf{3.38} & \textbf{0.08} & \textbf{35.31} & 40.25 \\
\hline

\end{tabular}
}
\label{tbl:comp-base} 
\end{table}

As shown in Table~\ref{tbl:comp-base}, NMP variants achieve reconstruction results that are consistently closer to
the ground truth than the motion-prior–based baselines across all evaluation metrics.
OmniControl exhibits
larger errors, reflecting weaker adherence to the conditioned trajectories under
trajectory-only input. TLControl attains MPJPE values close to ours but shows
noticeably higher foot sliding (FS).

Among the NMP variants, NMP-ACP-Only reduces foot sliding by selectively enforcing
contact timing, at the cost of slightly higher MPJPE. In contrast, NMP-Strict
prioritizes strict trajectory adherence across all constrained joints, yielding
the lowest MPJPE while maintaining low FS.
These results indicate that different constraint enforcement strategies lead
to distinct performance characteristics, allowing the system to prioritize
positional accuracy or relaxed trajectory enforcement while maintaining
comparable contact stability.

\subsubsection{Path Edits}

We additionally evaluate performance under edited paths
using the same editing scenarios as in Section~\ref{sec:path-edits}.

\begin{table*}[t]
\center
    \caption{Comparison of the motion generation performance for edited test motion paths with motion-prior-based baselines.
}
 \scalebox{1.0}{
 \begin{tabular}{ c|c c c c|c c c c|c c c c }\hline
 
                                    & \multicolumn{4}{c|}{Bend}
                                    & \multicolumn{4}{c|}{U-turn}
                                    & \multicolumn{4}{c}{Hands-up}    \\

                                    & MPJPE-p $\downarrow$      &  FS $\downarrow$         & BM         & Jitter $\downarrow$
                                    & MPJPE-p $\downarrow$      &  FS $\downarrow$         & BM         & Jitter $\downarrow$
                                    & MPJPE-p $\downarrow$      &  FS $\downarrow$         & BM         & Jitter $\downarrow$ \\
\hline

OmniControl                         & 31.81 & 1.82 & 68.36 & 66.05
                                    & 22.31 & 1.31 & 51.04 & 44.25
                                    & 23.89 & 2.33 & 108.83 & 105.04 \\
\hline

TLControl                          & 2.55 & 0.15 & 30.24 & 28.37
                                    & 2.27 & 0.20 & 46.44 & 34.92
                                    & 2.73 & 0.19 & 29.81 & 31.52 \\
\hline

NMP-ACP-only                              & 2.80 & \textbf{0.14} & 17.31 & 21.43
                                    & 2.94 & \textbf{0.14} & 17.34 & \textbf{23.07}
                                    & 4.13 & \textbf{0.13} & 17.80 & 20.27 \\
\hline

NMP-Strict                                & \textbf{1.47} & 0.16 & 23.89 & \textbf{20.29}
                                    & \textbf{1.37} & 0.16 & 23.53 & 23.10
                                    & \textbf{1.65} & \textbf{0.13} & 25.31 & \textbf{17.52} \\
\hline

\end{tabular}
}
\label{tbl:comp-edited-paths} 
\end{table*}

As shown in Table~\ref{tbl:comp-edited-paths}, NMP variants maintain strong performance under edited motion paths
across all evaluated metrics. Consistent with the reconstruction results,
NMP-ACP-Only exhibits slightly higher MPJPE-p while achieving lower or comparable
foot sliding (FS), reflecting the effect of selectively enforcing contact timing.

NMP-Strict follows a similar overall trend, achieving the lowest MPJPE-p across
all edit types. In edited-path scenarios where the modified trajectories may be
less reliable—such as bend and U-turn edits—strictly enforcing all joint
trajectories can result in a modest increase in FS, though FS remains comparable
to other methods. These results indicate that different constraint enforcement strategies lead
to distinct performance characteristics, allowing the system to balance strict
trajectory adherence against flexibility under imperfect or loosely edited
constraints, while maintaining comparable contact stability.

\subsubsection{Real-Time Responsiveness}

Beyond motion quality, interactive authoring critically depends on how quickly
the system responds to user edits. In an iterative editing workflow, a key factor
is the latency between modifying an input path and observing the corresponding
motion update, which directly affects usability and user fatigue.

We measure the \emph{edit-to-feedback latency} as the time between providing an input
path and the moment when the first updated motion frame is produced and rendered
in the viewport. Table~\ref{tbl:comp-time-latency} reports this latency for NMP and motion-prior–based
baselines. All methods are evaluated on the same reconstruction task using
30 randomly sampled motion clips from the AMASS dataset, and we report the
average latency across samples with varying sequence lengths.

\begin{table}[H]
\center
\caption{Edit-to-feedback latency comparison with motion-prior–based baselines.}
\scalebox{1.0}{
\begin{tabular}{ l|c }\hline
 & Edit-to-feedback latency (s) $\downarrow$ \\
\hline
OmniControl & 42.12 \\
\hline
TLControl & 1.50 \\
\hline
NMP & \textbf{0.016} \\
\hline
\end{tabular}
}
\label{tbl:comp-time-latency}
\end{table}

Motion-prior–based baselines operate as sequence-level generators; as a result,
each edit requires regenerating the entire motion sequence before any visual
feedback can be observed, leading to noticeable latency in interactive workflows.
In particular, OmniControl incurs substantial delay due to iterative denoising,
while TLControl exhibits variable latency depending on the difficulty of
test-time optimization. In contrast, NMP adopts a deterministic,
per-frame autoregressive design, allowing motion to be updated and rendered
continuously as the sequence unfolds. This design results in consistently low
edit-to-feedback latency, enabling immediate visual feedback during iterative
path editing.

For completeness, we also report offline batched throughput under the same
AMASS-based evaluation setting used for the motion-prior–based baselines.
Under this setting, our implementation achieves approximately 183 fps, which
is substantially faster than the motion-prior–based baselines
(OmniControl: 2.89 fps, TLControl: 81.22 fps).
We note that this throughput corresponds to the AMASS-based comparison setup.
Runtime performance under the default NMP configuration used elsewhere in the
paper (e.g., Table~\ref{tbl:runtime}) is reported separately, as it is measured using a different
dataset and joint configuration.

\section{Conclusion and Discussion}

We present Neural Motion Path (NMP), a system for pre-rendered character animation that lets users create full-body motion by editing paths and adding constraints.
NMP combines a motion generator with RotationNet for context-aware motion, and a constraint imposer with an Explicit-Weight Sparse Expert Model (EW-SEM) to ensure accurate end-effector alignment and prevent foot sliding.
As a Blender add-on, NMP supports interactive, frame-by-frame motion generation.
A user study shows that NMP enables novice users to produce high-quality motion more efficiently and with higher satisfaction than keyframe-based methods.

We further discuss that, while path-based editing can in principle lead to unrealistic or physically infeasible trajectories, our system is designed such that edited paths act as soft contextual guidance rather than hard constraints. As a result, locally implausible or out-of-distribution path edits do not necessarily force the motion generator to produce infeasible motion, as the generator prioritizes distribution-level realism learned from motion data. When precise adherence to user intent is required, such control is applied selectively through explicit constraints using the Constraint Imposer. This design allows the system to remain robust under imperfect or unrealistic path edits, while still enabling strong, localized control when needed.

Our approach has some limitations. Since motion paths are point-based, precise or smooth edits can be difficult, especially for novice users who are not familiar with 3D editing tools. While proportional editing supports smooth deformation, it was sometimes misunderstood. Incorporating Bezier-based path fitting, as proposed by Studer et al.~\cite{studer_factorized_2024}, may improve usability.
\textcolor{ysrev2}{Extreme or conflicting constraints may lead to locally implausible motion, particularly when they are overly strong or cannot be jointly satisfied. In such cases, the constraint imposer adjusts the plausible pose generated by the motion generator to satisfy the constraints as much as possible, which may reduce motion plausibility.}
Combining the constraint imposer with physics-based methods could help address these issues and is a promising direction for future work.

\bibliographystyle{IEEEtran}
\bibliography{mybib}

\end{document}

\title{Supplemental Material for Neural Motion Path: A Path-based Authoring System for Pre-rendered Character Animation}

\author{Jiwon Yi and Yoonsang Lee\textsuperscript{*} 
\thanks{Jiwon Yi and Yoonsang Lee are with the Department of Computer Science, Hanyang University, Seoul, South Korea (e-mail: babap8514@gmail.com; yoonsanglee@hanyang.ac.kr).}
\thanks{\textsuperscript{*}The corresponding author}
\thanks{Manuscript received XX.XX, 2025; revised XX.XX, 2025.}}

\markboth{}%
{Anonymous: Supplemental Material for Neural Motion Path}

\maketitle

\section{Piece-wise Planar Terrain Estimation}
\label{sec:appd-ground-height}

\begin{figure}
    \centering
    \includegraphics[trim=0 0 0 0, clip, width=1.\columnwidth]{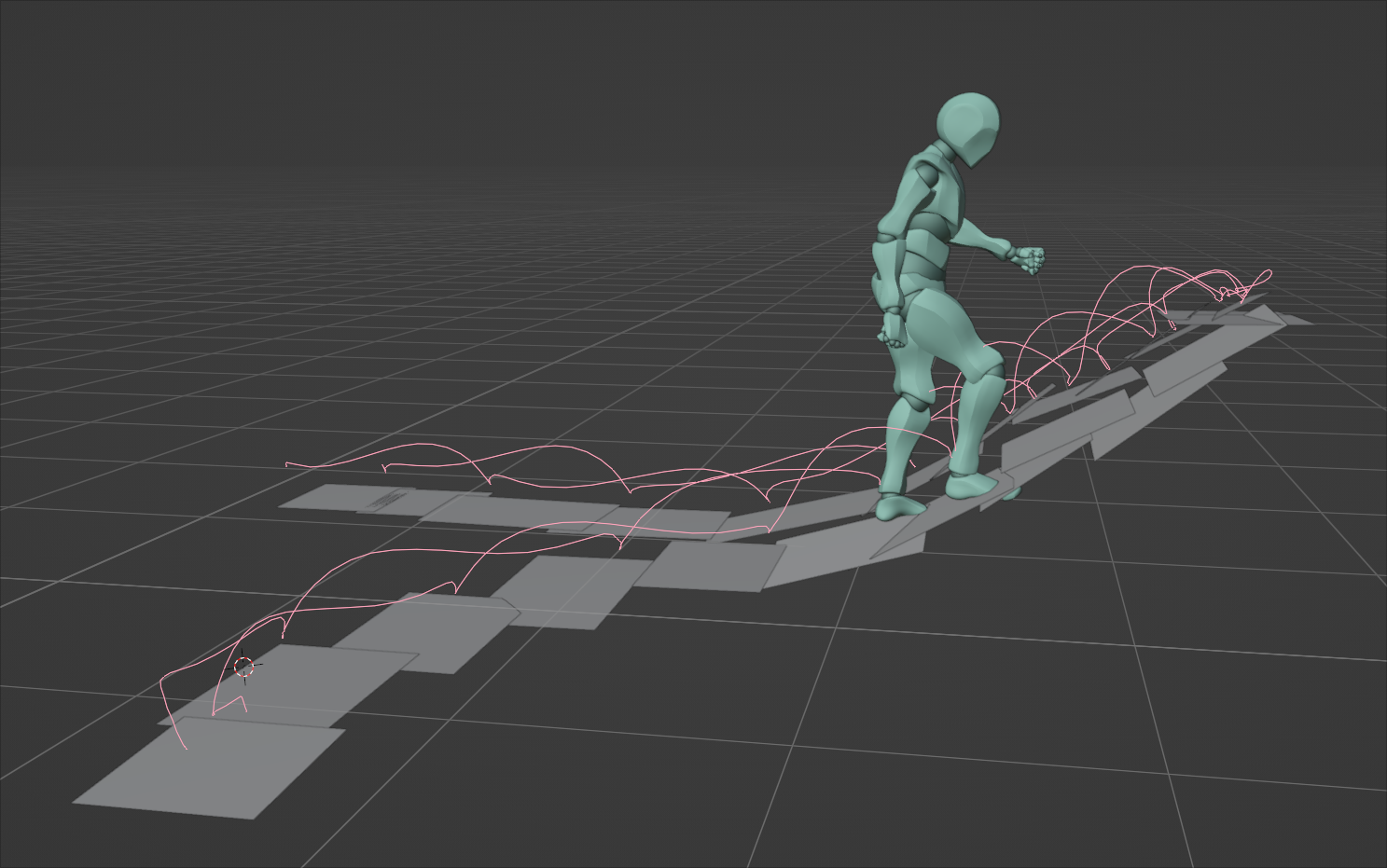}
    \caption{
        Ground planes estimated by our algorithm. 
        For clarity in visualization, each plane is depicted as a rectangle of constant size. 
        }
    \label{fig:estimated-ground}
\end{figure}

In our method, terrain estimation is required in three stages.
First, it is used to calculate the height of the movement path $\mathbf O^\mathrm{full}$ when loading a full-body source motion path.
Second, similarly, it is required for determining the height of the context movement path $\mathbf O_i^\mathrm{ctx}$ when preparing training data for the motion generator.
Third, during runtime, it's applied in the Adapt operation to compute the relative height $h_\mathrm{point}^{\mathrm{rel}}$ of each point on each joint path $\mathbf J_{j}^\mathrm{full}$  of the full-body source motion paths relative to the implicit source terrain.

We propose a method that utilizes foot contact positions, extractable from the foot paths of the full-body motion path, to estimate terrain height at a given horizontal position using a piece-wise planar approximation of the terrain.
Unlike the approach in \cite{holden_learned_2020}, which uses foot contact positions for nearest neighbor regression to estimate `stepped' style terrain, 
our method assumes that the ground between consecutive footstep contact positions forms an inclined plane without curvature.
This enables the estimation of a `piece-wise planar' style terrain (Figure~\ref{fig:estimated-ground}).

\subsection{Foot Contact Points}
The input of this algorithm is the motion path of both feet (or it may include other parts that make contact).
If the magnitude of the velocity at each point of the motion path is below a certain threshold (\SI{0.4}{m/s} in our experiments), then the position of the respective foot at that moment is considered a contact point.

\subsection{Equation of Planes}

\begin{figure}
    \centering
    \includegraphics[trim=350 50 350 100, clip, width=.6\columnwidth]{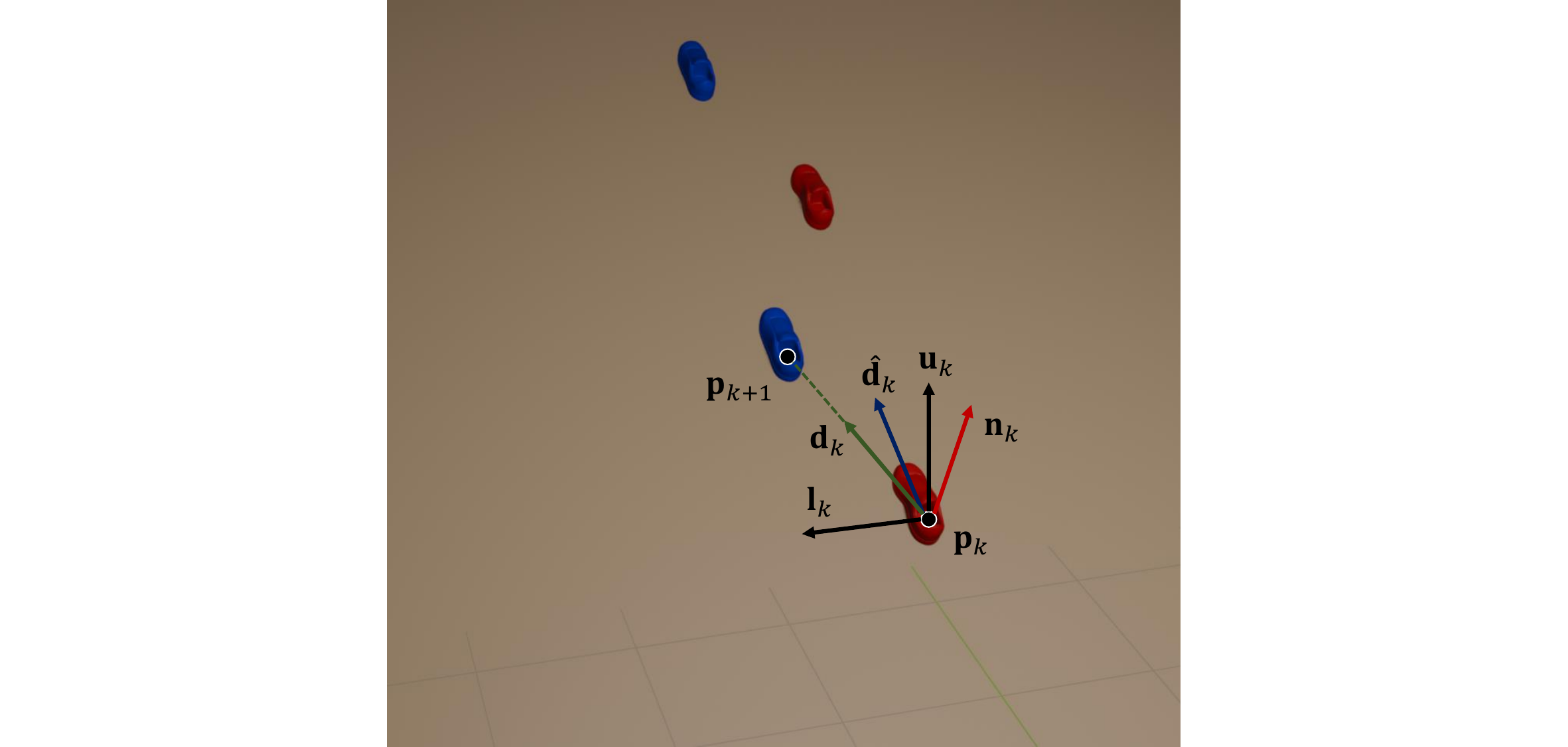}
    \caption{
        Vectors and positions needed to calculate the normal vector $\mathbf n_k$.
        The yellow floor is a 30-degree inclined plane from the horizontal surface depicted with faint grid lines.
        }
    \label{fig:ground-calc1}
\end{figure}

For the $k$-th step, the normal vector $\mathbf n_{k}$ of the plane corresponding to the ground surface during that step can be determined using the current contact point $\mathbf p_k$ and the next contact point $\mathbf p_{k+1}$ through the following process (Figure~\ref{fig:ground-calc1}).

First, the adjusted direction $\hat{\mathbf d}_k$ of the $k$-th step is calculated as follows:
\begin{equation}
    \mathbf d_k = \frac{\mathbf p_{k+1} - \mathbf p_k} {\| \mathbf p_{k+1} - \mathbf p_k \|},\end{equation}
\begin{equation}
    \hat{\mathbf d}_k = \frac{\bar{\mathbf d}_k}{\| \bar{\mathbf d}_k \|}, \quad
    \bar{\mathbf d}_k^v = \mathbf d_k^v, \quad
    \bar{\mathbf d}_k^h = \mathbf o_k^h.
    \label{eq:step-direction}
\end{equation}
Here, $\mathbf d_k$ is the unit vector indicating the direction of the $k$-th step.
The superscripts $v$ and $h$ indicate the vertical and horizontal components of a vector, respectively. 
$\mathbf o_k$ is the unit vector indicating the direction of the character's root (pelvis) velocity at the midpoint between the moments of contact at $\mathbf p_{k+1}$ and $\mathbf p_k$.
Thus, $\hat{\mathbf d}_k$ is a unit vector where the horizontal component of the step direction $\mathbf d_k$ is replaced by the horizontal component of the root's velocity.

Then, $\mathbf n_{k}$ can be determined as follows:
\begin{equation}
    \mathbf n_k = \hat{\mathbf d}_k \times \mathbf l_k, \quad
    \mathbf l_k = \mathbf u_k \times \hat{\mathbf d}_k,
    \label{eq:plane-normal}
\end{equation}
where $\mathbf u_k$ represents the global up unit vector, and $\mathbf{l}_k$ represents the unit vector indicating the left direction of progression.

Now, the plane for $k$-th step can be described as the set of all points $\mathbf p$ such that
\begin{equation}
    \mathbf n_k \cdot (\mathbf p - \mathbf p_k)=0.
    \label{eq:plane-equation}
\end{equation}

From Equation~\ref{eq:plane-equation}, we can calculate the vertical position $\mathbf{p}^v$ of any point $\mathbf{p}$ existing on this plane if we know its horizontal position $\mathbf{p}^h$. We express this as a function in the following form:
\begin{equation}
    \mathbf p^v = P_k(\mathbf p^h),
    \label{eq:plane-function}
\end{equation}
where $P_k(\cdot)$ represents the ground height function for the plane of the $k$-th step.
This function, when given any horizontal position as input, returns the corresponding ground height at that location.

\subsection{Selection of Plane as Frame Progresses}

\begin{figure}
    \centering
    \includegraphics[trim=250 150 250 180, clip, width=.6\columnwidth]{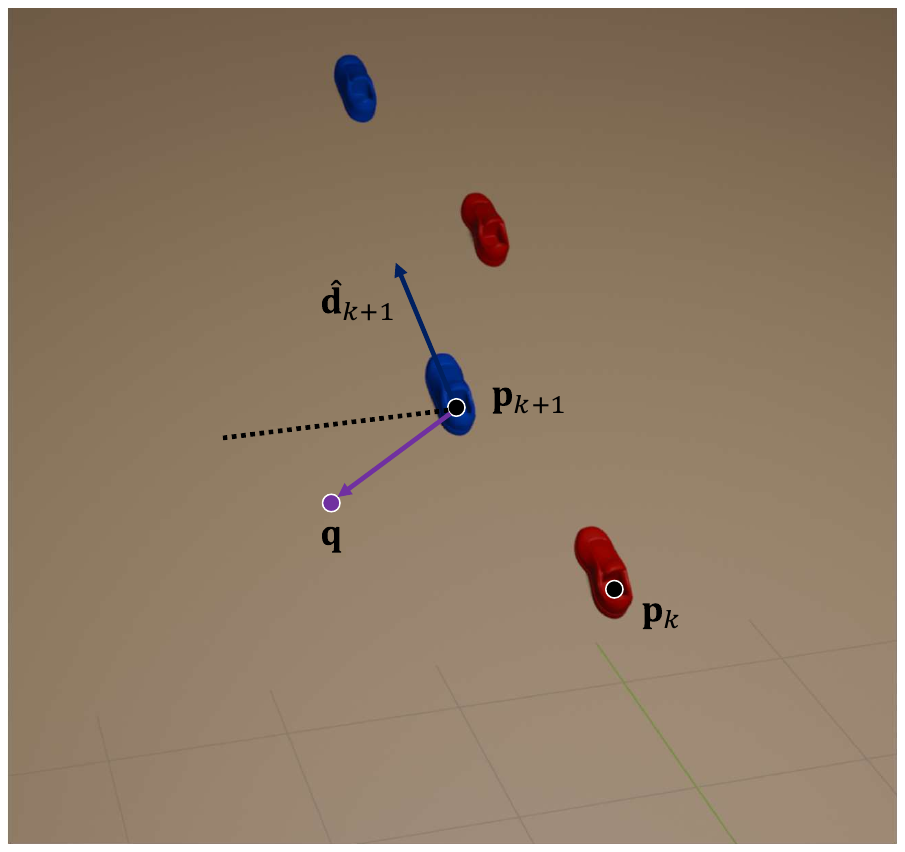}
    \caption{
        Vectors and points needed for the calculation of selecting a plane.
        }
    \label{fig:ground-calc2}
\end{figure}

After determining $P_k(\cdot)$ for $k=1$ to $K$, to find the height at the horizontal position of the character's root or joint at each frame, one must first identify the specific plane, among those corresponding to the steps, to which this horizontal position belongs.

Initially, it is assumed that the horizontal position of the character's root or joint in the first frame ($i=1$) of the full-body motion path lies on the first plane ($k=1$).
Starting from $k=1$, as the frame $i$ progresses, the vertical position $\mathbf q_i^v$ for the queried horizontal position $\mathbf q_i^h$ at frame $i$ can be determined as follows:
\begin{equation}
    \mathbf q_i^v = 
    \begin{cases}
        P_k(\mathbf q_i^h), &\text{if $(\mathbf q_i^h - \mathbf p_{k+1}^h) \cdot \hat{\mathbf d}_{k+1}^h < 0 $} \\
        P_{k+1}(\mathbf q_i^h), &\text{otherwise}.
    \end{cases}
\end{equation}
In other words, if the angle between $\mathbf q_i^h - \mathbf p_{k+1}^h$ and $\hat{\mathbf d}_{k+1}^h$ is greater than 90 degrees, then $\mathbf q_i$ is considered to be on the $k$-th plane; if it is less, then on the $(k+1)$-th plane (Figure~\ref{fig:ground-calc2}).

\subsection{Consideration for Step Direction}

\begin{figure}
    \centering
    \includegraphics[trim=0 0 0 0, clip, width=.8\columnwidth]{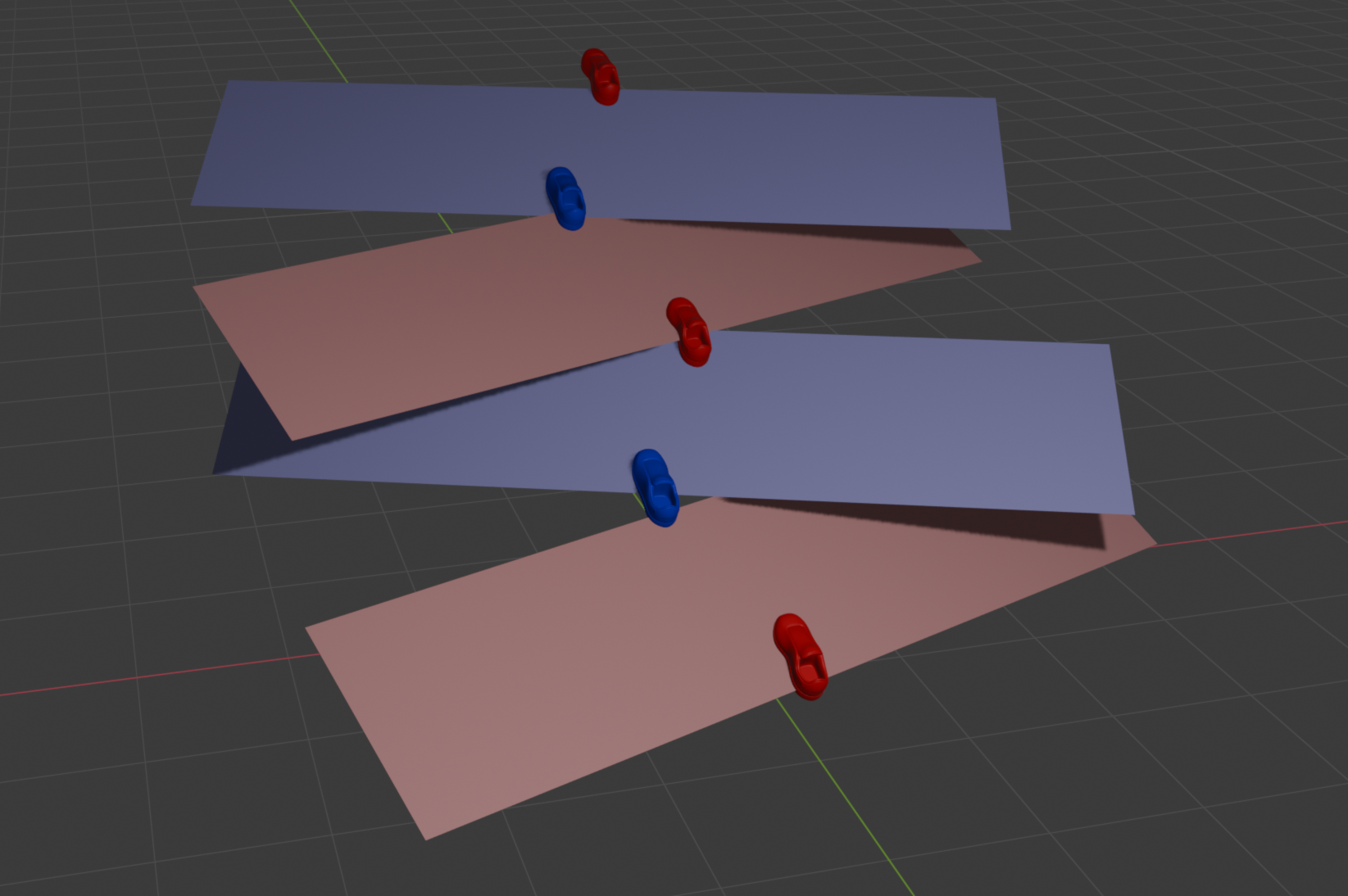}
    \caption{
        Planes calculated using $\mathbf d_k$.
        The indicated footsteps ascend a plane inclined at a 30-degree angle upwards.
        }
    \label{fig:ground-step-direction}
\end{figure}

If the raw step direction $\mathbf d_k$ is used instead of the adjusted step direction $\hat{\mathbf d}_k$ to calculate the plane normal $\mathbf n_k$ (in Equation~\ref{eq:plane-normal}) and determine the ground height function $P_k(\cdot)$, planes as shown in Figure~\ref{fig:ground-step-direction} will be obtained.
This happens because human steps inherently have lateral spacing, causing the slope direction of the plane to swing significantly from side to side with each step change.
If the height of the ground beneath each point on a full-body motion path is determined using these planes, excessively discontinuous height changes occur with each step change, making smooth motion path adaptation impossible.

\begin{figure}
    \centering
    \includegraphics[trim=0 0 0 0, clip, width=.8\columnwidth]{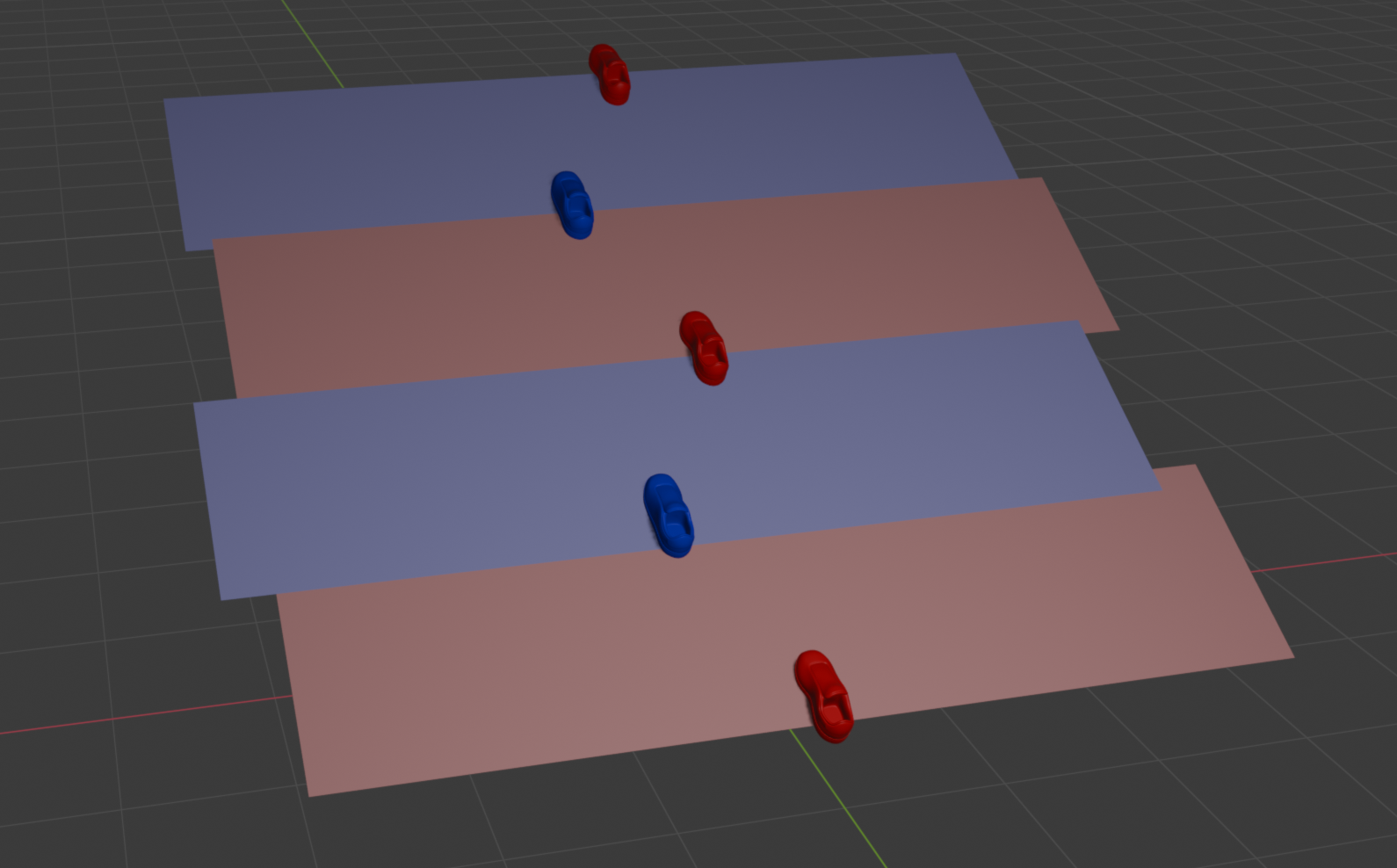}
    \caption{
        Planes calculated using $\hat{\mathbf d}_k$ for the ideal case where the root's horizontal velocity remains constant.
        }
    \label{fig:ground-step-direction-adjusted}
\end{figure}

For these reasons, we used $\hat{\mathbf d}_k$, where the horizontal component of the step direction is adjusted to match the root's horizontal velocity component.
As the change in the root's horizontal velocity direction is minimal with each step change, this allows for a much more stable estimation of the ground.
Figure~\ref{fig:ground-step-direction-adjusted} visualizes the "ideal" planes in the case where the root's horizontal velocity does not change at all with each step.

\begin{figure}
    \centering
    \includegraphics[trim=0 0 0 0, clip, width=.8\columnwidth]{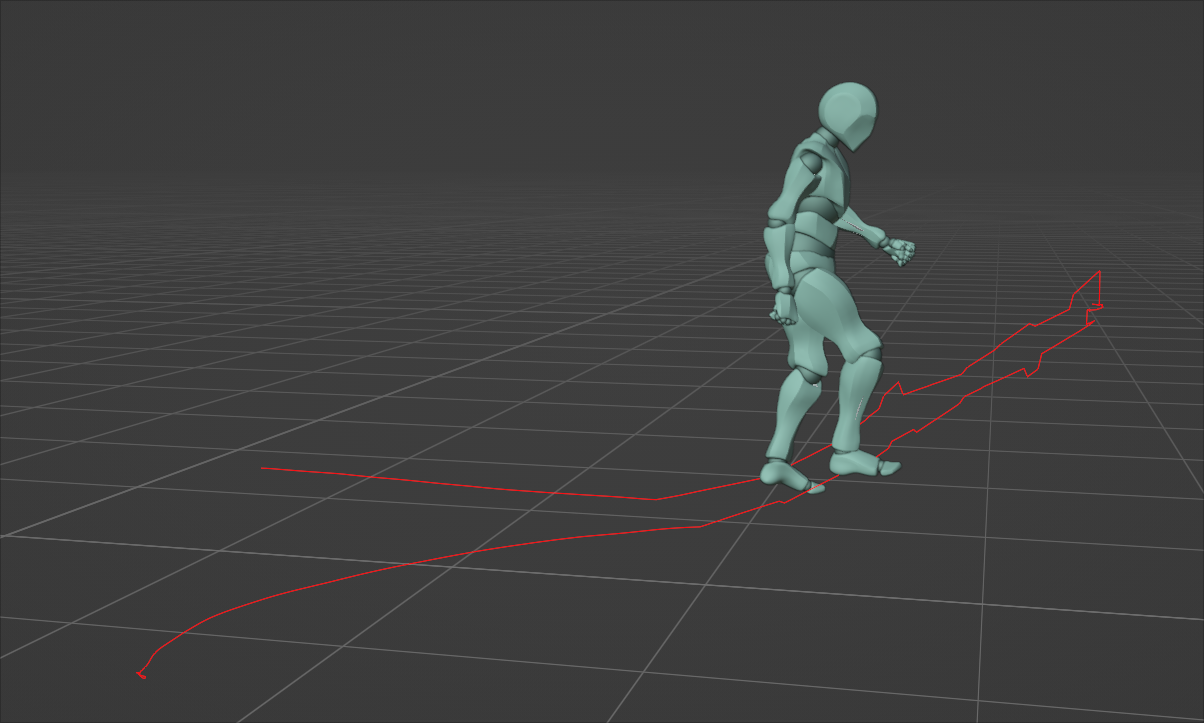}
    \\
    \vspace{1mm}
    \includegraphics[trim=0 0 0 0, clip, width=.8\columnwidth]{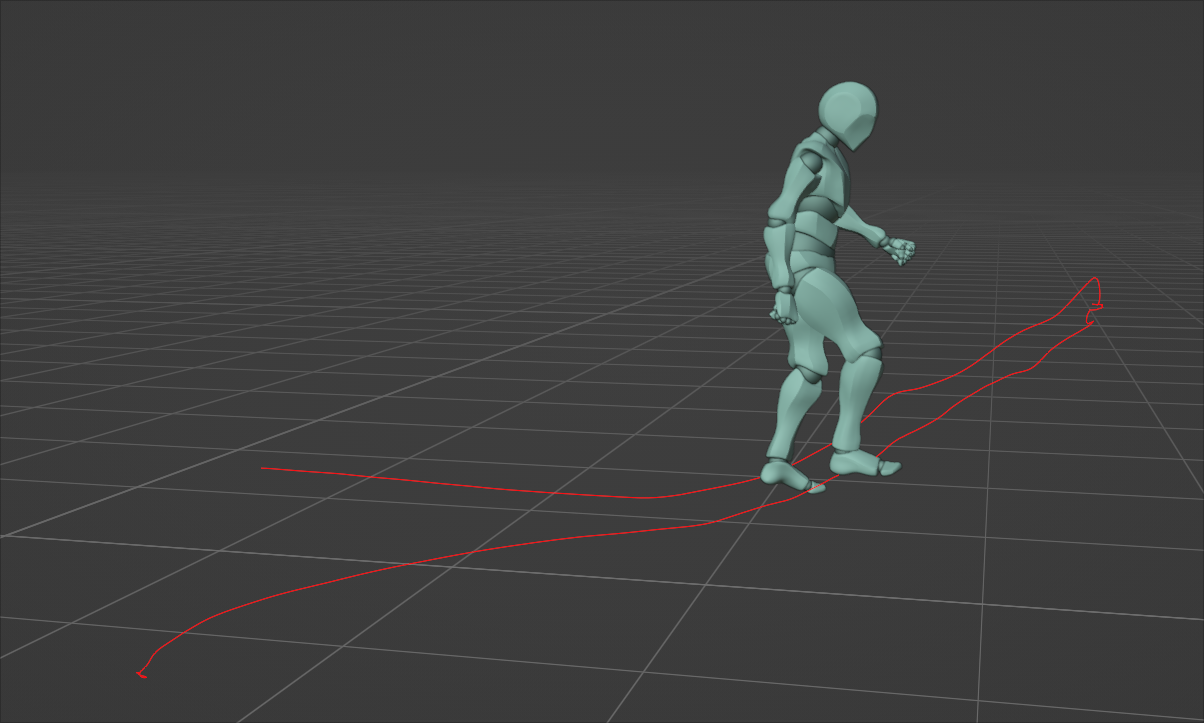}
    \caption{
        Raw movement path (top) on estimated terrain and its Gaussian filtered version (bottom).
        }
    \label{fig:estimated-movement-path}
\end{figure}

However, in reality, the root's velocity also changes slightly with each step, so small discontinuities in estimated ground height occur when steps change.
Because these changes are minor, we applied Gaussian filtering to the height values of the ground evaluated under each movement or joint path to smooth them out.
Even with this simple filtering, we were able to observe continuously changing ground heights as shown in Figure~\ref{fig:estimated-movement-path}.

Another issue was that using the root's velocity as the horizontal direction of $\hat{\mathbf d}_k$ as in Equation~\ref{eq:step-direction} can create a highly unstable step direction when the root's movement speed is very slow or almost stationary.
To address this, when the magnitude of the root's velocity is smaller than a certain threshold (\SI{0.1}{m/s} in our experiments), we adjusted the step direction using the difference in the position of the same foot from the previous step ($\mathbf p_k - \mathbf p_{k-2}$) instead of the root's  velocity.

For convenience, we applied this algorithm only to motions captured in non-flat ground areas, labeled as `obstacles--' in the LaFAN1 dataset, to estimate terrain height, while setting the terrain height of all motions captured on flat ground to 0.

\section{Motion Generator Input}
\label{sec:appd-generator-input}

The input $\mathbf X_i^\mathrm m$ is defined as follows:
\begin{equation}
    \mathbf X_i^\mathrm m = \{ \mathbf M_i^\mathrm{ctx}, \mathbf P_i \}, \quad \mathbf M_i^\mathrm{ctx} = \{ \mathbf O_i^\mathrm{ctx}, \mathbf J_{i,1}^\mathrm{ctx}, ..., \mathbf J_{i,N}^\mathrm{ctx} \},
\end{equation}
where the movement path $\mathbf O_i^\mathrm{ctx}$, expressed in $\{i\}$, denotes the character coordinate's origin positions and velocities, sampled at $t$ points over the preceding and following one-second interval, and the joint path $\mathbf J_{i,j}^\mathrm{ctx}$, also in $\{i\}$, represents the same for the $j$-th joint.
The velocity is calculated from the differences between adjacent positions along the motion path.
$\mathbf J_{i,j}^\mathrm{ctx}$ includes the paths of the same 11 joints as in the full-body motion path, 
sampled at $t=13$ points (6 past, 6 future, and 1 current).
The paths $\mathbf O_i^\mathrm{ctx}$ and $\mathbf J_{i,j}^\mathrm{ctx}$ are defined similarly to \cite{starke_neural_2021}, with one key difference: none of them include rotational information.

\begin{figure}[t]
  \centering
  \subfigure[]{
    \includegraphics[trim=420 150 420 160, clip, width=0.41\columnwidth]{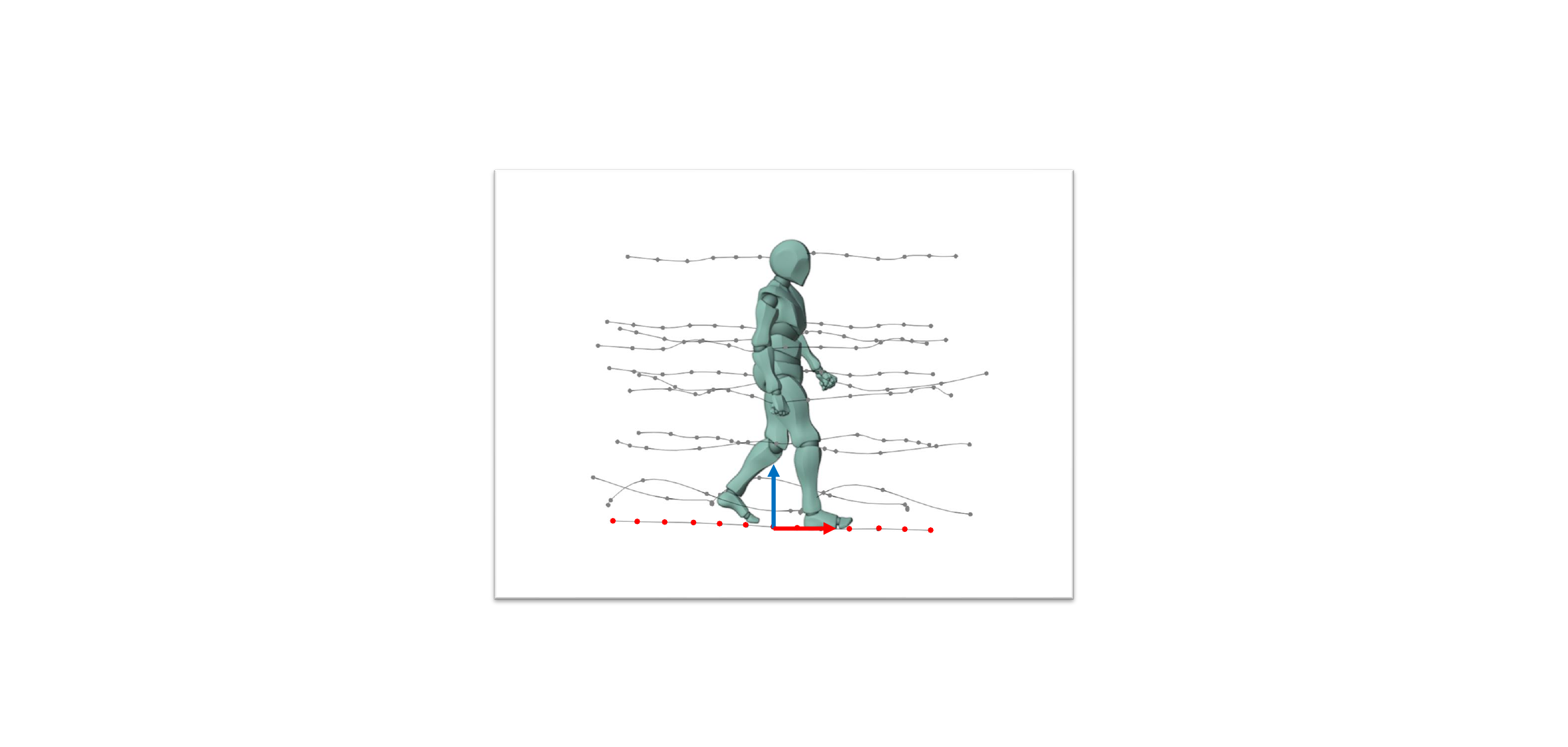}
    \label{fig:generator-input-a}  }
  \subfigure[]{
    \includegraphics[trim=380 150 380 140, clip, width=0.54\columnwidth]{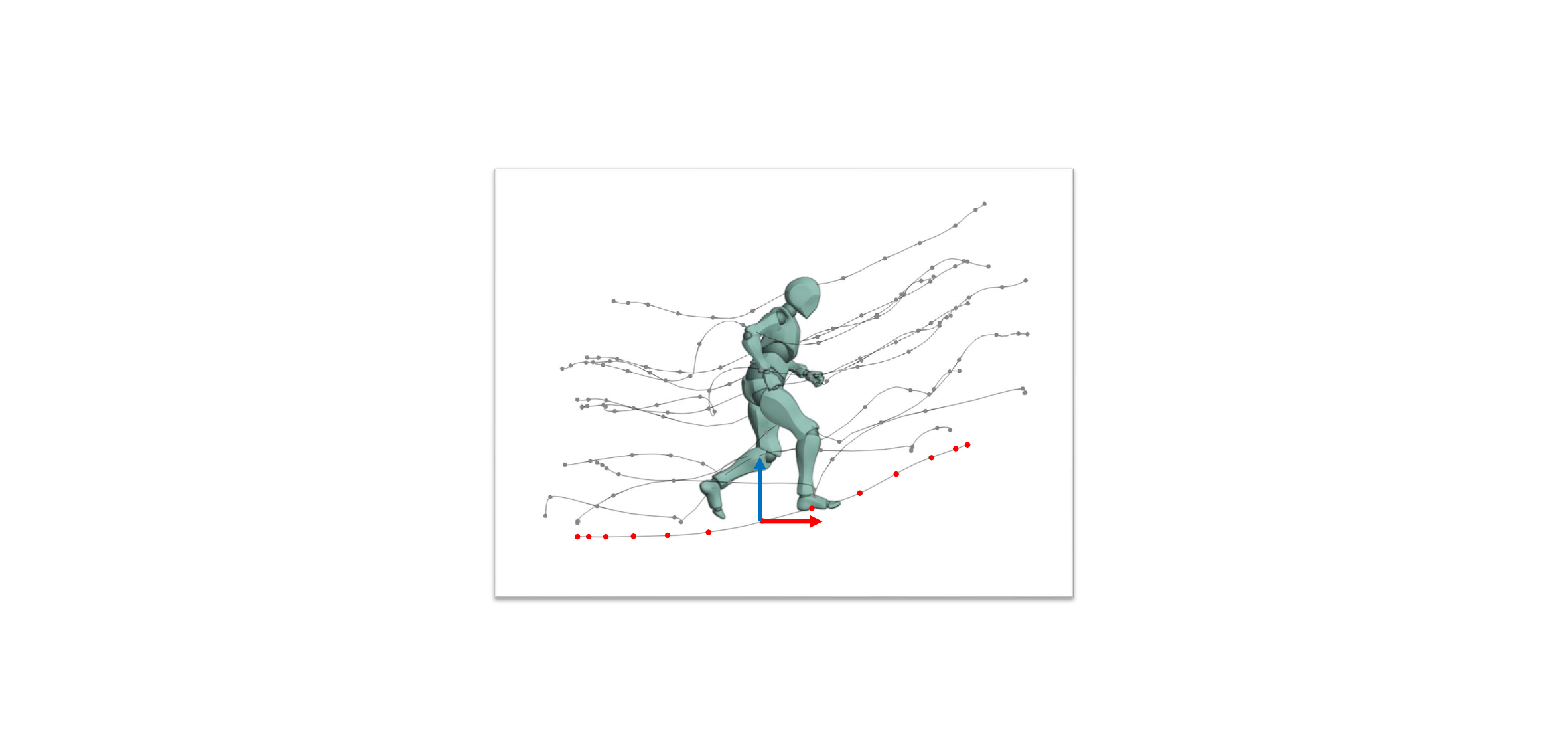}
    \label{fig:generator-input-b}
  }
  \caption{\label{fig:generator-input}
    Examples of the context motion path on (a) flat ground and (b) a sloped terrain.
    The red dots, gray dots, and character correspond to $\mathbf O_i^\mathrm{ctx}$, $\mathbf J_{i,j}^\mathrm{ctx}$, and $\mathbf P_i$, 
    respectively, with their representations expressed in $\{i\}$ indicated by the red and blue arrows.
	}
\end{figure}

Another difference is that we configure $\mathbf O_i^\mathrm{ctx}$ to represent positions and velocities in 3D space.
Since all the positions and velocities in $\mathbf{O_i}^\mathrm{ctx}$ are expressed in $\{i\}$, 
changes in the character coordinate's height over
the preceding and following one second are also captured (Figure~\ref{fig:generator-input}),
allowing adaptation to terrain variations.

The pose $\mathbf P_i$ represents the character's root position, rotation, and velocity, as well as the rotations and velocities of all other joints, expressed in $\{i\}$.
All rotations are conveyed using a 6D rotation representation~\cite{zhang_mode-adaptive_2018}.

\section{NMP Operations Details}
\label{sec:appd-operation-detail}

\subsection{Edit}
\label{sec:edit}

Each joint path and the movement path in a full-body motion path are represented with vertices for each point and edges connecting them.
Therefore, users can select
which path to edit, and in which time interval, using
the same method as selecting vertices for modeling in authoring tools.
Users typically utilize a function in authoring tools known as proportional editing, where changes to selected vertices affect neighboring ones, for smooth path modifications, with editing commands like move, rotate, bend, and others.

\subsection{Split, Concatenate, Insert}
\label{sec:split-concat-insert}

Users can split and concatenate full-body motion paths to create new motion sequences.
Additionally, by using the Insert, which internally utilizes the Split and Concatenate, one full-body motion path can be inserted into another.
In this procedure, the frame of insertion is interactively set using a UI element, enabling real-time visualization of the path being inserted.

\subsection{Mix}
\label{sec:mix}

Users can mix two full-body motion paths by interactively overlaying selected segments from the source motion path onto the corresponding joints in the target motion path.
To achieve this, all selected path segments from the source motion must start and end at the same frames.
Thus, the selection is automatically expanded to include the earliest start frame and the latest end frame among the chosen segments.

The \textit{Pose Transfer} process is then executed on the selected segments, transforming them onto the target movement path while preserving their positional relationship with the source character coordinate.
These transformed segments replace the corresponding segments of the target motion path.

\subsubsection{Pose Transfer}

\begin{figure}
    \centering
    \includegraphics[trim=330 170 330 170, clip, width=1.\columnwidth]{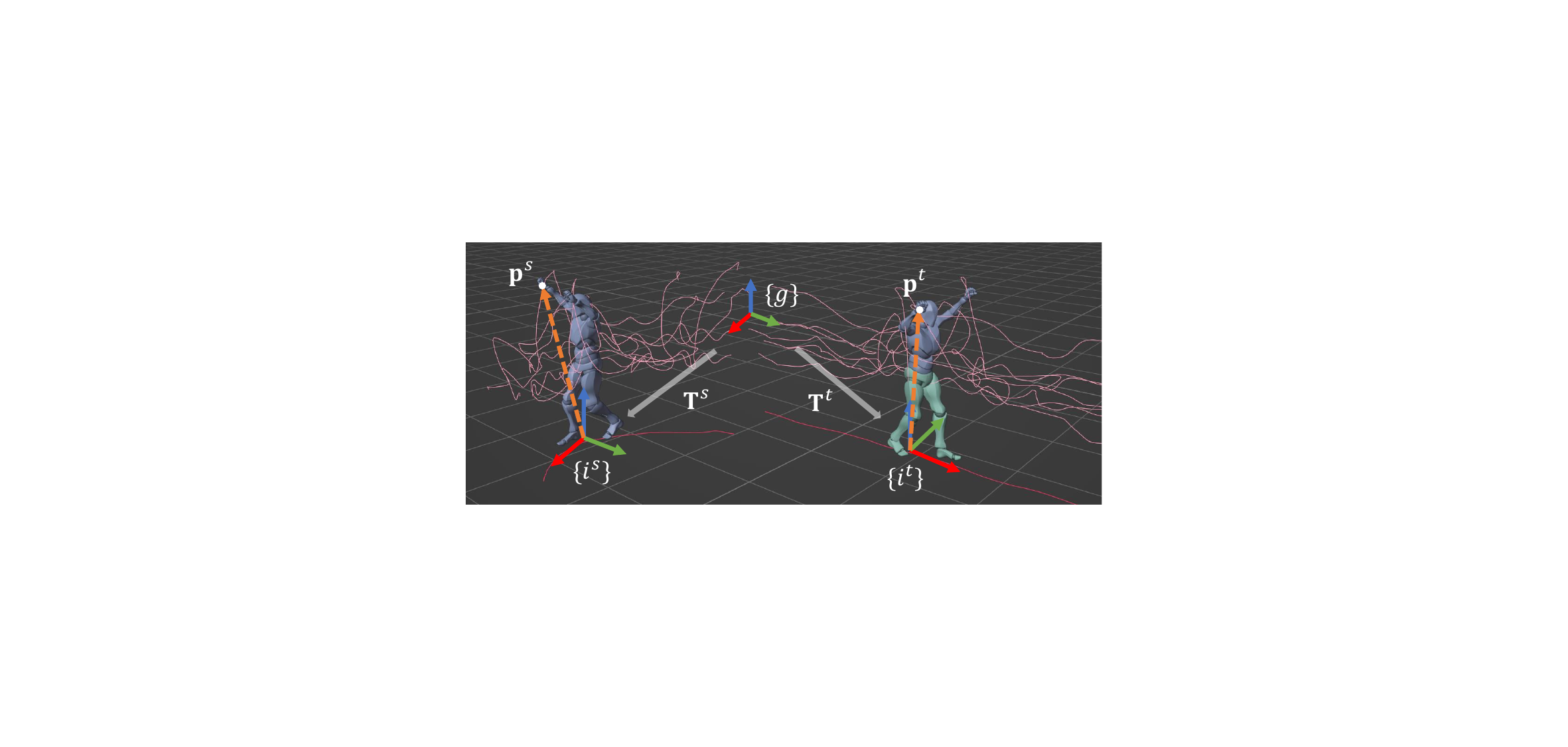}
    \caption{
        Pose Transfer example.
        The blue and green character parts represent source and target motion, respectively.
        The local positions (orange vectors) expressed in the source (left) and target (right) character coordinate are identical.
        }
    \label{fig:pose-transfer-detail}
\end{figure}

In Pose Transfer process, each point from the source joint paths for frame $i^s$ are transformed onto the target movement path while preserving its positional relationship with the character coordinate $\{i^s\}$ on the source movement path, aligning it with the character coordinate $\{i^t\}$ on the target movement path for the corresponding target frame $i^t$.
This is performed on the selected source joints in the Mix operation, and all source joints in the Clone operation.

As illustrated in Figure~\ref{fig:pose-transfer-detail}, the global position $\mathbf p^s$ of a particular source joint at frame $i^s$ is transformed to the global position $\mathbf p^t$ of the same target joint at the corresponding frame $i^t$ as follows:
\begin{equation}
    \mathbf p^t = \mathbf T^t (\mathbf T^s)^{-1} \mathbf p^s,
    \label{eq:pose-transfer}
\end{equation}
where $\mathbf T^s, \mathbf T^t \in \mathrm{SE}(3)$ define the source character coordinate $\{i^s\}$ at $i^s$ and target character coordinate $\{i^t\}$ at $i^t$ with respect to the global frame $\{g\}$, respectively.

As a result of this process, the local coordinates of each source point in the source character coordinate are transformed to match those of the corresponding target point in the target character coordinate.

\subsection{Adapt to Terrain}
\label{sec:adapt}

\begin{figure}
    \centering
    \includegraphics[trim=200 80 200 30, clip, width=1.\columnwidth]{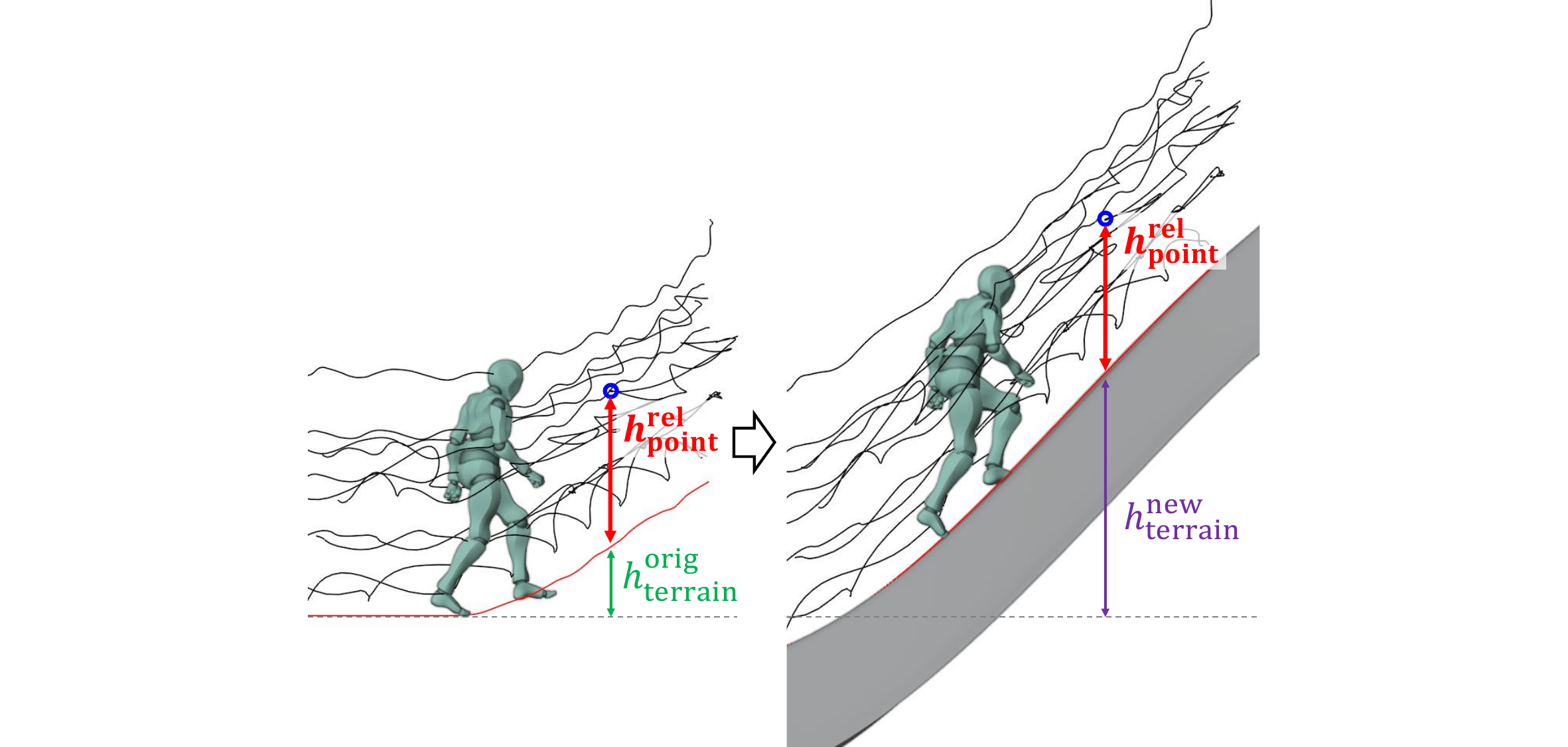}
    \caption{
        Example of the source motion path (left) and its adapted motion path (right).
        Each point (blue circle) on the adapted motion path is adjusted to maintains its relative height $h_\mathrm{point}^{\mathrm{rel}}$ from the terrain.
        The gray dashed line represents a plane where the global height is 0.
        }
    \label{fig:adapt-eq}
\end{figure}

Users can easily adapt a source motion path to various terrains by relocating it onto mesh surfaces.
The points on the repositioned motion path are adjusted so that each point's absolute height ($h_\mathrm{point}^{\mathrm{new}}$) is equal to the sum of the new terrain height at that point ($h_\mathrm{terrain}^{\mathrm{new}}$) and the relative height of that point from the source terrain ($h_\mathrm{point}^{\mathrm{rel}}$), as follows (Figure~\ref{fig:adapt-eq}):
\begin{equation}
h_\mathrm{point}^{\mathrm{new}} = h_\mathrm{terrain}^{\mathrm{new}} + h_\mathrm{point}^{\mathrm{rel}}, 
\quad
h_\mathrm{point}^{\mathrm{rel}} = h_\mathrm{point}^{\mathrm{orig}} - h_\mathrm{terrain}^{\mathrm{orig}},
\label{eq:adapt}
\end{equation}
where $h_\mathrm{point}^{\mathrm{orig}}$ and  $h_\mathrm{terrain}^{\mathrm{orig}}$ represent the each source point's
absolute height and the source terrain height at that point, respectively.

To compute Equation~\ref{eq:adapt}, the terrain height must be estimated at each point in the full-body motion path for two types of terrain:
i) the new terrain provided as a surface mesh, to determine  $h_\mathrm{terrain}^{\mathrm{new}}$ and ii) the original terrain implicitly represented in the source motion path, to calculate $h_\mathrm{terrain}^{\mathrm{orig}}$.
For i), the terrains elevation at each point is directly computed from the mesh.
For ii), the height of the implicit terrain is estimated using the same methods applied during the loading of full-body motion paths and the preparation of training data, as described in Section~\ref{sec:appd-ground-height}.
Note that Equation~\ref{eq:adapt} remains valid if the original terrain is represented as a surface mesh, such as when adapting a full-body motion path that has already been adjusted to a different terrain, to fit another terrain.

\subsection{Clone along a Path}
\label{sec:clone}

Users can synthesize a motion along a target movement path by cloning the user-selected cycle of a source motion path on the target path.

First, the \textit{Character Coordinate Transfer} process is repeatedly executed along the selected cycle of the source movement path,
transforming the source character coordinates onto the longer target movement path while preserving the distance between adjacent
character coordinates and the angular difference between the character coordinate's
frontal direction and the movement path's tangential direction.
Please refer to Appendix~\ref{sec:appd-operation-detail} for more details on the Character Coordinate Transfer process.
This process is repeated until the entire target path is covered.

Next, the Pose Transfer is also performed in a repetitive manner, transferring the points from the source joint paths onto the target movement path, thereby forming the extended target joint paths.

Target paths are typically drawn on the mesh surface using tools in authoring software, such as the `Grease Pencil' in Blender.
If the path is drawn on uneven terrain, it is internally projected onto a flat plane.
Then, using the projected path as the target movement path, the Clone is performed to create a full-body motion path.
This is then raised back onto the original terrain using the Adapt.
To prevent the impact of minor tremors during path drawing on motion quality, the drawn path was smoothed with a Gaussian filter
before conducting the Clone.

\subsubsection{Character Coordinate Transfer}

\begin{figure}
    \centering
    \includegraphics[trim=330 170 330 170, clip, width=1.\columnwidth]{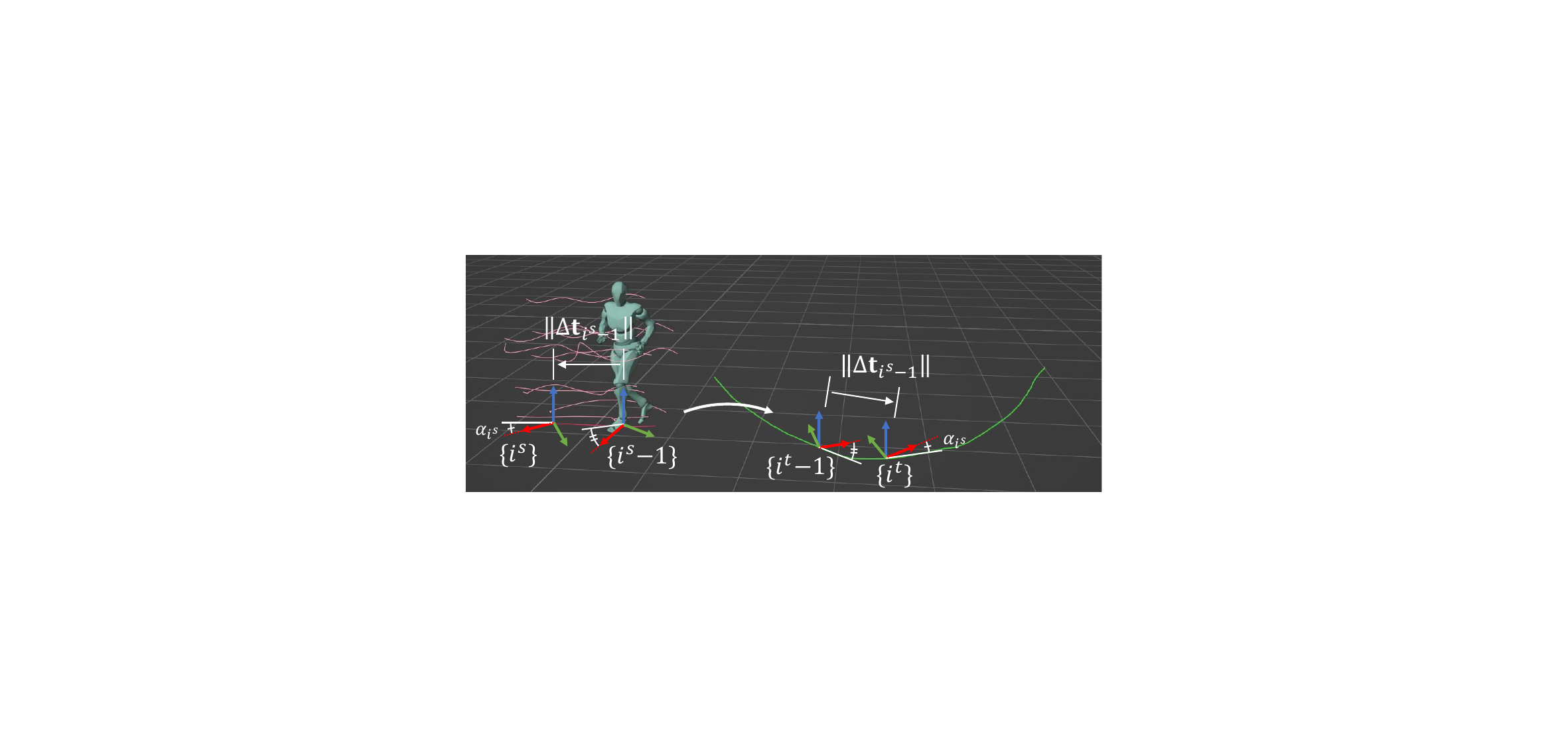}
    \caption{
        Character Coordinate Transfer example.
        The distance between adjacent character coordinates and the angle difference between each character coordinate's frontal direction and movement path's tangential direction are consistent in both the source (left red path) and target movement path (right green path).
        }
    \label{fig:frame-transfer-detail}
\end{figure}

In Character Coordinate Transfer process, the character coordinate $\{i^s\}$ from the source movement path for frame $i^s$ is transferred to the character coordinate $\{i^t\}$ on the target movement path for the corresponding frame $i^t$
while maintaining the distance between adjacent source character coordinates $\{i^s\}$ and $\{i^s-1\}$ and the angular difference between $\{i^s\}$'s frontal direction and the source movement path's tangential direction at frame $i^s$.

As illustrated in Figure~\ref{fig:frame-transfer-detail}, the position of the transferred character coordinate $\{i^t\}$ is determined by starting at the beginning of the target movement path and advancing by the translation distance $\| \Delta \mathbf t_{i^s-1} \|$, derived from each source character coordinate's update $\Delta \mathbf T_{i^s-1}$.
This results in a specific position on the target path, precisely where the frame has moved $\| \Delta \mathbf t_{i^s-1} \|$ along the path.
The orientation of $\{i^t\}$ is calculated as an offset from the tangential direction of the target movement path at the corresponding frame $i^t$ by the angle difference $\alpha_{i^s}$, which represents the difference between the tangential direction of the source movement path at $i^s$ and the forward direction of the character coordinate $\{i^s\}$.

\subsection{Constrain}
\label{sec:constrain}

Users can select specific points on the end effector motion path as constraints or remove constraints from previously selected points.
Automatic contact preservation is implemented internally using the Constrain operation.
Therefore, if users do not want contact preservation for certain contacts, they can disable the corresponding constraints and freely edit the motion.

\subsection{Considerations for Smooth Transitions in Motion Path Manipulation and Constraints}

Our motion generator is trained on context motion paths extracted from motion capture data, where poses change smoothly between frames.
Consequently, providing a smoothly varying context motion path as input is important for generating stable and fluid output motion.
In the Edit operation (Section~\ref{sec:edit}), users are expected to perform proportional editing when modifying the full-body motion path using various tools.
This ensures that changes are applied seamlessly across the path.
For a similar reason, operations like Concatenate (Section~\ref{sec:split-concat-insert}), Mix (Section~\ref{sec:mix}), and Clone (Section~\ref{sec:clone}), which involve joining multiple motion paths at their junctions, apply simple stitching over a specified number of frames around the junction to ensure a smooth transition.
The length of the stitching region can be adjusted by the user through the UI, with the default being 16 frames--8 frames before and 8 frames after the junction. 
This default setting was used for all qualitative results presented in this paper, except for the example of cloning a short run cycle, which uses 4 frames for the stitching region.
In the Constraint operation (Section~\ref{sec:constrain}), the constraint strength for the specified point is set to 1 at the corresponding frame of the designated end effector, and the constraint position is defined as the location of that point.
To ensure smooth transitions in the resulting motion around the constrained frame interval, the constraint strength before and after the constrained interval is gradually increased or decreased over a user-adjustable interval (default: 30 frames), enabling seamless motion generation.

\section{User Study Details}

\subsection{Participants}
We recruited 12 participants from the campus community (aged 20 to 32; 10 males and 2 females) following approval from the university's IRB.
Most participants were either unfamiliar with or had never heard of keyframe animation authoring methods (11 out of 12) and had no prior experience handling character motion data (10 out of 12).

\subsection{Materials}

\begin{figure}
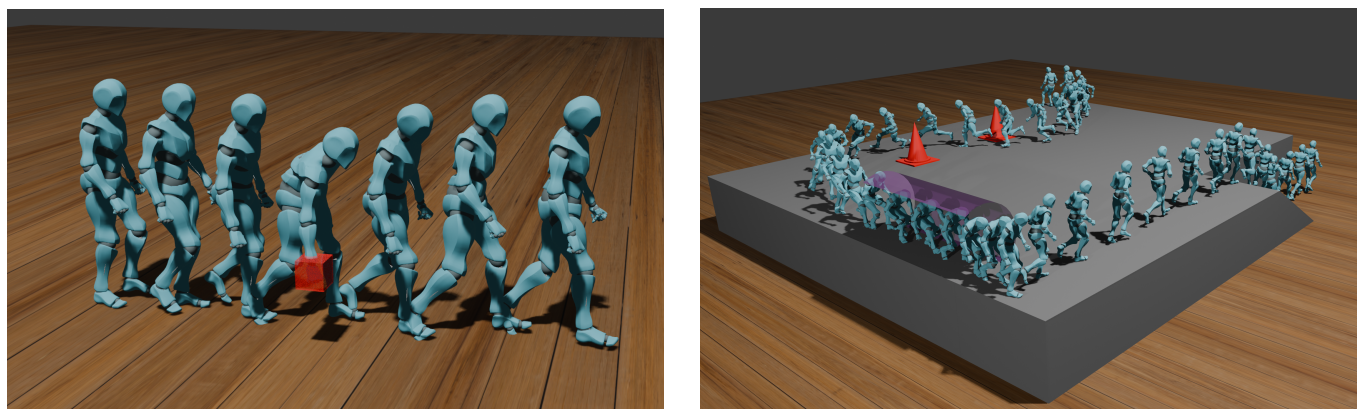

  \centering
  \subfigure[Task 1]{
      \includegraphics[trim=50 0 50 0, clip, width=.49\linewidth]{figures/user-study-01-np.png}
      \label{fig:user-study-scene-1}
      }%
  \subfigure[Task 2]{
      \includegraphics[trim=0 0 0 0, clip, width=.49\linewidth]{figures/user-study-02-left-np.png}
      \label{fig:user-study-scene-2}
      }
  \caption{
  User study tasks. (a) Task 1: Pose-level editing, aligning the right hand with a translucent box. (b) Task 2: Global path and pose editing, navigating obstacles and terrain.
  }
\label{fig:user-study-scene}
\end{figure}

Participants performed the following two tasks in Blender (version 4.0):

\textbf{Task 1:} This task involves relatively simple pose-level editing. A walking motion clip is loaded, and a translucent box is placed at knee height beside the character's path. Participants edit the motion so that the right hand passes through the box (Figure~\ref{fig:user-study-scene-1}).

\textbf{Task 2:} This task is more challenging as it involves editing the global path. A motion clip with sprinting, walking, and running is loaded. Participants modify the motion so the character avoids two cones, ducks under a low obstacle, and descends a slope (Figure~\ref{fig:user-study-scene-2}).

Participants were instructed to make the edited motion as natural as possible in both tasks.
Participants performed each task using the following two methods:

\textbf{Neural Motion Path (NMP):} Using the proposed method, participants began the task with the NMP interface implemented as a Blender plugin. They edited the loaded walking motion by selecting and modifying the full-body motion path using NMP features.

\textbf{Layered Keyframing (LK):} In this method, participants edited poses at designated keyframes, with adjustments interpolated across frames. They used Blender's Nonlinear Animation (NLA) Editor for animation layering.

Our NMP method includes other useful operations, such as Mix, Clone, and Adapt.
However, we limited the scope of the user study to single motion editing, a subset of NMP's capabilities, as we felt it would be unrealistic for novice users to learn how to perform tasks corresponding to these operations using the LK method within the limited time available.

\subsection{Procedure}

After a verbal overview of the study, we obtained informed consent from each participant. They were then given a verbal explanation of the basic usage of Blender (such as camera control, object selection, and editing), accompanied by a brief practice session.
Once participants became familiar with the basics of Blender, they first received explanations of both the NMP and LK methods, followed by up to 10 minutes of practice. 
Once they felt comfortable with each method, they then completed Task 1 using each method, followed by Task 2 using the same order. To minimize the impact of the experimental order, half of the participants started with NMP before moving to LK, while the other half followed the reverse order.

For both the NMP and LK methods, the following two task performance metrics were commonly measured:
a) the number of times participants used Blender's editing functions (translate / rotate / scale / bend) during the task, and
b) whether the goal was achieved (for Task 1) or the number of achieved objectives (for Task 2) as determined by the experimenter.
Task 2 was designed with a challenging difficulty level, making it nearly impossible for novice users to complete within the given time (10 minutes).
Therefore, the number of achieved objectives was considered a more meaningful metric than completion time.
As a result, completion time was only measured for Task 1.
After completing all tasks, participants rated their satisfaction with the naturalness of the resulting motion they edited on a 5-point Likert scale and participated in an interview.

\subsection{Statistical Results}
Brackets show the mean (M) and standard error (SE) for measurements following the normality assumption, and the median (Mdn) and interquartile range (IQR) for those that do not.

For Task 1, the difference in completion time between NMP and LK satisfied the normality assumption (Shapiro-Wilk's test, $p=0.361$). A paired t-test revealed that NMP (M=5.559, SE=0.552) had a statistically significantly shorter completion time than LK (M=8.249, SE=0.603) ($t(11)=-3.437$, $p=0.006$).
Similarly, for edit count, the difference between the two conditions satisfied the normality assumption (Shapiro-Wilk's test, $p=0.128$). A paired t-test showed that NMP (M=13.750, SE=1.688) required statistically significantly fewer edits compared to LK (M=25.333, SE=2.966) ($t(11)=-3.126$, $p=0.009$).
More participants achieved the goal with NMP (11 participants) compared to LK (7 participants), indicating a positive trend, though it did not reach statistical significance (McNemar test, $p = 0.125$).

For Task 2, the difference in the number of achieved objectives between the two conditions did not satisfy the normality assumption (Shapiro-Wilk's test, $p=0.046$). Therefore, a Wilcoxon signed-rank test was conducted. Although NMP (Mdn=2.0, IQR=0.25) recorded a higher number of achieved objectives compared to LK (Mdn=0.5, IQR=1.0), the difference did not reach statistical significance ($W=15.0$, $p=0.066$).
For edit count, the difference between the two conditions satisfied the normality assumption (Shapiro-Wilk's test, $p=0.826$), and a paired t-test was performed. While the results did not show statistical significance ($t(11)=0.767$, $p=0.459$), NMP (M=28.0, SE=2.666) showed slightly higher edit counts compared to LK (M=25.250, SE=2.217). This may partially reflect the tendency of participants to attempt more varied edits with NMP as they worked to achieve more objectives compared to LK.

Satisfaction with the resulting motion satisfied the normality assumption (Shapiro-Wilk's test, $p=0.363$). Therefore, a paired t-test was conducted, which revealed that NMP (M=4.250, SE=0.208) had a statistically significantly higher satisfaction rating compared to LK (M=2.667, SE=0.296) ($t(11)=3.383$, $p=0.006$).

\subsection{Subjective Feedback}

Most participants (8/12) found NMP to be more effective for creating realistic and natural motions compared to LK. Four participants explicitly contrasted NMP and LK, mentioning that NMP automatically adjusted the motion, making it easier to achieve natural results, whereas LK required complex manipulations and precise adjustments of individual joints (P4, P5, P6, P12):
\textit{"In the first task, simply adjusting the path with NMP naturally resulted in the body tilting and the knees bending to reach the box in the lower position. With LK, it was hard to achieve that manually"} (P5).
The remaining four participants mentioned feeling an excessive workload or producing unnatural results when using LK, or they emphasized that NMP made creating natural motions simpler (P2, P9, P10, P11):
\textit{"For creating natural movements, NMP, which required simpler operations, was better"} (P9).
\textit{"While performing Task 2 with LK, I felt overwhelmed and thought it would take too much time. The motion I created ended up looking unnatural"} (P10).

Six out of 12 participants mentioned aspects related to the user's expertise level.
Four participants stated that NMP is more suitable for beginners compared to LK, as LK offers higher flexibility but requires an understanding of how human joints operate (P1, P5, P7, P8):
\textit{"LK provides flexibility, but each keyframe needs to be manipulated individually, and the overall flow isn't visible, which could be challenging for beginners or intermediate users"} (P7).
\textit{"Creating natural movements in LK seems to require knowledge of human biomechanics, whereas in NMP, realistic movements appeared achievable even without such knowledge"} (P5).
On the other hand, two participants expressed that LK is better suited for beginners (P2, P11):
\textit{"Learning NMP itself is easy, but I feel it would require a lot of practice. On the other hand, LK allows motion to be assigned to checkpoints, which seems better for beginners"} (P2).

Eight participants mentioned the intuitiveness of the methods.
Five participants stated that NMP, which visually represents the flow of motion through a path, was more intuitive (P1, P5, P7, P9, P10):
\textit{"NMP intuitively shows the path, allowing me to predict how the character will move and how to edit it"} (P10).
Three participants, on the other hand, mentioned that the pose-based approach of LK is more intuitive (P2, P6, P11):
\textit{"NMP shows the path to predict human motion, while LK allows you to change poses at intermediate points and follow those positions. I found LK to be more intuitive"} (P11).

P8 suggested a method of combining NMP and LK:
\textit{"NMP was challenging for making minor adjustments, so it seems better to use NMP to set the broader context and then fine-tune with LK. Starting with LK from the beginning felt a bit overwhelming".}

\section{Constraint Imposer Evaluation}

We evaluated the effectiveness of our proposed constraint imposer structure by comparing it with constraint imposer models with different structures.

\begin{figure*}[t]
    \centering
    \subfigure[base pose]{
        \includegraphics[trim=0 0 0 0, clip, width=0.13\textwidth]{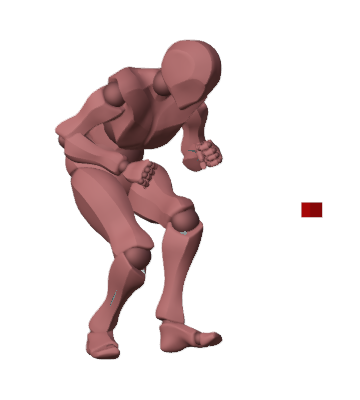}
        \label{fig:single-pose-const-gt}
    }
    \subfigure[CI-OBMoE]{
        \includegraphics[trim=0 0 0 0, clip, width=0.13\textwidth]{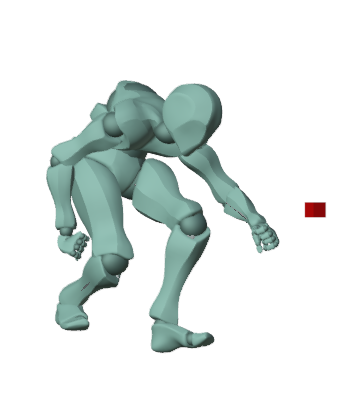}
        \label{fig:single-pose-const-obmoe}
    }
    \subfigure[CI-PBMoE]{
        \includegraphics[trim=0 0 0 0, clip, width=0.13\textwidth]{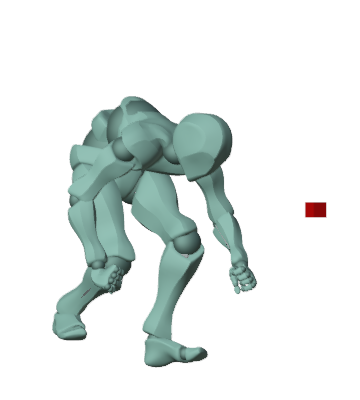}
        \label{fig:single-pose-const-pbmoe}
    }
    \subfigure[CI-EWSEM-NR]{
        \includegraphics[trim=0 0 0 0, clip, width=0.13\textwidth]{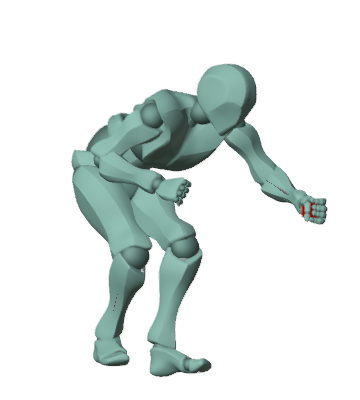}
        \label{fig:single-pose-const-nr}
    }
    \subfigure[Ours]{
        \includegraphics[trim=0 0 0 0, clip, width=0.13\textwidth]{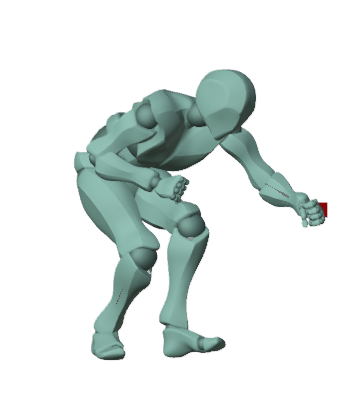}
        \label{fig:single-pose-const-ours}
    }
    \caption{
        Visualization of pose constraints results for single constraint. The constraint is applied to the left hand in this example.
    }
    \label{fig:result-single-pose-constraints}
\end{figure*}

\begin{figure*}[t]
    \centering
    \subfigure[base pose]{
        \includegraphics[trim=0 0 0 0, clip, width=0.13\textwidth]{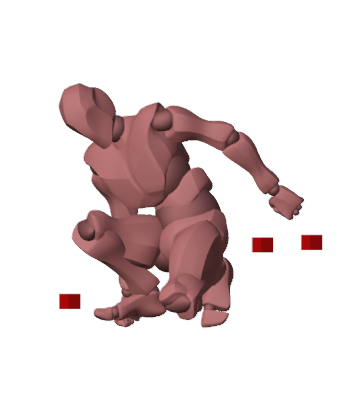}
        \label{fig:multi-pose-const-gt}
    }
    \subfigure[CI-OBMoE]{
        \includegraphics[trim=0 0 0 0, clip, width=0.13\textwidth]{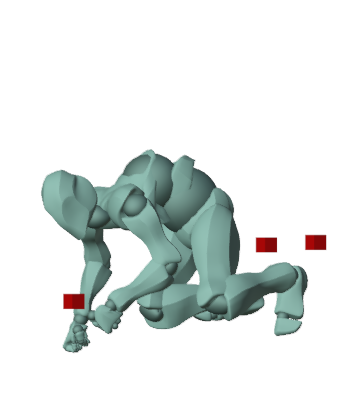}
        \label{fig:multi-pose-const-obmoe}
    }
    \subfigure[CI-PBMoE]{
        \includegraphics[trim=0 0 0 0, clip, width=0.13\textwidth]{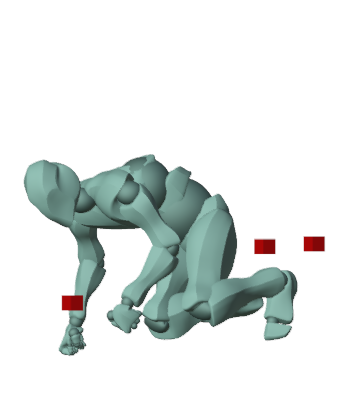}
        \label{fig:multi-pose-const-pbmoe}
    }
    \subfigure[CI-EWSEM-NR]{
        \includegraphics[trim=0 0 0 0, clip, width=0.13\textwidth]{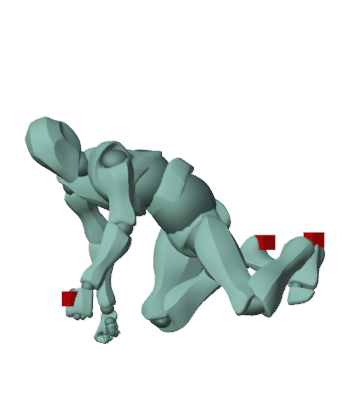}
        \label{fig:multi-pose-const-nr}
    }
    \subfigure[Ours]{
        \includegraphics[trim=0 0 0 0, clip, width=0.13\textwidth]{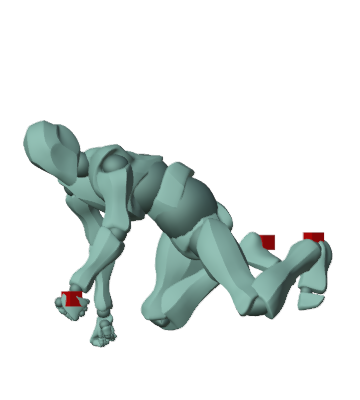}
        \label{fig:multi-pose-const-ours}
    }
    \caption{
        Visualization of pose constraints results for multiple constraints. The constraints are applied to the left hand and both feet in this example.
    }
    \label{fig:result-multi-pose-constraints}
\end{figure*}

\subsubsection{Pose Constraints}
\label{sec:ci-pose}
We first conducted experiments using individual poses randomly selected from the test set as base poses.
Each base pose was paired with randomly assigned constraint locations, sourced from 1 to 3 end effectors randomly selected from a randomly chosen pose in the test set, distinct from the base pose.
We measured how well the models satisfied these constraints while preserving the original base pose.
Each model was trained for the same number of epochs and evaluated using the same 10,000 (base pose, constraints) pairs.

The models compared are as follows:

\textbf{CI-OBMoE:} This model is a constraint imposer based on the conventional Output-Blended MoE structure. 
It utilizes a residual structure, outputting a pose adjustment that is added to the base pose.

\textbf{CI-PBMoE:} This model is a constraint imposer based on the conventional Parameter-Blended MoE structure. 
It also employs a residual structure.

\textbf{CI-EWSEM-NR:} This model is a constraint imposer based on our proposed EW-SEM structure.
Unlike the previous models, it adopts a non-residual structure, directly outputting the final pose instead of a pose adjustment.

\textbf{CI-EWSEM(Ours):} The constraint imposer model with a residual EW-SEM structure proposed in this paper.

We measured using the following metrics:

\textbf{CE:} Constraint Error,
which is the average distance difference per constraint between the given constraint location and the actual position of the corresponding end effector, measured in centimeters.

\textbf{PPE:} Pose Preservation Error,
which is the difference between the given base pose and the pose generated by the model, calculated as the average angular difference per joint, measured in degrees.

\begin{table}[H]
\center
    \caption{Comparison of the constraint imposer performance for pose constraints.
}
 \scalebox{0.9}{
 \begin{tabular}{ l|c c|c c|c c }\hline

                    Number of Constraints & \multicolumn{2}{c|}{1} 
                    & \multicolumn{2}{c|}{2}
                    & \multicolumn{2}{c}{3}
                    \\
                   & CE $\downarrow$      &  PPE $\downarrow$
                   & CE $\downarrow$      &  PPE $\downarrow$
                   & CE $\downarrow$      &  PPE $\downarrow$
                   \\  
\hline

CI-OBMoE     & 12.59 & 9.89 & 12.84 & 10.44 & 13.04 & 11.05 \\
\hline

CI-PBMoE     & 20.25 & 10.33 & 20.40 & 10.88 & 20.49 & 11.49 \\
\hline

CI-EWSEM-NR     & \textbf{1.20}  & 3.73  & 1.84  & 6.07 & 2.32 & 8.27 \\
\hline

CI-EWSEM(Ours)     & 1.30 & \textbf{2.93} & \textbf{1.83} & \textbf{5.41} & \textbf{2.25} & \textbf{7.73} \\

\hline

\end{tabular}
}
\label{tbl:pose-ci} 
\end{table}

As shown in Table~\ref{tbl:pose-ci}, and Figure~\ref{fig:result-single-pose-constraints} and \ref{fig:result-multi-pose-constraints}, the widely used OB-MoE and PB-MoE structures were not suitable for our constraint imposer problem.
Compared to the proposed EW-MoE structure, they not only performed significantly worse in satisfying the constraints but also failed to preserve the base pose effectively.
This is likely because, unlike EW-MoE structures where experts are assigned to each end effector, these structures do not have such an assignment.
As a result, the entire body may move to satisfy a constraint imposed on a single end effector. 
On the other hand, Ours achieved a significantly lower CE as it could satisfy constraints by moving all joints, including the root position.
Additionally, due to the pose preservation loss, it also recorded a lower PPE.
Although CI-EWSEM-NR uses the same EW-MoE structure, its non-residual design caused its performance to fall behind Ours in most cases, particularly as the number of constraints increased.
Furthermore, Ours demonstrated superior performance in pose preservation.
This indicates that the residual-based design of Ours is better suited for handling the more challenging task of satisfying multiple constraints simultaneously.

\subsubsection{Motion Reconstruction}
\label{sec:ci-recons}

To assess the performance of the proposed constraint imposer in real-world scenarios involving the generation of continuously changing poses frame by frame, we repeated the reconstruction evaluation
from Section~9.3.1 of the main paper
using the MG-Ours model with various constraint imposers to generate the final motion.
Each constraint imposer model was tasked with handling only the automatically generated constraints from automatic contact preservation, with no additional constraints explicitly specified.

In this evaluation, we compared the following models:

\textbf{MG + CI-OBMoE, MG + CI-PBMoE, MG + CI-EWSEM-NR, MG + CI-EWSEM(Ours):} These represent NMP systems combining the proposed motion generator with the respective constraint imposers.

\textbf{MG Only:} The model using only the proposed motion generator without a constraint imposer, identical to MG-Ours in the Table~2 and 3 of the main paper.

\begin{table}[H]
\center
    \caption{Comparison of the constraint imposer performance for motion reconstruction.}
 \scalebox{1.0}{
 \begin{tabular}{ l|c c c c }\hline
 
                   & MPJPE $\downarrow$      &  FS $\downarrow$         & BM         & Jitter $\downarrow$  \\  
\hline

GT                 & 0  & 0.18 & 66.48 & 155.73  \\
\hline
\hline

MG + CI-OBMoE     & 17.63& 0.56 & 47.61 & \textbf{130.88} \\
\hline
MG + CI-PBMoE     & 12.85 & 0.36 & 51.67 & 135.62 \\
\hline
MG Only               & 11.03  & 0.46  & 40.76  & 168.20  \\
\hline
MG + CI-EWSEM-NR     & 12.65 & 0.37 & \textbf{63.07} & 376.68 \\
\hline
MG + CI-EWSEM(Ours)               & \textbf{8.72}  & \textbf{0.23}  & 50.02  & 178.07  \\
\hline

\end{tabular}
}
\label{tbl:recons-ci} 
\end{table}

As shown in Table~\ref{tbl:recons-ci}, the results of the MG + CI-OBMoE and MG + CI-PBMoE models exhibit significantly higher levels of foot sliding compared to Ours, while also demonstrating inferior ability to reproduce the original poses. Due to the poor pose preservation performance of their constraint imposer models (Table~\ref{tbl:pose-ci}), these models generated motions with drastically reduced upper body movement, leading to lower Jitter values than the ground truth motion. Furthermore, the high CE values of their constraint imposer models (Table~\ref{tbl:pose-ci}) are associated with their high FS values. Notably, MG + CI-OBMoE recorded higher FS than even MG Only, which does not use any constraint imposer at all.

As MG Only lacks any mechanisms to prevent foot sliding, it showed roughly twice as much foot sliding as Ours. The MG + CI-EWSEM-NR model exhibited overall inferior performance compared to Ours, with particularly high Jitter values. 
This is because the CI-EWSEM-NR model outputs the pose directly instead of adjusting it, and in cases where no constraints were specified, the motion generator's output was used as the final pose. 
This led to discontinuities between the constrained and unconstrained intervals.
In contrast, MG + CI-EWSEM (Ours) guarantees that a zero pose adjustment is output when no constraints are specified, ensuring smooth motion generation without such discontinuities. Ours achieved the lowest MPJPE and FS values and demonstrated balanced and superior performance overall, with BM and Jitter values that did not deviate excessively from the ground truth.

\bibliographystyle{IEEEtran}
\bibliography{mybib}